\documentclass[11pt,a4paper]{article}
\usepackage[margin=27mm,top=26mm,bottom=27mm,headheight=15pt]{geometry}
\usepackage[T1]{fontenc}
\usepackage{amsmath,amssymb,amsthm,mathpazo,microtype,booktabs,array,xcolor,fancyhdr}
\usepackage{tikz}
\usetikzlibrary{arrows.meta}
\usepackage[font=small,labelfont=bf]{caption}
\usepackage[colorlinks=true]{hyperref}
\definecolor{ink}{HTML}{153B48}
\definecolor{faint}{HTML}{546978}
\definecolor{ruby}{HTML}{AD342A}
\definecolor{sea}{HTML}{176AA3}
\hypersetup{linkcolor=ink,urlcolor=sea,citecolor=ink,pdfauthor={Liyun Dai},
 pdfkeywords={Ramsey numbers, graph colouring, finite verification, Lean, SAT},
 pdfsubject={Ramsey theory. Contact: liyun.dly@alibaba-inc.com},
 pdftitle={Towards proving R(5,5)=43: A reduction to three completion problems on K43}}
\newcommand{\file}[1]{\texttt{\small\detokenize{#1}}}
\newcommand{\occ}{\operatorname{Occurs}}
\newcommand{\insidepattern}[1]{\mathcal{A}_{#1}}
\newcommand{\outsidepattern}[1]{\mathcal{B}_{#1}}
\newcommand{\jointpattern}{\mathcal{J}_{191}}
\newcommand{\rowformula}[2]{\Phi_{#1}(#2)}
\newcommand{\red}{\mathrm{red}}
\newcommand{\blue}{\mathrm{blue}}
\newtheorem{theorem}{Theorem}
\newtheorem*{mainresult}{Main theorem}
\newcommand{\task}[1]{\mathcal{C}_{#1}}
\newtheorem{lemma}[theorem]{Lemma}
\newtheorem{proposition}[theorem]{Proposition}
\newtheorem{corollary}[theorem]{Corollary}
\title{\bfseries Towards proving $\boldsymbol{R(5,5)=43}$:\\[5pt]
  \normalfont\Large A reduction to three completion problems on $K_{43}$}
\author{Liyun Dai\\
  \small DAMO Academy, Alibaba Group, Hangzhou, China\\
  \small\href{mailto:liyun.dly@alibaba-inc.com}{\texttt{liyun.dly@alibaba-inc.com}}}
\date{}

\begin{document}
\maketitle
\begin{abstract}
We reduce the conjecture $R(5,5)=43$ to three explicit completion
problems on $K_{43}$, according to whether the maximum degree in
either colour is 22, 23 or 24. Independent labellings of the two
neighbourhoods of a vertex fix 129, 129 and 191 of the 903 edge
colours, respectively. In the last case we prescribe 109 pairs in
the red neighbourhood and 40 in the blue neighbourhood, in addition
to the 42 incident pairs. All 432 crossing pairs remain free.
The exterior argument uses $1\,584$ independently checked refutations.
An alternative construction fixes 115, 115 and 184 pairs without
these refutations. Lean verifies the reductions under explicit
hypotheses, including the published order-24 classification.
All three completion problems remain open.
\end{abstract}
\begin{center}
\end{center}

\section{The conjecture and the reduction}\label{intro}
The Ramsey number $R(s,t)$ is the least $n$ such that every red--blue
colouring of the edges of $K_n$ contains a red $K_s$ or a blue $K_t$.
Call a colouring \emph{good} if it contains no monochromatic $K_5$.
Exoo's good colouring of $K_{42}$~\cite{exoo} gives $R(5,5)\ge43$.
McKay and Radziszowski~\cite{mr97} conjectured equality and proved
the upper bound 49. Angeltveit and McKay lowered the bound to
48~\cite{am48} and then to 46~\cite{am46}. The question is whether
a good colouring of $K_{43}$ exists.

\paragraph{Why there are exactly three cases to consider.}
Let $D$ be the largest degree in either colour over all vertices of
a good colouring of $K_{43}$. Exchange the colours if necessary so
that a vertex attaining $D$ has red degree $D$. Its red neighbourhood
contains no red $K_4$, since the vertex would complete a red $K_5$.
It contains no blue $K_5$ either. Thus $R(4,5)=25$~\cite{mr95}
gives $D\le24$. If $D\le21$, every vertex has both degrees equal
to 21 because they sum to 42. The red degree sum would then be
$43\cdot21$, an odd number, whereas each red edge contributes two.
Hence $D\in\{22,23,24\}$.

\begin{figure}[!ht]
\centering
\begin{tikzpicture}[x=1cm,y=1cm,
 every node/.style={font=\small,align=center,text=ink},
 conn/.style={draw=faint,semithick,-{Stealth[length=1.6mm]}},
 box/.style={draw=ink!50,fill=sea!5,minimum width=4.56cm,minimum height=1.96cm}]
\node at (0,0) {A good colouring of $K_{43}$ belongs to exactly one maximum-degree case.};
\foreach \x/\d/\e/\pins/\free/\altfix/\altfree in {-4.96/22/20/129/774/115/788,0/23/19/129/774/115/788,4.96/24/18/191/712/184/719}{
 \node[box] (d\d) at (\x,-1.87)
  {$\boldsymbol{\task{\d}}$\quad $D=\d$\\[2pt]
   Pivot degrees $(\d,\e)$\\
   $\e\le d_{\red}(v)\le\d$ for all $v$\\[2pt]
   \textbf{\pins\ fixed, \free\ free}\\[1pt]
   {\footnotesize Alternative: \altfix\ fixed, \altfree\ free}};
 \draw[conn] (\x,-.26) -- (d\d.north);
 \draw[conn] (d\d.south) -- (\x,-3.60);
}
\node[draw=ink!50,minimum width=14.48cm,minimum height=.76cm] at (0,-3.98)
 {$R(5,5)\le43$ \quad$\Longleftrightarrow$\quad all three problems in the chosen triple are insoluble.};
\node[fill=ink!7,minimum height=.76cm,minimum width=6.7cm] (goal)
 at (-3.89,-5.23) {Conjectured equality \quad $R(5,5)=43$};
\node (low) at (3.62,-5.23) {Exoo's construction~\cite{exoo} gives $R(5,5)\ge43$.};
\draw[conn] (-3.89,-4.36) -- (goal.north);
\draw[conn] (low.west) -- (goal.east);
\end{tikzpicture}
\caption{Pivot degrees are (red, blue). The bold counts use the computer-assisted
40-pair theorem. The alternative uses the 33-pair theorem proved in Lean.
Either triple suffices. Only $D=24$ uses the classification of Angeltveit
and McKay~\cite[Theorem~2.1]{am48}.}\label{route}
\end{figure}
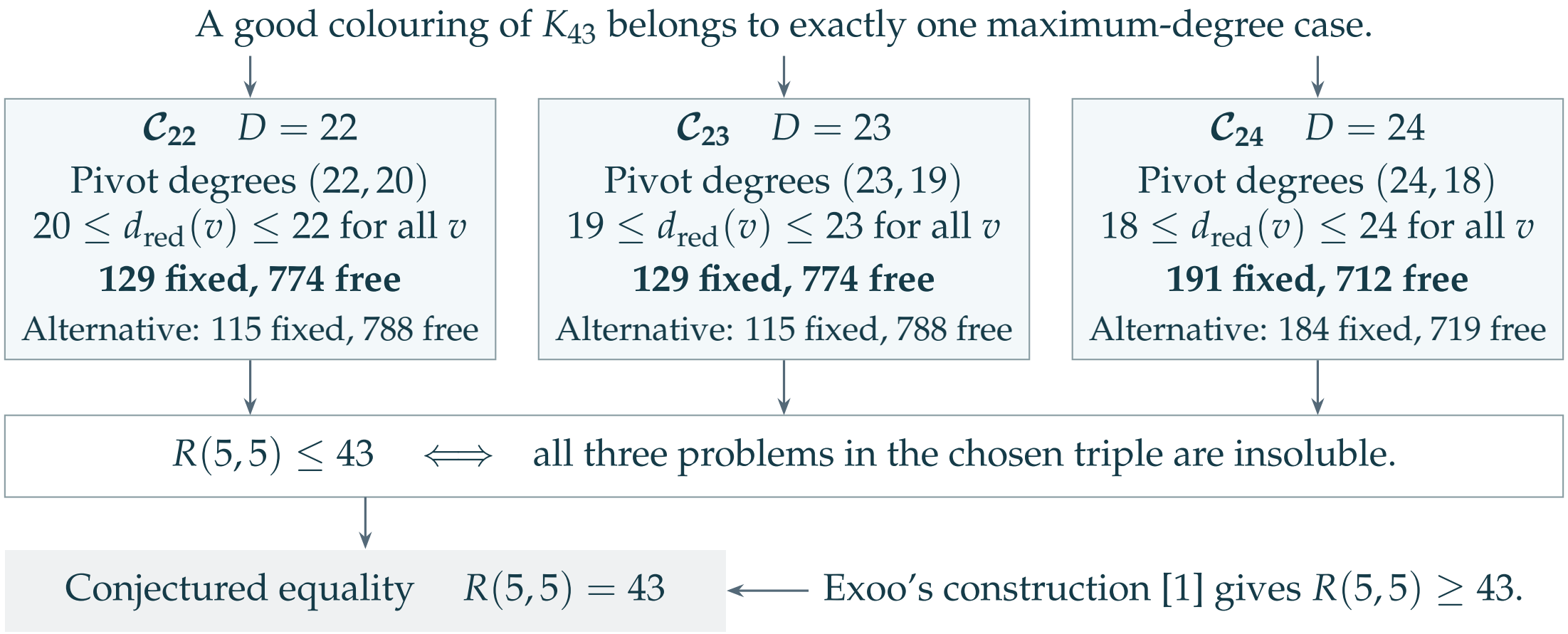

\paragraph{Our contribution.}
We give one partial colouring for each value of $D$. Every good
colouring in that case admits a labelling realising the prescribed
colours after a possible colour exchange. The labelling may depend
on the input. Figure~\ref{route} summarises the three problems.
Section~\ref{strategy} proves that $R(5,5)=43$ precisely when all
three are insoluble.

\newpage

\paragraph{Related work.}
Angeltveit and McKay~\cite{am48} glue neighbourhoods along a common
induced subgraph. Gauthier and Brown~\cite{gb24} test whether two
neighbourhood graphs can be joined in their proof of $R(4,5)=25$.
For $R(5,5)$, Gauthier~\cite{g25} generalises gluing subproblems to
reuse refutations. Here we choose the two labellings independently.
At degree 24 the pivot and the numbering already fix 42 pairs.
The additional 109 and 40 prescriptions hold simultaneously and
leave all 432 crossing pairs free.

\section{The 191 fixed edge colours}\label{jointstatement}
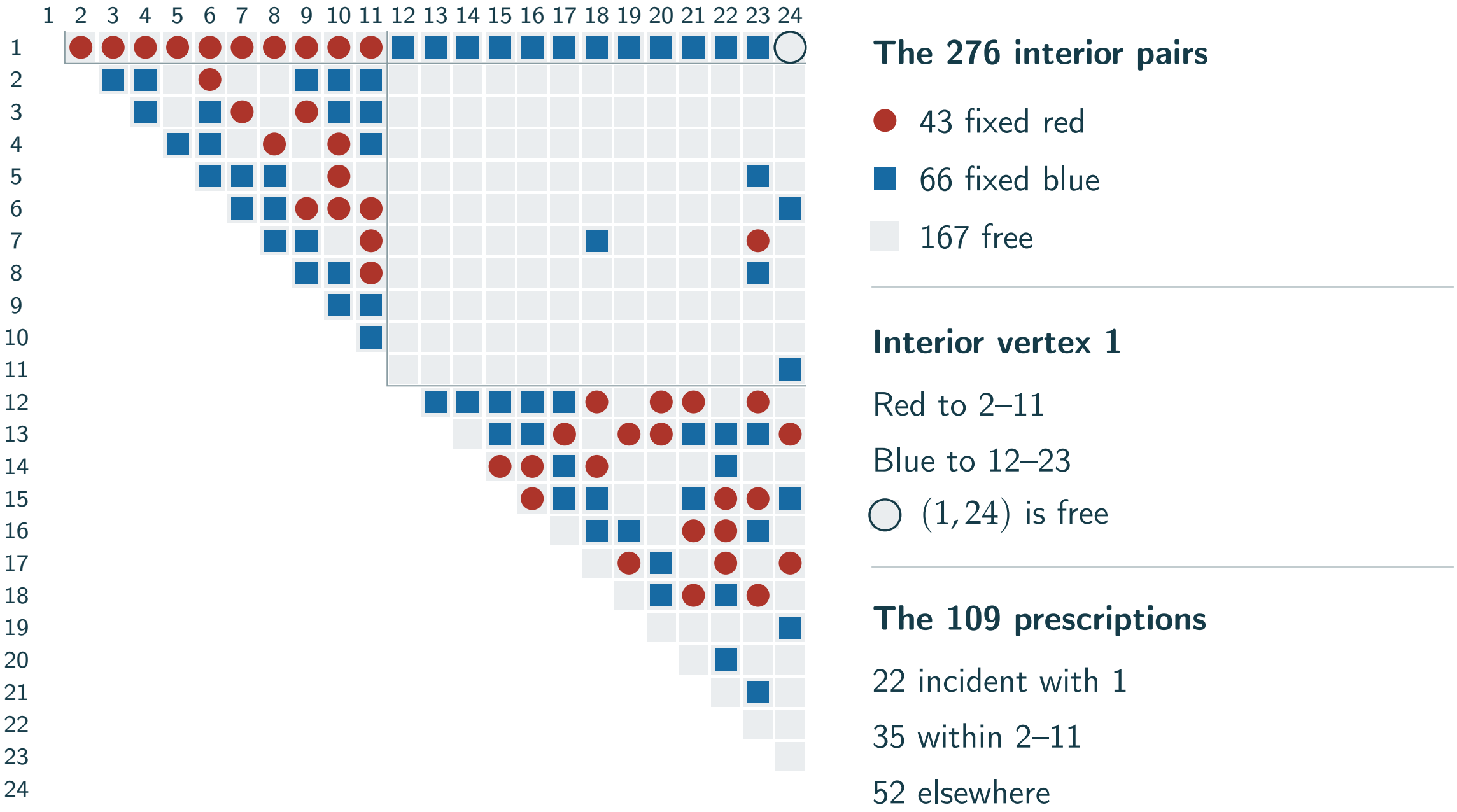
\begin{figure*}[ht]
\centering
\begin{tikzpicture}[x=1cm,y=1cm]
\begin{scope}[x=.335cm,y=-.335cm,shift={(-1,-1)}]
\foreach \i in {1,...,24}{
 \node[font=\sffamily\fontsize{7}{8}\selectfont,text=ink,inner sep=0pt] at (\i,0){\i};
 \node[font=\sffamily\fontsize{7}{8}\selectfont,text=ink,inner sep=0pt] at (0,\i){\i};
}
\foreach \i in {1,...,23}{
 \pgfmathtruncatemacro{\nextcol}{\i+1}
 \foreach \j in {\nextcol,...,24}{
  \fill[ink!9] (\j-.445,\i-.445) rectangle (\j+.445,\i+.445);
 }
}
\foreach \i/\j in {1/2,1/3,1/4,1/5,1/6,1/7,1/8,1/9,1/10,1/11,2/6,3/7,
 3/9,4/8,4/10,5/10,6/9,6/10,6/11,7/11,7/23,8/11,12/18,12/20,
 12/21,12/23,13/17,13/19,13/20,13/24,14/15,14/16,14/18,15/16,15/22,15/23,
 16/21,16/22,17/19,17/22,17/24,18/21,18/23}
 \fill[ruby] (\j,\i) circle[radius=1.19mm];
\foreach \i/\j in {1/12,1/13,1/14,1/15,1/16,1/17,1/18,1/19,1/20,1/21,1/22,1/23,
 2/3,2/4,2/9,2/10,2/11,3/4,3/6,3/10,3/11,4/5,4/6,4/11,
 5/6,5/7,5/8,5/23,6/7,6/8,6/24,7/8,7/9,7/18,8/9,8/10,
 8/23,9/10,9/11,10/11,11/24,12/13,12/14,12/15,12/16,12/17,13/15,13/16,
 13/21,13/22,13/23,14/17,14/22,15/17,15/18,15/21,15/24,16/18,16/19,16/23,
 17/20,18/20,18/22,19/24,20/22,21/23}
 \fill[sea] (\j-.345,\i-.345) rectangle (\j+.345,\i+.345);
\foreach \j in {1.5,11.5}{
 \draw[ink!50,thin] (\j,.5) -- (\j,\j) -- (24.5,\j);
}
\draw[ink,line width=.65pt] (24,1) circle[radius=1.61mm];
\end{scope}
\begin{scope}[every node/.style={anchor=west,align=left,text=ink,font=\sffamily\small,
 inner sep=0pt}]
\node at (8.55,-.08) {\bfseries The 276 interior pairs};
\fill[ruby] (8.69,-.76) circle[radius=1.19mm];
\node at (9.04,-.76) {43 fixed red};
\fill[sea] (8.575,-1.475) rectangle (8.805,-1.245);
\node at (9.04,-1.36) {66 fixed blue};
\fill[ink!9] (8.54,-2.11) rectangle (8.84,-1.81);
\node at (9.04,-1.96) {167 free};
\draw[ink!26] (8.55,-2.49) -- (14.6,-2.49);
\node at (8.55,-3.05) {\bfseries Interior vertex 1};
\node at (8.55,-3.7) {Red to 2--11};
\node at (8.55,-4.28) {Blue to 12--23};
\fill[ink!9] (8.54,-5.01) rectangle (8.84,-4.71);
\draw[ink,line width=.65pt] (8.69,-4.86) circle[radius=1.61mm];
\node at (9.04,-4.86) {$(1,24)$ is free};
\draw[ink!26] (8.55,-5.4) -- (14.6,-5.4);
\node at (8.55,-5.96) {\bfseries The 109 prescriptions};
\node at (8.55,-6.57) {22 incident with 1};
\node at (8.55,-7.15) {35 within 2--11};
\node at (8.55,-7.73) {52 elsewhere};
\end{scope}
\end{tikzpicture}
\caption{The interior pattern $\insidepattern{109}$. Discs denote red pairs and squares blue pairs. The circled pair $(1,24)$ is free,
so vertex 1 has red degree ten or eleven within $A$.}
\label{insidegrid}
\end{figure*}

Label a vertex of red degree 24 by $0$. Its red neighbours form the
interior $A$ and its blue neighbours the exterior $B$. We use
\[
 V(K_{43})=\underbrace{\{0\}}_{\text{pivot}}\ \sqcup\
 \underbrace{\{1,\ldots,24\}}_{A=N_{\red}(0)}\ \sqcup\
 \underbrace{\{25,\ldots,42\}}_{B=N_{\blue}(0)}.
\]
A pattern assigns colours to unordered pairs $ij=\{i,j\}$.
A completion colours all remaining pairs. The pattern $\jointpattern$
combines the 42 pivot colours with $\insidepattern{109}$ on $A$
(Figure~\ref{insidegrid}) and $\outsidepattern{40}$ on $B$
(Figure~\ref{grid}).

\begin{theorem}[Joint reduction]\label{joint191}
For every good colouring of $K_{43}$ and every vertex $r$ of red
degree 24, there is a relabelling placing $r$ at $0$ and realising
$\jointpattern$. Conversely, every good completion of $\jointpattern$
has red degree 24 at $0$ by the prescribed pivot colours alone.
\end{theorem}

\noindent
The forward implication uses completeness of the order-24 catalogue
and exterior selection. Appendix~\ref{check} describes the external
checks for selection. Section~\ref{jointproof} combines the labellings.
Appendix~\ref{boardlist} lists all 191 prescribed colours.

\begin{center}
\small
\renewcommand{\arraystretch}{1.09}
\begin{tabular*}{.9\linewidth}{@{\extracolsep{\fill}}lrrrrr@{}}
\toprule
Location & Fixed red & Fixed blue & Fixed & Free & Total\\
\midrule
At the pivot $0$ & 24 & 18 & 42 & 0 & 42\\
Within $A$ & 43 & 66 & 109 & 167 & 276\\
Within $B$ & 25 & 15 & 40 & 113 & 153\\
Between $A$ and $B$ & 0 & 0 & 0 & 432 & 432\\
\midrule
\textbf{All pairs} & 92 & 99 & \textbf{191} & \textbf{712} & 903\\
\bottomrule
\end{tabular*}
\end{center}
\newpage
\section{The 109 interior colours}\label{interior}
A red $K_4$ inside $A$ would form a red $K_5$ with the pivot.
A blue $K_5$ is already forbidden. Angeltveit and
McKay~\cite[Theorem~2.1]{am48} proved that exactly $352\,366$
isomorphism classes of colourings on 24 vertices satisfy these
restrictions. McKay's public catalogue~\cite{data} gives one
representative of each class. Edges are red and nonedges blue.

\begin{theorem}[Common interior pattern]\label{a109}
Each catalogue row $g$ has a bijection \mbox{$w_g:A\to V(g)$}
such that $g^\ast(i,j)=g(w_g(i),w_g(j))$ realises all 43 red and
66 blue prescriptions of $\insidepattern{109}$ simultaneously.
\end{theorem}

\begin{proof}
The certificate supplies one permutation per row. We check that
every vertex occurs exactly once as an image in its row. For
each prescribed pair $(i,j)$ we then read the colour
$g^\ast(i,j)$. All $109\cdot352\,366=38\,407\,894$
colours agree with the figure. Lean verifies the permutations and
the colour tests. Appendix~\ref{interiorchecks} describes the
certificate and its connection to the catalogue file.
\end{proof}

A larger common pattern must drop at least two of the displayed
prescriptions, even if every row may be reordered afresh. This
local obstruction uses two independently checked exclusions
(Proposition~\ref{twochanges}). It gives no global upper bound.

\newpage
\section{The 40 exterior colours}\label{exterior}
A blue $K_4$ in $B$ would form a blue $K_5$ with the pivot.
Call a colouring of $K_{18}$ \emph{admissible} if it contains
neither a red $K_5$ nor a blue $K_4$. We seek one pattern that
every admissible colouring realises after relabelling.

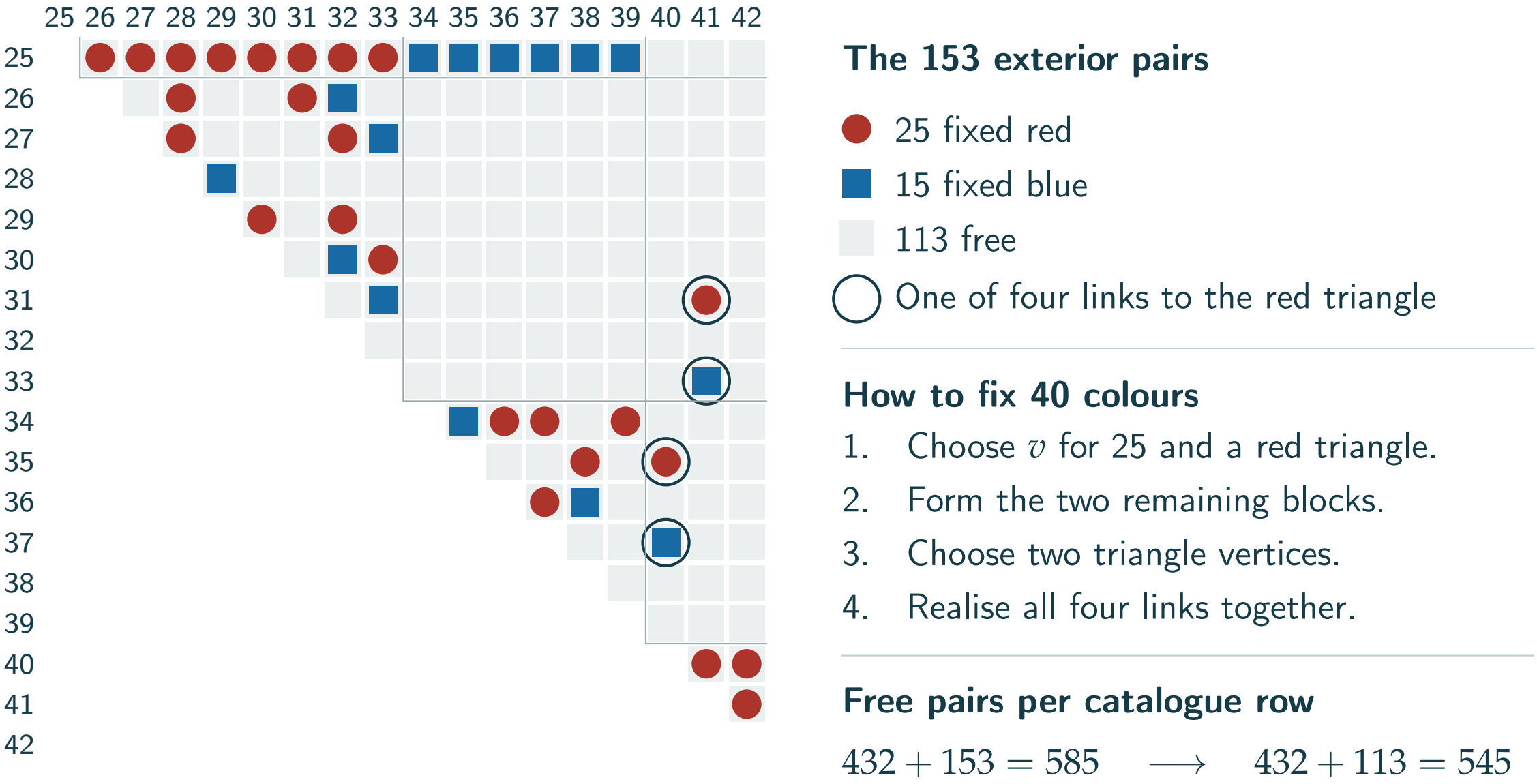
\begin{figure}[ht]
\centering
\begin{tikzpicture}[x=1cm,y=1cm]
\begin{scope}[x=.392cm,y=-.392cm,shift={(-25,-25)}]
\foreach \i in {25,...,42}{
 \node[font=\sffamily\scriptsize,text=ink] at (\i,24){\i};
 \node[font=\sffamily\scriptsize,text=ink] at (24,\i){\i};
}
\foreach \i in {25,...,41}{
 \pgfmathtruncatemacro{\nextcol}{\i+1}
 \foreach \j in {\nextcol,...,42}{
   \fill[ink!8] (\j-.445,\i-.445) rectangle (\j+.445,\i+.445);
 }
}
\foreach \i/\j in {25/26,25/27,25/28,25/29,25/30,25/31,25/32,25/33,
 26/28,26/31,27/28,27/32,29/30,29/32,30/33,34/36,34/37,34/39,35/38,36/37,40/41,40/42,41/42,31/41,35/40}
 \fill[ruby] (\j,\i) circle[radius=1.43mm];
\foreach \i/\j in {25/34,25/35,25/36,25/37,25/38,25/39,
 26/32,27/33,28/29,30/32,31/33,34/35,36/38,37/40,33/41}
 \fill[sea] (\j-.35,\i-.35) rectangle (\j+.35,\i+.35);
\draw[ink,line width=.8pt] (41,31) circle[radius=2.25mm];
\draw[ink,line width=.8pt] (41,33) circle[radius=2.25mm];
\draw[ink,line width=.8pt] (40,35) circle[radius=2.25mm];
\draw[ink,line width=.8pt] (40,37) circle[radius=2.25mm];
\foreach \j in {25.5,33.5,39.5}{
 \draw[ink!44,thin] (\j,24.5) -- (\j,\j) -- (42.5,\j);
}
\end{scope}
\begin{scope}[every node/.style={anchor=west,align=left,text=ink,font=\sffamily\small,
  inner sep=0pt}]
\node at (7.58,-.03) {\bfseries The 153 exterior pairs};
\fill[ruby] (7.73,-.69) circle[radius=1.43mm];
\node at (8.09,-.69) {25 fixed red};
\fill[sea] (7.59,-1.36) rectangle (7.87,-1.08);
\node at (8.09,-1.22) {15 fixed blue};
\fill[ink!8] (7.56,-1.92) rectangle (7.9,-1.58);
\node at (8.09,-1.75) {113 free};
\draw[ink,line width=.8pt] (7.73,-2.34) circle[radius=2.25mm];
\node at (8.09,-2.34) {One of four links to the red triangle};
\draw[ink!26] (7.58,-2.82) -- (14.3,-2.82);
\node at (7.58,-3.26) {\bfseries How to fix 40 colours};
\node at (7.58,-3.79) {1.\quad Choose $v$ for 25 and a red triangle.};
\node at (7.58,-4.31) {2.\quad Form the two remaining blocks.};
\node at (7.58,-4.83) {3.\quad Choose two triangle vertices.};
\node at (7.58,-5.35) {4.\quad Realise all four links together.};
\draw[ink!26] (7.58,-5.8) -- (14.3,-5.8);
\node at (7.58,-6.26) {\bfseries Free pairs per catalogue row};
\node at (7.58,-6.84) {$432+153=585\quad\longrightarrow\quad432+113=545$};
\end{scope}
\end{tikzpicture}
\caption{Forty fixed exterior edges in $\outsidepattern{40}$ (Table~\ref{table40}).
Dark rings mark the four fixed pairs that link the blocks to the red triangle.
The red links are $(31,41)$ and $(35,40)$, and the blue links are $(33,41)$ and $(37,40)$.
All 432 pairs between $A$ and $B$ remain free.}\label{grid}
\end{figure}

\paragraph{Choosing the blocks.}
The pivot stays at $0$. Within $B$, choose an \emph{exterior centre}
$v$ with 8 to 11 red neighbours. Write $X=N_{\red}(v)$ and $Y=N_{\blue}(v)$ within $B$.
Choose a red triangle $T$ avoiding $v$
so that $U=X\setminus T$ has eight vertices and $W=Y\setminus T$
has six. Place $v$ at 25, $U$ at 26--33, $W$ at 34--39 and $T$
at 40--42. The centre fixes 14 pairs and the triangle fixes three.
The orders within $U$ and $W$ must realise another twelve and
seven prescriptions, respectively. This accounts for 36 pairs.

\paragraph{The four links.}
The orders on $U$ and $W$ must work with distinct vertices
$t_U,t_W\in T$. The vertex $t_U$ must see 31 in red and 33 in
blue, and $t_W$ must see 35 in red and 37 in blue. Put $t_U$
at 41 and $t_W$ at 40. These four links give 40 pairs in all.
Theorem~\ref{joint40} shows that these choices can be made
simultaneously.

\paragraph{Extent of verification.}
Appendix~\ref{baseproof} proves the 33-pair pattern entirely in Lean.
For 40 pairs, the issue is whether one order satisfies all the
restrictions used in a refutation. We take a least applicable test.
For each possible rank, we construct a compatible order or show
that the rank cannot occur first. Appendix~\ref{check} completes
this argument for the 468 ranks left by the earlier reduction.
The proof in Lean takes the census, input bindings and refutation
evidence as explicit premises. This exterior argument is independent
of the classification of graphs on 24 vertices.

\newpage
\section{Combining the two neighbourhoods}\label{jointproof}

\begin{proof}[Proof of Theorem~\ref{joint191}]
Let $G$ be good and let $r$ be any vertex of red degree 24. Its red
neighbourhood contains neither a red $K_4$ nor a blue $K_5$.
By the classification of Angeltveit and McKay~\cite[Theorem~2.1]{am48},
some row $g$ of the catalogue~\cite{data} admits a colour-preserving
bijection $f:V(g)\to N_{\red}(r)$. Set
$\alpha=f\circ w_g$ with $w_g$ as in Theorem~\ref{a109}. Then
$\alpha$ realises $\insidepattern{109}$ on the red neighbourhood.
The blue neighbourhood is admissible, so Theorem~\ref{bound40}
gives a bijection $\beta:B\to N_{\blue}(r)$ realising
$\outsidepattern{40}$.

The two images are disjoint and exhaust the vertices other than
$r$. We may therefore define a single permutation by
\[
 \pi(0)=r,\qquad \pi|_A=\alpha,\qquad \pi|_B=\beta.
\]
The colouring $G^\pi(i,j)=G(\pi(i),\pi(j))$ agrees with
$\jointpattern$ at the pivot and within both neighbourhoods. Every
crossing pair moves with its endpoints. No crossing colour has
been imposed, so the two choices are compatible. Relabelling
preserves all monochromatic cliques, and $G^\pi$ is good.

Conversely, a good completion of $\jointpattern$ has red
neighbourhood exactly $A$ at 0. This follows from the 42 prescribed
colours at the pivot alone.
\end{proof}

\paragraph{The 184-pair alternative.}
Let $\mathcal J_{184}$ use the same pivot and interior as $\jointpattern$,
but replace the whole exterior pattern by Table~\ref{pairs}.
Theorem~\ref{main} supplies $\beta$ in the preceding proof. Thus every
good colouring with a red degree-24 pivot has a representative fitting
$\mathcal J_{184}$, and the pivot again proves the converse.
There are $24+43+19=86$ fixed red pairs and $18+66+14=98$ fixed blue
pairs. This leaves $903-184=719$ free, or $432+120=552$ after a row
is chosen. The theorem \file{Joint184.reduction} uses the classification
and no exterior selection certificates.

\subsection*{One common problem or one problem per row}

Before choosing a row, the common pattern leaves
\[
 \underbrace{167}_{\text{within }A}
 +\underbrace{432}_{\text{crossing}}
 +\underbrace{113}_{\text{within }B}=712
\]
free colours. A contradiction from
these prescriptions would exclude the entire degree-24 case.
Compared with $\mathcal{J}_{190}$, the number of raw assignments
halves from $2^{713}$ to $2^{712}$. The new interior pattern replaces 19
prescriptions by 20 others. The count gives no estimate of solving time.

Alternatively, choose a row $g$ and prescribe $g^\ast$ on $A$.
Its 276 pairs include the 109 already fixed. This leaves
\[
       712-(276-109)=432+113=545
\]
free colours, exactly as for $\mathcal{J}_{190}$ after choosing a row.
The saving from $432+153=585$ to 545 in each row comes entirely
from $\outsidepattern{40}$.

\paragraph{What a refutation must establish.}
For a labelled graph $h$ on $A$, let $\rowformula{40}{h}$ require
both colours on every five-set after fixing the 42 pairs at the pivot, $h$
and $\outsidepattern{40}$. Then
\[
 \jointpattern\text{ has a good completion}
 \iff \exists\,g\text{ in the catalogue with }\rowformula{40}{g^\ast}
     \text{ satisfiable}.
\]
Indeed, the classification~\cite[Theorem~2.1]{am48} lets us reorder
the interior of any good completion to $g^\ast$ while keeping the
exterior fixed. Conversely, $g^\ast$ realises
$\insidepattern{109}$, so restoring the prescribed colours gives a good
completion. An exclusion proof must check the encoding and refute
the common problem or every required row. Appendix~\ref{formula}
gives the inequalities.

\newpage
\section{Three completion problems for \texorpdfstring{$R(5,5)$}{R(5,5)}}\label{strategy}
For $d\in\{22,23,24\}$, let $\task{d}$ ask for a good completion of
the pattern below. In each row the pivot $0$ has red degree $d$.
The interval must hold for the red degree of \emph{every} vertex.

\begin{center}
\small
\renewcommand{\arraystretch}{1.15}
\begin{tabular*}{.98\linewidth}{@{\extracolsep{\fill}}clcrr@{}}
\toprule
Problem & Prescribed pattern & Red degrees & Fixed & Free\\
\midrule
$\task{22}$ & Theorem~\ref{shore129}, $d=22$, $k=40$ & $[20,22]$ & 129 & 774\\
$\task{23}$ & Theorem~\ref{shore129}, $d=23$, $k=40$ & $[19,23]$ & 129 & 774\\
$\task{24}$ & $\jointpattern$ (Theorem~\ref{joint191}) & $[18,24]$ & 191 & 712\\
\bottomrule
\end{tabular*}
\end{center}

\begin{mainresult}
$R(5,5)=43$ if and only if none of $\task{22}$, $\task{23}$ and
$\task{24}$ has a solution. The equivalence also holds if we use
the two 115-pair patterns of Theorem~\ref{shore129} and $\mathcal J_{184}$
with the same degree intervals.
\end{mainresult}

\begin{proof}
A solution of any one problem is a good colouring of $K_{43}$, so
$R(5,5)>43$. This direction is unconditional.

Conversely, suppose $R(5,5)>43$ and choose a good colouring of $K_{43}$.
By Section~\ref{intro}, after a possible colour exchange some vertex has
red degree $D\in\{22,23,24\}$, the maximum over both colours.
All red degrees lie in $[42-D,D]$ because blue degrees are at most $D$.
For $D=22,23$, Corollary~\ref{maxshore} gives a solution of $\task{D}$.
For $D=24$, the classification of Angeltveit and McKay~\cite[Theorem~2.1]{am48}
covers the pivot's red neighbourhood. The permutation in
Theorem~\ref{joint191} realises $\jointpattern$ and preserves the degree bounds. Thus the absence of
solutions gives $R(5,5)\le43$. Exoo's construction~\cite{exoo} supplies
the opposite inequality. For the second triple use $k=33$ in
Corollary~\ref{maxshore} and the alternative in Section~\ref{jointproof}.
\end{proof}

\paragraph{Significance of the reduction.}
Using 40 prescribed pairs in place of 33 saves seven binary choices per shore.
For $d=22,23$ this leaves $774$ free pairs instead of $788$, reducing
the number of assignments by $2^{14}=16\,384$ in each case. For $d=24$
the change from $719$ to $712$ gives a factor of $2^7=128$.
These ratios compare two choices of representatives. They require
no nesting of the patterns and imply no running-time bound.

\paragraph{Formal statement.}
Lean checks the conditional equivalences \file{ThreeCases.baseline}
and \file{ThreeCases.verified}. Both require $R(4,5)\le25$ and
catalogue completeness. For the larger patterns,
\file{decoded_reduction} also derives exterior selection from
decoded evidence (Appendices~\ref{check}, \ref{release} and
\ref{decoded}). Two independent checkers verified the $2\,052$
earlier certificates and the $1\,584$ retained proofs outside the
Lean kernel. All three completion problems remain open.

\paragraph{Guide to the appendices.}
\begin{center}
\small
\renewcommand{\arraystretch}{1.12}
\begin{tabular*}{.98\linewidth}{@{\extracolsep{\fill}}llr@{}}
\toprule
Appendix & Argument or certificate & Page\\
\midrule
\ref{interiorchecks} & Interior permutations and limits of local changes & \pageref{interiorchecks}\\
\ref{baseproof} & The 33-pair construction and the sharp block bound & \pageref{baseproof}\\
\ref{strengthening} & From 34 to 40 exterior pairs & \pageref{strengthening}\\
\ref{conditional} & Exterior patterns under additional hypotheses & \pageref{conditional}\\
\ref{formula} & Encoding a row and the example for graph 341239 & \pageref{formula}\\
\ref{check} & Finite checks for the exterior argument & \pageref{check}\\
\ref{shores} & Degrees 22 and 23 with 115 or 129 fixed pairs & \pageref{shores}\\
\ref{release}--\ref{fresh39} & Reduced evidence and replay & \pageref{release}--\pageref{fresh39}\\
\ref{boardlist}--\ref{software} & Fixed edges, data and software & \pageref{boardlist}--\pageref{software}\\
\bottomrule
\end{tabular*}
\end{center}

\clearpage
\appendix
\counterwithin{theorem}{section}
\renewcommand{\theHtheorem}{\theHsection.\arabic{theorem}}
\section{Checking the interior pattern}\label{interiorchecks}

The file \file{r45_24.g6} contains $352\,366$ graph6 records.
Rows are numbered from zero. The local vertices of a row have
indices $0,\ldots,23$. In Lean, interior position $i\in A$ has
index $i-1$, so interior index $0$ denotes global position $1$.
The permutation $w_g$ chooses the vertex of row $g$ for each
position. The file
\file{a109.txt} uses the global labels in Figure~\ref{insidegrid}.
For $i<j$ it records $+(43i+j+1)$ for red and $-(43i+j+1)$ for blue.

\subsection{Certificate for Theorem~\ref{a109}}
For row $g_k$ of index $k$, abbreviate $w_{g_k}$ to $w_k$.
For each $i\in A$ and each original vertex $a$, bit $k$ of
$P_{ia}$ records $w_k(i)=a$. Bit $k$ of $G_{ab}$ records whether
$ab$ is red in $g_k$.
For each $i$, the vectors $P_{ia}$ as $a$ varies partition the row
indices. The same holds for each $a$ as $i$ varies. Hence every
$w_k$ is a bijection. The transported red bits for a pair $(i,j)$ are
\[
 C_{ij}=\bigvee_b\left(P_{jb}\wedge
           \bigvee_a(P_{ia}\wedge G_{ab})\right).
\]
Bit $k$ of $C_{ij}$ is the red adjacency bit of $g_k^\ast(i,j)$.
Lean checks both partition conditions and verifies that $C_{ij}$ is all ones for
each red prescription and all zeros for each blue one. This accounts
for $109\cdot352\,366=38\,407\,894$ colour tests.
\paragraph{From rows to bit vectors.}
The script \file{lean/check_interior.sh} generates orders and verifies
them independently against the catalogue. The checks compare the
transposed matrices bit by bit with the graphs and permutations.
The file \file{columns109.sha256} identifies the matrices.
In Lean, \file{Matrix.lean} imports the columns as natural numbers
and \file{Columns.lean} proves the bitwise calculation above. The kernel checks \file{A109.bijections}
and \file{A109.colours}. The conclusion \file{A109.all_rows}
concerns these data. An external check matches the columns to the
published file~\cite{data} identified in the next subsection.

\paragraph{Why the file is complete.}
Angeltveit and McKay~\cite[Theorem~2.1]{am48} give $352\,366$ isomorphism
classes. Independently of the order witnesses, \file{catalogue34.py}
decodes each row and searches for a red $K_4$ and a blue $K_5$ by
successively intersecting neighbourhoods. All $352\,366$ rows pass.
Canonical labelling of the red graphs with \file{pynauty} 2.8.8.1
gives $352\,366$ distinct canonical forms. We compare the full
canonical strings. Thus the rows inject into the classes and exhaust them.
Lean checks this last inference in \file{CatalogueCount.complete}.
The class bound, the two row checks and the file correspondence are external.

\paragraph{Example.}
For row 341239 the certificate maps global positions $1,\ldots,24$,
in order, to the following local catalogue indices in $\{0,\ldots,23\}$.
\[
 (3,23,11,12,9,20,5,21,15,17,0,18,16,7,19,10,14,6,22,1,4,13,2,8).
\]
Thus $w_g(1)=3$ and $w_g(2)=23$. For this row $g$, \file{A109.row341239} checks the colours and proves
that $g^\ast$ occurs exactly when $g$ does. Appendix~\ref{formula}
uses $g$ in its original order. The permutation $w_g$ transports
the crossing variables as well as the interior colours.

\newpage
\subsection{Data and verification of the joint reduction}
The SHA-256 digests below identify the catalogue file and the two
matrices used in the proof. Each matrix has $24^2$ bit vectors,
one per ordered pair of indices. Bit zero corresponds to the first
row. Each vector is stored in little-endian order, padded with zeros
to a multiple of 64 bits.
\begin{center}
\small
\begin{tabular}{@{}ll@{}}
\toprule
File & SHA-256\\
\midrule
Catalogue & \texttt{83ca4028f206b2fa4315ef219b8c2c57c7835209673dd8183d8fb4353bd4fdd0}\\
Adjacency & \texttt{bd34a7d72ef7687a0ba66576953efe2d0f18477247f943c09305ea622d19c51e}\\
Images & \texttt{c6a92dd8a30355480edab5af37cbb81965bcfb59082e138e64e7dd7a04f3fbe7}\\
\bottomrule
\end{tabular}
\end{center}

\paragraph{The joint pattern.}
The declaration \file{Joint191.layout} checks distinctness and
the count in Section~\ref{jointstatement}. The forward implication
\file{Joint191.realize} takes \file{Complete catalogue} and
\file{Common40.Selection}. The reverse implication
\file{Joint191.recover} takes neither. The theorem
\file{Joint191.reduction} is an equivalence about graph
completions. A refutation of a serialised 712-variable instance
would also require checking its encoding against that statement.
For the row-by-row route, \file{A109.extension} connects the
chosen orders to the 545-variable inequalities.

\subsection{Two finite exclusions for the interior pattern}\label{edittests}
Write $S=\insidepattern{109}$. A prescription specifies both an
unordered pair and its colour. Each test below permits a new
permutation on each catalogue row.

\paragraph{Direct additions.}
There are $2\cdot167=334$ ways to colour one more pair.
We partition these choices into seven groups. For each group
a SAT instance asks whether the indicated row admits a permutation
realising $S$ and at least one member of the group.
\begin{center}
\small
\begin{tabular}{@{}lrrrrrrr@{}}
\toprule
Row (zero-based) & 269121 & 61426 & 188769 & 2646 & 38108 & 265535 & 199479\\
Group size & 167 & 90 & 43 & 20 & 7 & 4 & 3\\
\bottomrule
\end{tabular}
\end{center}
Each refutation excludes the entire group on one row, which
suffices to rule out every member as a common addition.

\paragraph{Replacing one prescription by two.}
After releasing one prescription, choose two new colours on
distinct available pairs. Either both pairs were free, or one
colour reverses the released prescription. Restoring the old
colour amounts to a direct addition. There are therefore
\[
 109\left(4\binom{167}{2}+2\cdot167\right)=6\,079\,802
\]
exchanges to test. On 34 selected rows, we enumerate all orders
disagreeing with $S$ at most once. A separate SAT refutation per
row proves that its list is exhaustive. The lists contain
$8\,549$ orders in total. We use them to intersect the sets of
possible exchanges across the 34 rows.

\newpage
\subsection{How far must the interior pattern change?}

Call a pattern \emph{common} if every catalogue row admits an
ordering realising it. Comparisons count signed prescriptions in
the same positions. Reversing a colour therefore counts as an
omission and an addition.

\begin{proposition}[Local obstruction]\label{twochanges}
Given the two exclusions of Appendix~\ref{edittests}, every common
interior pattern with more than 109 prescriptions omits at least
two prescriptions of $\insidepattern{109}$.
\end{proposition}
\begin{proof}
Every subset of a common pattern is common. A larger pattern
containing $S$ would give a direct addition by retaining just one
extra prescription. If it omitted exactly one member of $S$, it
would have at least two prescriptions outside $S$. Those two
together with the other 108 members of $S$ would give a common
exchange. The two exclusions rule out these possibilities.
\end{proof}

\paragraph{Checking the exclusions.}
For direct additions we run \file{extension_sat.py} with pattern
size 109 and check each formula against \file{extensions109.txt}.
For exchanges we run \file{exchange106.py} with the same size and
compare the digests with \file{exchange109.txt}. Both scripts are
in \file{lean/scripts/interior}. Each uses a $24\times24$
permutation matrix. The direct test selects at least one candidate
addition. The exchange test permits at most one violation of $S$
and excludes every listed order by negating its 24 image entries
in one clause.

To test a release of $d\in S$, keep the orders that agree with
$S$ except possibly at $d$. Both new colours must occur in the
same order on that row. Different rows may use different orders.
The first two rows leave $462\,513$ exchanges. After 33 rows,
only one remains. Row 56740 excludes it.

For the seven direct and 34 exchange tests, respectively, the
independent checker \file{rup34.cpp} verified $129\,933$ and
$14\,561\,153$ reverse unit propagation additions, including a
derivation of the empty clause for every input. The translation to
clauses and the intersection of the exchange sets are external
to Lean.

\paragraph{Scope of the result.}
The theorem \file{A109.two_changes} takes two premises,
\file{DirectBlocked} and \file{ExchangeBlocked}. Theorems~\ref{joint191}
and~\ref{a109} use neither premise.
The audit of the interior construction is in \file{Reimport109.lean}.
For the joint reduction see \file{ReimportJoint191.lean}, and for
the local obstruction see \file{ReimportObstruction109.lean}.
Each audit checks for unfinished proofs and prints the theorem
types and axiom dependencies.

\paragraph{A stronger conditional bound.}
Two further exclusions concern replacing two signs by three
and three by four. Assuming \file{DoubleBlocked} and
\file{TripleBlocked} as well as the two preceding exclusions,
\file{A109.overlap_any_order}
bounds the overlap of any larger common pattern with $S$ by
105 prescriptions, even after relabelling. These bounds do not
exclude a different 110-pair pattern. For comparison, $S$ retains
89 of the 108 prescriptions in the previous pattern, dropping
19 and adding 20.

\clearpage
\section{The 33-pair construction and its block bound}\label{baseproof}
Throughout Appendices~\ref{baseproof}--\ref{conditional}, the exterior
is an admissible colouring of $K_{18}$. The centre $v$ is placed
at $25$ in $B=\{25,\ldots,42\}$. Degrees are measured within $B$
unless a smaller set is specified.
Here we prove the 33-pair result entirely in Lean, without using
the order-24 classification or Theorem~\ref{joint40}.

\begin{theorem}[A common pattern on $K_{18}$]\label{main}
Let $H$ be a red--blue colouring of $K_{18}$ with no red $K_5$ and
no blue $K_4$. There is a bijection $\sigma:B\to V(H)$ such that
$H(\sigma(i),\sigma(j))$ has the prescribed colour for every one
of the 19 red and 14 blue pairs in Table~\ref{pairs}.
\end{theorem}

\begin{corollary}[Exterior normalisation]\label{rooted}
Let $G$ be a good colouring of $K_{43}$ with red neighbourhood
$A=\{1,\ldots,24\}$ at $0$. Some permutation $\pi$ fixing
$\{0\}\cup A$ pointwise realises Table~\ref{pairs} in the colouring
$G^\pi(i,j)=G(\pi(i),\pi(j))$.
\end{corollary}
\begin{proof}
The exterior $B$ contains no red $K_5$. A blue $K_4$ in $B$
would form a blue $K_5$ with $0$.
Apply Theorem~\ref{main} to $G[B]$ and extend $\sigma$ by the identity
on $\{0\}\cup A$.
\end{proof}

\subsection{The exterior pattern}\label{pattern}
Once we specify the pivot and the labelled red neighbourhood, the
unassigned pairs are the $24\cdot18=432$ pairs joining $A$ to $B$ and
the $\binom{18}{2}=153$ pairs inside $B$. Write $\outsidepattern{33}$ for the partial
colouring of $B$ in Table~\ref{pairs}. For example, the first row
prescribes fourteen edges at vertex 25. Its three edges to vertices
40, 41 and 42 remain free.

\begin{table}[h]
\centering\small
\renewcommand{\arraystretch}{1.16}
\begin{tabular}{@{}l l l@{}}
\toprule
Part & Red pairs & Blue pairs\\
\midrule
Centre $25$ & $25$ to $26,\ldots,33$ & $25$ to $34,\ldots,39$\\
$U$ & $(26,29),(26,30)$ & $(26,27),(26,28)$\\
& $(27,31),(27,32)$ & $(29,31),(29,33)$\\
$W$ & $(34,36),(34,37)$ & $(34,35),(36,38)$\\
& $(35,38),(36,37)$ & \\
$T$ & $(40,41),(40,42),(41,42)$ & none\\
Links & none & $(34,40),(26,41)$\\
\bottomrule
\end{tabular}
\caption{The initial 33-pair pattern $\outsidepattern{33}$ of Theorem~\ref{main}, with 19 red and 14 blue pairs.}
\label{pairs}
\end{table}
\noindent
When we relabel $B$, the crossing edges move with their exterior
endpoints. This preserves all five-vertex colour patterns up to
permutation. In particular, requiring $(25,26)$ to be red chooses
a representative of an extension even if that edge was blue in the
original labelling. Figure~\ref{grid} shows the stronger construction of Appendix~\ref{sec40}.

\paragraph{Proof outline.}
A centre $v$ of red degree $8\le d\le11$ and a red triangle $T$ containing
$d-8$ red neighbours of $v$ leave eight red and six blue neighbours
outside $T$. We prescribe $14+3$ pairs at the centre and in the triangle,
then $8+6$ inside the blocks of Table~\ref{pairs} or $12+7$ in Figure~\ref{grid}. We choose the block labellings
jointly with two blue links to distinct vertices of $T$. Figure~\ref{grid} also requires a red link to each of those vertices.

\newpage
\subsection{Finding a centre}\label{centresec}
Call a vertex \emph{low} if its red degree is at most 7, \emph{high}
if its red degree is at least 12, and a \emph{centre} if its red
degree lies between 8 and 11 inclusive.

We recall the small Ramsey bounds used below. Among six vertices,
one vertex has three neighbours of the same colour. Either an edge of
that colour joins two of them or all three form a triangle in the other
colour. Thus $R(3,3)\le6$. On nine vertices with no red triangle and
no blue $K_4$, each vertex has at most three red neighbours, since
they are pairwise blue. It has at most five blue neighbours by the
six-vertex bound. Every red degree would therefore be three, contrary
to parity. This proves $R(3,4)\le9$. On eighteen vertices any vertex
has at least nine neighbours in one colour. Applying the nine-vertex
bound within that set gives $R(4,4)\le18$.

\begin{lemma}\label{gap}
If every vertex of $B$ is low or high, then the low vertices contain
a blue triangle or the high vertices contain a red $K_4$.
\end{lemma}
\begin{proof}
Let $L,H$ be the sets of low and high vertices, and put $h=|H|$. Suppose
that neither configuration occurs. We count the blue edges between
$L$ and $H$ in two ways.

Each vertex in $L$ has at least ten blue neighbours. At most four of
these can lie in $L$. Indeed, among any five there must be a blue edge,
since $B$ has no red $K_5$. Such an edge together with the original
vertex would form a blue triangle in $L$. Therefore the number $b(L,H)$
of crossing blue edges is at least $6(18-h)$.

For $x\in H$, let $d_H(x)$ denote its red degree in $H$. Of its at
most five blue neighbours, exactly $h-1-d_H(x)$ lie in $H$.
The red graph on $H$ is $K_4$-free, so Tur\'an's theorem gives
$\sum_{x\in H}d_H(x)\le 2h^2/3$. It follows that
\[
 6(18-h)\le b(L,H)\le
 \sum_{x\in H}\bigl(6-h+d_H(x)\bigr)\le 6h-\tfrac13 h^2.
\]
Rearranging gives $(18-h)^2\le0$, hence $H=B$. This contradicts
$R(4,4)\le18$, since $H$ has no red $K_4$ and $B$ has no blue $K_4$.
\end{proof}

\begin{lemma}[Exterior centre]\label{centre}
Some vertex of $B$ has red degree between $8$ and $11$ inclusive.
\end{lemma}
\begin{proof}
Suppose otherwise. By Lemma~\ref{gap} we can distinguish a blue triangle
of low vertices or a red four-clique of high vertices. In the first case
let $t=3$, and in the second let $t=4$. Number the distinguished vertices
first. For each remaining vertex record its $t$ red adjacency bits to
the distinguished vertices, followed by a bit indicating whether it is
high. Order these words lexicographically from largest to smallest,
breaking ties arbitrarily.

This ordering reduces the problem to two finite systems of clauses.
In each system we require the distinguished clique with the specified
degrees, the degree gap at all vertices, and the absence of red
five-cliques and blue four-cliques. The ordering loses no colouring,
since it is obtained by a permutation of the remaining vertices.
Appendix~\ref{check} gives the encoding and the verification of the two
resolution refutations. Both systems yield the empty clause.
\end{proof}

\noindent
The degree interval guarantees at least eight red and six blue
neighbours of the centre. Choosing these neighbours arbitrarily could
leave three vertices that fail to form a red triangle. We therefore
choose the triangle first.

\newpage
\subsection{The triangle and the first 32 pairs}\label{triangle}
For a centre $v$ put $X=N_{\red}(v)$, $Y=N_{\blue}(v)$ and $d=|X|$.
Then $|Y|=17-d$. The set $X$ has no red $K_4$ and $Y$ has no blue
triangle, since either clique would extend through $v$. Call a red
triangle $T$ avoiding $v$ \emph{admissible for $v$} if $|T\cap X|=d-8$.

\begin{lemma}\label{three}
Every centre $v$ admits such a triangle $T$. The remaining blocks
$U=X\setminus T$ and $W=Y\setminus T$ have sizes 8 and 6, respectively.
\end{lemma}
\begin{proof}
For $d=8$ we need a triangle in $Y$. It exists by $|Y|=9$ and
$R(3,3)\le6$. For $d=11$ we need a triangle in $X$. It exists by
$R(3,4)\le9$, since $B$ contains no blue $K_4$.

For $d=9$ we need one vertex in $X$ and two in $Y$. By $R(4,3)\le9$
there is a blue triangle $L$ in $X$. Every vertex of $Y$ has a red
neighbour in $L$, since otherwise it would complete a blue $K_4$.
As $|Y|=8$, some vertex of $L$ has at least three red neighbours in $Y$.
Two of them are joined in red because $Y$ has no blue triangle.

For $d=10$ we need two vertices in $X$ and one in $Y$. If some vertex
of $Y$ has at least four red neighbours in $X$, two of them are joined
in red because $B$ has no blue $K_4$. Otherwise choose a blue edge $xy$
in $Y$, which exists since $|Y|=7$ and $B$ has no red $K_5$. Together
$x$ and $y$ have at most six distinct red neighbours in $X$. Their common
blue neighbourhood in $X$ therefore contains at least four vertices.
Two of these form a blue edge since $X$ has no red $K_4$. This gives
a blue $K_4$ with $x,y$, a contradiction.
\end{proof}

\paragraph{The independent blocks.}
Assign $v$ to position 25 and $T$ to positions 40--42. Assign the
vertices of $X\setminus T$ and $Y\setminus T$ to positions 26--33 and
34--39, respectively. This realises the centre and triangle rows of
Table~\ref{pairs}. Within each of the two blocks we may still permute
the vertices freely.

We impose the remaining pairs one at a time. For example, the first
requirement in the eight-vertex block is a blue pair at $(26,27)$.
Among any four vertices of this block some pair is blue, since four
mutually red vertices would form a red $K_5$ with the centre. Moving the
endpoints of that pair to 26 and 27 preserves the centre edges.

At subsequent stages the permutation must also preserve all previously
prescribed colours. The finite case trees in \file{CommonArrange.lean}
certify these choices. Each internal node considers both colours of
an undecided pair. Each leaf either exhibits a red $K_5$ or a blue
$K_4$ in $B$, or supplies a permutation preserving the earlier colours
and realising the new one. Appendix~\ref{check} details the checks.
Composing these permutations realises the first 31 pairs of Table~\ref{pairs}.

\smallskip
\noindent\textit{A first blue link.}
The pair $\{34,36\}$ is red and $T=\{40,41,42\}$ is a red triangle.
If all six pairs between them were red, these five vertices would form a
red $K_5$. Choose a blue pair $xy$ with $x\in\{34,36\}$ and $y\in T$.
The product of disjoint transpositions
\[
                  (34\;36)(35\;38)
\]
preserves the first 31 prescriptions. In the six-vertex block it
interchanges the two prescribed blue pairs and the two red pairs
incident with 37, fixing the other two red pairs setwise.
Use this permutation if $x=36$, and permute $T$ to put $y$ at 40.
These operations preserve all earlier prescriptions and put a blue
pair at $(34,40)$. This proves the 32-pair result. To place a second
link we return to the unordered blocks.

\newpage
\subsection{Two blue links with distinct endpoints}\label{two}
Put $U=X\setminus T$ and $W=Y\setminus T$. Call a vertex of $U$
\emph{eligible} if some ordering realising the eight-vertex row of
Table~\ref{pairs} places it at 26. Define eligibility in $W$ using the
six-vertex row and position 34. Different eligible vertices may require
different orderings. Write $P\subseteq U$ and $Q\subseteq W$ for the
two sets of eligible vertices.

\begin{lemma}[Choice of endpoints]\label{eligible}
In every colouring of $U$ with no monochromatic $K_4$, $|P|\ge5$.
In every colouring of $W$ without a red $K_5$ or a blue $K_3$, $|Q|\ge4$.
\end{lemma}
\begin{proof}
We show by resolution that every four vertices of $U$ and every three
vertices of $W$ include an eligible vertex. Relabel the proposed set as
the first $n/2$ vertices of the block of order $n$. Use one Boolean
variable $x_{ij}=x_{ji}$ per pair, with 1 for red and 0 for blue. Forbid the indicated cliques.
For each bijection $f$ from the block positions to the vertices that
sends the distinguished position into the first half, include the clause
\[
 \bigvee_{ij\in E_{\red}}\neg x_{f(i)f(j)}
 \quad\lor\quad
 \bigvee_{ij\in E_{\blue}} x_{f(i)f(j)},
\]
where $E_{\red},E_{\blue}$ are the required red and blue pairs of the block. This
clause says precisely that $f$ fails to realise the pattern. If no vertex in the designated half were eligible,
the colouring would satisfy every clause.

After removing duplicate clauses, the two refutations have the following
sizes. Lean checks each starting clause and resolution step using
the method of Appendix~\ref{check}.
\begin{center}
\small
\begin{tabular}{@{}lrrrr@{}}
\toprule
Block & Edge bits & Clique clauses & Ordering clauses & Resolution steps\\
\midrule
$U$ & 28 & 140 & $20\,160$ & $129\,739$\\
$W$ & 15 & 26 & 288 & $1\,271$\\
\bottomrule
\end{tabular}
\end{center}
Both derivations end in the empty clause. The ineligible vertices
therefore number fewer than $n/2$, proving the two bounds.
\end{proof}

\begin{proof}[Proof of Theorem~\ref{main}]
Choose $v,T$ as in Lemmas~\ref{centre} and~\ref{three}. The blocks
satisfy the hypotheses of Lemma~\ref{eligible}. Each of $P,Q$ contains
a red pair since neither contains a blue $K_4$. Each therefore has a
blue edge to $T$, since otherwise that red pair and $T$ form a red $K_5$.

Suppose the two links cannot use distinct endpoints in $T$. Then all
blue edges from $P\cup Q$ to $T$ end at one vertex of $T$. The other
two vertices of $T$ are joined in red to every vertex of $P\cup Q$.
This union has at least nine vertices and no blue $K_4$, so it contains
a red triangle by $R(3,4)\le9$. This triangle and the two vertices of $T$ form a red $K_5$, a contradiction.

Choose disjoint blue links from $P$ and $Q$ to $T$. Put their endpoints
at $(26,41)$ and $(34,40)$ respectively. Eligibility supplies the two
block orderings independently, and the remaining triangle vertex goes
to 42. All centre and triangle colours are preserved.
\end{proof}

\newpage
\subsection{Sharpness of the independent-block construction}\label{sharp}

Keep the 14 prescribed pairs incident with the centre and the three
edges of the reserved red triangle. How many further pairs can we
prescribe inside $X\setminus T$ and $Y\setminus T$? We require each
block to work for \emph{every} colouring satisfying its own clique
restrictions, whether or not it extends to the full exterior.

A pattern is \emph{universal} for a class of colourings if every
colouring in the class admits one labelling realising all its
prescriptions. We specify a colouring by its red graph. The symbol
$\sqcup$ denotes disjoint union, with all pairs between components
blue. In particular, $2K_3=K_3\sqcup K_3$.

\begin{proposition}[Six vertices]\label{sixsharp}
For colourings of $K_6$ with no red $K_5$ and no blue $K_3$, a universal
pattern prescribes at most four red and two blue pairs. Both bounds
are attained simultaneously.
\end{proposition}
\begin{proof}
Consider $K_3\sqcup K_3$ and $K_4\sqcup K_2$. Both are admissible,
since neither contains a five-clique and each has independence number
two. Any five edges of the first graph contain two vertex-disjoint
paths on three vertices. The second graph cannot contain two such
paths, since both would have to lie in the four-clique. Thus at most
four red pairs can be prescribed. For blue, delete two disjoint edges
from the red $K_6$. Every five-set contains a deleted edge, and the
two blue edges form a matching. This gives the bound of two.
The six-vertex row of Table~\ref{pairs} attains both bounds.
\end{proof}

\begin{proposition}[Eight vertices]\label{eightsharp}
For colourings of $K_8$ with no monochromatic $K_4$, a universal
pattern prescribes at most four pairs of each colour. Both bounds
are attained simultaneously.
\end{proposition}
\begin{proof}
First consider $K_3\sqcup K_3\sqcup K_2$, which has clique and
independence numbers three. Next take the eight-cycle with all four
antipodal edges added. This graph has no triangle. The only independent
four-sets of the cycle are the two alternating sets, and both contain
antipodal edges. Thus the prescribed red graph must be a triangle-free
subgraph of $K_3\sqcup K_3\sqcup K_2$. Five red pairs would require
two edges from each triangle and the edge of the $K_2$, meeting all
eight vertices.

Finally consider $\overline{C_7}\sqcup K_1$. Its clique number is three
because $C_7$ has independence number three. Its independence number
is also three. The isolated vertex rules out a red pattern meeting
all eight vertices. Interchanging colours gives the blue bound.
The eight-vertex row of Table~\ref{pairs} attains both bounds.
\end{proof}

\paragraph{Attainment and scope.}
To check attainment, restrict the permutation trees of
Appendix~\ref{triangle} to the block in question. Each permutation maps
that block to itself. At a contradiction involving the centre, deleting
the centre leaves a forbidden red $K_4$ in the eight-vertex block or a
forbidden blue $K_3$ in the six-vertex block. Lean checks these
restrictions at every leaf. Thus the two patterns work independently,
and the exact maximum in this construction is
$14+3+(4+2)+(4+4)=31$.
\paragraph{The unrestricted problem.}
Let $M_{18}$ be the maximum number of pairs in a pattern universal
for all admissible colourings of $K_{18}$. The last step of Theorem~\ref{main} gives
\[
                         M_{18}\ge 33.
\]
The two links join different blocks to the reserved triangle.
Neither is allowed in the independent construction.
We improve this bound by choosing the centre more carefully.

\clearpage
\section{From 34 to 40 exterior pairs}\label{strengthening}
Each table gives a complete pattern $\outsidepattern{k}$. The next
pattern may change earlier prescriptions. Sans-serif labels such as
$\mathsf{A}_9$ name finite tests for the current construction unless
an earlier check is cited.
\subsection{A universal pattern with 34 pairs}\label{strong}

There is a cost to choosing the centre first. The six remaining blue
neighbours can induce two disjoint red triangles with every edge
between them blue. In this configuration every red degree is two,
so position 34 cannot have three prescribed red neighbours.
We choose the centre and the triangle together to avoid this obstruction.

\begin{theorem}[Computer-assisted bound]\label{bound34}
Every colouring of $K_{18}$ without a red $K_5$ or a blue $K_4$ admits
the same 20 red and 14 blue pairs of Table~\ref{table34}. In particular,
$M_{18}\ge34$.
\end{theorem}

\begin{table}[h]
\centering\small
\begin{tabular}{@{}lll@{}}
\toprule
Part & Red pairs & Blue pairs\\
\midrule
Centre $25$ & $25$ to $26,\ldots,33$ & $25$ to $34,\ldots,39$\\
$U$ & $(26,27),(26,28)$ & $(26,30),(27,29)$\\
 & $(29,30),(32,33)$ & $(28,33),(29,32)$\\
$W$ & $(34,36),(34,37),(34,39)$ & $(34,35),(36,38)$\\
 & $(35,38),(36,37)$ & \\
$T$ & $(40,41),(40,42),(41,42)$ & \\
Links & & $(34,40),(30,41)$\\
\bottomrule
\end{tabular}
\caption{The 34-pair pattern $\outsidepattern{34}$. The extra red pair is $(34,39)$.
The eight-vertex block and its link change as well.}\label{table34}
\end{table}

\begin{lemma}[Joint selection]\label{selection}
There exist a vertex $v$ with red neighbourhood $X$ and blue
neighbourhood $Y$, and a red triangle $T$ disjoint from $v$, such that
$|X\setminus T|=8$, $|Y\setminus T|=6$ and the red graph on
$Y\setminus T$ is not $2K_3$.
\end{lemma}

\begin{proof}
Suppose the conclusion fails. By Lemma~\ref{centre}, some vertex has
red degree $d$ between 8 and 11. For \emph{each} such vertex take
a triangle as in Lemma~\ref{three}. The remaining six vertices of
$Y$ must consist of red triangles $C,E$ with all cross pairs blue.
We derive restrictions on every possible degree in this interval.

\emph{Degree 8.} Here $Y$ consists of $C,E,T$. Some two triangles have
a red edge between them, since $Y$ contains no blue triangle. Reserving
the third leaves a connected red graph on six vertices, a contradiction.

\emph{Degree 9.} Write $Y\cap T=\{u,w\}$. By $R(4,3)\le9$ there
is a blue triangle $L$ in $X$. Each vertex of $C\cup E$ has a red
neighbour in $L$. If each member of $L$ sees at most one vertex in
each triangle in red, the red edges from $L$ to each of $C,E$
form a perfect matching. The two partners of any member of $L$,
together with the other two members, give a blue $K_4$.
Thus a member of $L$ forms a red triangle with two vertices of,
say, $C$. Reserve this triangle instead. If the remainder is still
$2K_3$, both $u,w$ are blue to all of $E$. Neither can be blue to
any vertex of $C$, as this would give a blue triangle in $Y$.
Then $C\cup\{u,w\}$ is a red $K_5$.

\emph{Degree 10.} Write $Y\cap T=\{z\}$. The absence of a blue
triangle in $Y$ forces $z$ to be red to all of one triangle, say $C$.
Call $y\in Y$ usable if two of its red neighbours in $X$ are joined
in red. A usable vertex can be removed from $Y$ by reserving the
corresponding triangle. No vertex of $E$ is usable, since its removal
would leave the red $K_4$ on $C\cup\{z\}$. If $z$ has a red neighbour
in $E$, removing any vertex of $C$ leaves a connected red graph.
Then no vertex of $C$ is usable either. Each unusable vertex has at
most three red neighbours in $X$, as these neighbours are pairwise
blue. A vertex of $C$ and a vertex of $E$ would have at least
$10-3-3=4$ common blue neighbours in $X$. Two of these are joined in
blue because $X$ has no red $K_4$. This gives a blue $K_4$.
Consequently the red graph on $Y$ is $K_3\sqcup K_4$ and all three
vertices of its smaller component are unusable.

\emph{Degree 11.} The triangle lies in $X$, so $Y$ itself induces
$2K_3$. In particular, at both degrees 10 and 11 the red graph on
the blue neighbours has no induced path on three vertices.

\paragraph{Two finite exclusions.}
We first exclude a degree-10 vertex and then a degree-11 vertex.
In each test use local indices $0,\ldots,17$ for $B$, giving
the specified vertex index 17. Put $n=17-d$. Fix its blue neighbours at
$0,\ldots,n-1$ and its red neighbours at $n,\ldots,16$. In the blue
neighbourhood prescribe a red triangle on $0,1,2$, a red clique on
the remaining vertices and blue edges between the cliques. For $d=10$
forbid red triangles with one vertex in $\{0,1,2\}$ and two in $X$.
In both cases forbid all red five-cliques and blue four-cliques.

For $d=10$ impose the following disjunction on each vertex of $Y$.
For $d=11$ impose it on every vertex other than 17. A vertex must have
red degree at most 7, red degree at least 12, or red degree between
$d$ and 11 with no induced red path on three vertices in its blue
neighbourhood. The first check uses the exclusions of 8 and 9.
The second additionally uses the exclusion of 10 by the first check.
These are necessary conditions only, which suffice for refutation.

\begin{center}
\small
\begin{tabular}{@{}rrrr@{}}
\toprule
$d$ & CNF variables & Clauses & Checked additions\\
\midrule
10 & $2\,268$ & $30\,050$ & $15\,120$\\
11 & $4\,877$ & $55\,598$ & $2\,004\,856$\\
\bottomrule
\end{tabular}
\end{center}
Both checks derive the empty clause by reverse unit propagation
(Appendix~\ref{check}). This eliminates every possible degree of
the centre supplied by Lemma~\ref{centre}.
\end{proof}

\begin{proof}[Proof of Theorem~\ref{bound34}]
Choose $v,T$ by Lemma~\ref{selection}. In $U=X\setminus T$ let $P$
be the vertices that can occupy position 30 in the new eight-vertex
row. In $W=Y\setminus T$ let $Q$ be the vertices that can occupy 34
in the new six-vertex row. The following two finite statements are
checked by resolution in Lean.

\begin{enumerate}
\item $|P|\ge7$. Forbid monochromatic four-cliques on eight vertices.
If two vertices are ineligible, label them first and second.
Forbid every placement of the $U$ pattern that sends position 30
to either vertex. The resulting clauses give a contradiction.
\item $Q$ contains a red pair. Forbid red five-cliques, blue triangles
and a blue $K_{3,3}$ on six vertices. The latter condition is valid
because a blue $K_{3,3}$ would force all within-part pairs red.
For each of a collection of pairs of orderings, forbid both orderings
realising the $W$ row with their images of 34 joined in red.
Resolution again gives a contradiction.
\end{enumerate}

Both $P$ and $Q$ contain a red pair, so each has a blue edge to $T$.
If distinct endpoints in $T$ were impossible, the other two vertices
of $T$ would be red to all of $P\cup Q$. This union has at least
nine vertices and no blue $K_4$, hence contains a red triangle.
The resulting red $K_5$ is impossible. Assign the two endpoints in
$T$ to 41 and 40 respectively and choose the witnessing orderings
within $U,W$. This realises every pair in Table~\ref{table34}
simultaneously.
\end{proof}

After the 42 pairs at the pivot and the interior are fixed, $\outsidepattern{34}$
leaves $432+(153-34)=551$ free pairs. Its row for $W$ works because
Lemma~\ref{selection} excludes an obstruction permitted in the
independent-block construction.

\newpage
\subsection{A universal pattern with 35 pairs}\label{sec35}
We now choose the centre and the reserved triangle to control
\emph{both} remaining blocks. This lets us prescribe one more red pair
inside the eight-vertex block. The two blue links still use distinct
vertices of the reserved triangle.

\begin{theorem}[Computer-assisted bound]\label{bound35}
Every red--blue colouring of $K_{18}$ avoiding a red $K_5$ and a blue
$K_4$ admits a labelling realising the 21 red and 14 blue pairs in
Table~\ref{table35}. Thus $M_{18}\ge35$.
\end{theorem}

\begin{table}[ht]
\centering\small
\begin{tabular}{@{}lll@{}}
\toprule
Part & Red pairs & Blue pairs\\
\midrule
Centre $25$ & $25$ to $26,\ldots,33$ & $25$ to $34,\ldots,39$\\
$U$ & $(26,27),(26,28),(27,33)$ & $(26,29),(26,32)$\\
 & $(29,30),(32,33)$ & $(27,30),(28,33)$\\
$W$ & $(34,36),(34,37),(34,39)$ & $(34,35),(36,38)$\\
 & $(35,38),(36,37)$ & \\
$T$ & $(40,41),(40,42),(41,42)$ & \\
Links & & $(34,40),(26,41)$\\
\bottomrule
\end{tabular}
\caption{The 35-pair pattern $\outsidepattern{35}$. Compared with Table~\ref{table34},
the row for $U$ changes and its blue link now starts at 26.}\label{table35}
\end{table}

Use $v,d,X,Y,T,U,W$ as in Appendix~\ref{triangle}. Thus whenever
$T$ is admissible for $v$, the blocks $U$ and $W$ have sizes 8 and 6.
An \emph{isolated triangle} in $U$ is a red triangle with all 15 pairs
to the other five vertices blue. A \emph{weak cut} in $W$ partitions
it into two triples with at most one red pair between them. Each
triple is red. Indeed, the endpoints of any blue pair in a triple
would have a common blue neighbour across the cut, giving a blue
triangle in $Y$.

\begin{lemma}[Simultaneous selection]\label{joint35}
Under the hypotheses of Theorem~\ref{bound35}, some centre and admissible
triangle leave no isolated triangle in $U$ and no weak cut in $W$.
\end{lemma}
\begin{proof}
Suppose every choice leaves at least one obstruction. By
Lemmas~\ref{centre} and~\ref{three} a centre exists and every centre
has an admissible triangle. We give the logical order of the finite
exclusions here and their encodings in Appendix~\ref{check}.

At degrees 11 and 10, checks $\mathsf{I}_{11},\mathsf{I}_{10}$ exclude the possibility
that every admissible triangle leaves an isolated triangle in $U$.
Consequently at least one choice leaves a weak cut in $W$.
At degrees 8 and 9 the tests $\mathsf{Y}_8,\mathsf{Y}_9$ rule out the possibility that every choice leaves a weak cut. Thus at least one choice leaves an isolated triangle
in $U$. These statements hold for each centre separately.

Every vertex therefore satisfies one of the following conditions.
\begin{itemize}\setlength{\itemsep}{0pt}
\item Its red degree is at most 7 or at least 12.
\item It has degree 8 or 9 and eight red neighbours inducing a graph
with an isolated triangle.
\item It has degree 10 or 11 and six blue neighbours with a weak cut.
\end{itemize}
Checks $\mathsf{C}_9,\mathsf{C}_{10}$ now exclude a centre of the indicated degree
having an admissible triangle that leaves no isolated triangle in $U$.
This rules out degree 10 by $\mathsf{I}_{10}$. At degree 9 it forces an isolated
triangle for every choice. Check $\mathsf{A}_9$ excludes this last possibility,
allowing degree 11 at the other vertices. Check $\mathsf{A}_8$ then eliminates
degree 8.

Now apply Lemma~\ref{selection}. Its centre must have degree 11.
Here $W=Y$ regardless of the triangle. By $\mathsf{I}_{11}$, $Y$ has a weak
cut, but by Lemma~\ref{selection} it is not two disjoint red triangles.
Thus the cut has exactly one red crossing pair. Check $\mathsf{B}_{11}$ excludes
this configuration. Other degree-11 vertices may still have zero or
one red pair across their cuts in this check.
\end{proof}

\begin{proof}[Proof of Theorem~\ref{bound35}]
Take $v,T$ from Lemma~\ref{joint35}. Let $P\subseteq U$ and $Q\subseteq W$
be the possible occupants of 26 and 34 in orderings satisfying the
respective internal rows of Table~\ref{table35}. Two finite lemmas
checked in Lean give
\[
 |P|\ge5,\qquad \bigl(|Q|\ge4\quad\text{or}\quad Q\text{ contains a red triangle}\bigr).
\]
Indeed, $U$ avoids
both colours of $K_4$ and has no isolated triangle, while $W$ avoids
a red $K_5$, a blue triangle and a weak cut.

If $|Q|\ge4$, the argument of Appendix~\ref{two} gives the two blue
links to distinct vertices of $T$. Otherwise let $D\subseteq Q$ be a red
triangle. There is a blue pair from $P$ to $T$, since four vertices
of $P$ contain a red pair. There is also a blue pair from $D$ to $T$.
If no two such links have distinct endpoints in $T$, both families
can reach only a single vertex of $T$ in blue. The other two vertices
then form a red $K_5$ with $D$. This contradiction supplies the two
links. Order the blocks using the chosen occupants, and send their
respective endpoints in $T$ to 41 and 40.
\end{proof}

The pattern $\outsidepattern{35}$ leaves $153-35=118$ free exterior
pairs and hence $432+118=550$ free pairs per labelled neighbourhood.

\paragraph{Applying the pattern to a prescribed neighbourhood.}
In a good colouring with red degree 24 at the pivot, the exterior
has no blue $K_4$, since its four vertices would form a blue $K_5$
with the pivot. Apply Theorem~\ref{bound35} there and extend the
permutation by the identity on the pivot and its red neighbours.
This preserves the prescribed labelled graph. Conversely, any good
completion respecting Table~\ref{table35} is already an extension
of that graph. Thus we may substitute all 35 constants in the
five-vertex inequalities without splitting into cases.

\newpage
\subsection{A universal pattern with 36 pairs}\label{sec36}

We retain the block sizes and the two links of $\outsidepattern{35}$
and prescribe blue $(30,32)$ inside $U$. This may require a new
choice of centre and triangle.

\begin{theorem}[Computer-assisted bound]\label{bound36}
Every red--blue colouring of $K_{18}$ with no red $K_5$ and no blue
$K_4$ admits a labelling satisfying all 21 red and 15 blue
prescriptions in Table~\ref{table36}. In particular $M_{18}\ge36$.
\end{theorem}

\begin{table}[ht]
\centering\small
\begin{tabular}{@{}lll@{}}
\toprule
Part & Red pairs & Blue pairs\\
\midrule
Centre $25$ & $25$ to $26,\ldots,33$ & $25$ to $34,\ldots,39$\\
$U$ & $(26,27),(26,28),(27,33)$ & $(26,29),(26,32)$\\
 & $(29,30),(32,33)$ & $(27,30),(28,33),(30,32)$\\
$W$ & $(34,36),(34,37),(34,39)$ & $(34,35),(36,38)$\\
 & $(35,38),(36,37)$ & \\
$T$ & $(40,41),(40,42),(41,42)$ & \\
Links & & $(34,40),(26,41)$\\
\bottomrule
\end{tabular}
\caption{The 36-pair pattern $\outsidepattern{36}$. The one addition to
Table~\ref{table35} is the blue pair $(30,32)$.}\label{table36}
\end{table}

We retain the notation $v,d,X,Y,T,U,W$ of Appendix~\ref{sec35}.
Call a triangle in $U$ \emph{isolated in its colour} if its three
pairs have that colour and all fifteen pairs to the remaining five
vertices have the other colour. Now either colour can obstruct the
construction. A second difficulty is that the set $P$ of eligible
occupants of 26 may shrink to four. As before, $Q$ consists of the
eligible occupants of 34. Eligibility refers only to the internal
pairs of the relevant block in Table~\ref{table36}.

\begin{lemma}[Selection with two colours]\label{joint36}
Some centre and admissible triangle have one of the following properties.
\begin{enumerate}
\item $d=8$ and there are blue links from $P$ and $Q$ to distinct
vertices of $T$.
\item $U$ has no triangle isolated in its colour and $W$ has no
weak cut. If $|P|=|Q|=4$, then for each $i\in T$ there is a blue
pair from $P\cup Q$ to $T\setminus\{i\}$.
\end{enumerate}
\end{lemma}

\begin{proof}
Suppose both alternatives fail for every choice. We use fourteen
finite exclusions described in Appendix~\ref{check} and reuse
$\mathsf{Y}_9,\mathsf{B}_{11}$ from Appendix~\ref{sec35}. By Lemmas~\ref{centre}
and~\ref{three}, a centre exists and each centre has an admissible
triangle.

\paragraph{The two sets of size four.}
Test $\mathsf{F}_{17}$ excludes the sole extra obstruction in the second
alternative. Indeed, if that condition fails, the other two vertices
of $T$ are joined in red to all eight members of $P\cup Q$. Marking
those eight vertices and excluding every ordering that makes an
unmarked vertex eligible gives the contradiction. Consequently
every admissible choice leaves an isolated triangle of either colour
in $U$ or a weak cut in $W$.

\paragraph{Degree eight.}
Here $X=U$. If the internal pattern fits, choose an eligible $a$ for
26. The nine vertices of $Y$ contain a red $K_4$ by $R(4,3)\le9$,
since $Y$ contains no blue triangle. Thus $a$ has a blue neighbour
$i$ in $Y$. Test $\mathsf{L}_9$ guarantees a red triangle $T$ in $Y$ through
this particular $i$ and an ordering of $W$ whose occupant of 34
has a blue neighbour in $T\setminus\{i\}$. This gives the first
alternative. Hence the internal pattern cannot fit. By $\mathsf{X}_8$ the
red graph on $X$ is then either $K_3\sqcup K_3\sqcup K_2$ or its
complement. Both have an isolated triangle in one of the two colours.

\paragraph{Degrees nine through eleven.}
For $d=10,11$, the two tests $\mathsf{I}_d^+,\mathsf{I}_d^-$ exclude the possibility
that every admissible triangle leaves an isolated triangle of either
colour. The superscript specifies the colour for one initial choice
only. Some choice must therefore leave a weak cut. For $d=9$, use
$\mathsf{Y}_9$ with any blue triangle in $X$ to find an admissible choice
leaving no weak cut. Such a blue triangle exists because $X$ has
no red $K_4$. Thus some eight red neighbours have an isolated
triangle of one colour.

We can now impose the vertex conditions from Appendix~\ref{sec35},
allowing either colour for the isolated triangle. Tests $\mathsf{C}_9,\mathsf{C}_{10}$
exclude an admissible choice at the indicated degree leaving no
isolated triangle of either colour. This eliminates degree 10 by
$\mathsf{I}_{10}^\pm$. At degree 9 every choice leaves an isolated triangle.
Test $\mathsf{A}_9$ excludes even one such choice with a red isolated triangle.

\paragraph{The remaining neighbourhoods.}
For each blue triangle in a degree-nine $X$, test $\mathsf{Y}_9$ supplies a
vertex of that triangle whose deletion leaves a blue isolated
triangle. Test $\mathsf{D}_9$ shows that blue adjacency is transitive on
distinct vertices of $X$. Its blue components are cliques of size
at most three, and there can be at most three components because
$X$ has no red $K_4$. Hence the red graph is $K_{3,3,3}$.
Test $\mathsf{K}_9^-$ eliminates this case. Tests $\mathsf{K}_8^+,\mathsf{K}_8^-$ then exclude
the two possibilities for degree eight.

Only degree 11 remains for the centre supplied by
Lemma~\ref{selection}. Its six blue neighbours have a weak cut
by $\mathsf{I}_{11}^\pm$, but they are not two disjoint red triangles by
that lemma. Their cut therefore has exactly one red crossing pair.
As in Appendix~\ref{sec35}, $\mathsf{B}_{11}$ rules this out.
\end{proof}

\begin{proof}[Proof of Theorem~\ref{bound36}]
The first alternative of Lemma~\ref{joint36} gives both links directly.
In the second, the eight-vertex bound of Appendix~\ref{check}
gives $|P|\ge4$. The six-vertex lemma still gives $|Q|\ge4$
or a red triangle in $Q$. In the triangle case the argument of
Theorem~\ref{bound35} uses only four vertices of $P$. When both sets
have at least four members and one has at least five, apply
Appendix~\ref{two}, exchanging $P,Q$ if necessary.

If both have size four, each contains a red pair and so has a blue
link to $T$. If the links end at the same $i$, use the last condition
of the lemma to replace one of them. In every case we have two links
with distinct endpoints. Choose the internal orderings witnessing
eligibility and put the endpoints from $P,Q$ at 41 and 40 respectively.
This realises the entire table under one bijection.
\end{proof}

Extending the bijection by the identity on the pivot and its red
neighbourhood gives $\outsidepattern{36}$. It leaves $153-36=117$
free exterior pairs and $432+117=549$ free pairs in all.

\newpage
\subsection{Eleven prescriptions on eight vertices}\label{sec37}
We gain one pair by redesigning the larger block.
In Table~\ref{table36}, vertex 31 is unused within $U$. Here every
vertex of $U$ has a prescribed neighbour of each colour. This
prevents us from using any eight-set with a monochromatic star
spanning it. We compensate by changing the centre when necessary.

\begin{theorem}[Computer-assisted lower bound]\label{bound37}
Every colouring of $K_{18}$ avoiding a red $K_5$ and a blue $K_4$
admits one labelling satisfying the 22 red and 15 blue prescriptions
of Table~\ref{table37}. Consequently $M_{18}\ge37$.
\end{theorem}

\begin{table}[ht]
\centering\small
\begin{tabular}{@{}lll@{}}
\toprule
Part & Red pairs & Blue pairs\\
\midrule
Centre $25$ & $25$ to $26,\ldots,33$ & $25$ to $34,\ldots,39$\\
$U$ & $(26,31),(27,32),(27,33)$ & $(26,32),(27,31),(28,33)$\\
 & $(28,32),(29,33),(30,33)$ & $(29,32),(30,31)$\\
$W$ & $(34,36),(34,37),(34,39)$ & $(34,35),(36,38)$\\
 & $(35,38),(36,37)$ & \\
$T$ & $(40,41),(40,42),(41,42)$ & \\
Links & & $(34,40),(32,41)$\\
\bottomrule
\end{tabular}
\caption{The 37-pair pattern $\outsidepattern{37}$. The link leaving $U$ moves
to 32. The other block and its link stay unchanged.}\label{table37}
\end{table}

Fix a centre $v$ and a triangle $T$ admissible for $v$, with
blocks $U,W$ as in Appendix~\ref{triangle}.
Let $P\subseteq U$ and $Q\subseteq W$ consist of the possible occupants
of 32 and 34, respectively, under the internal prescriptions alone.
Write $E(S)$ for the vertices of $T$ having a blue neighbour in $S$.

\begin{lemma}[Selection for the redesigned block]\label{joint37}
Some centre and admissible triangle give a red pair in each of
$P,Q$ and satisfy $|E(P)\cup E(Q)|\ge2$.
\end{lemma}

\begin{proof}[Proof of Theorem~\ref{bound37} from Lemma~\ref{joint37}]
Both exit sets are nonempty, since a red pair joined in red to all
of $T$ would complete a red $K_5$. Choose distinct representatives
for the two exit sets. Put the representative for $Q$ at 40 and
the one for $P$ at 41. Choose the two internal orderings witnessing
the corresponding blue neighbours, and put $v$ at 25. The blocks
are disjoint, so these choices give a single permutation.
\end{proof}

\paragraph{Proof of Lemma~\ref{joint37}.}
We give the reductions explicitly. The finite tests named below are
refutations checked by the procedure in Appendix~\ref{check}.
Suppose that no choice succeeds. On $X$ neither colour admits a
four-clique. On $Y$ there is no blue triangle and no red five-clique.

Call $U$ exceptional if it contains a spanning monochromatic star
or a red triangle with all fifteen outgoing edges blue. Call $W$
split if its red graph is $2K_3$. Unless $U$ is exceptional, $P$
contains a red pair (tests \file{Ps1}--\file{Ps3}). Unless $W$ is
split, $Q$ contains a red pair (\file{Qs1}, \file{Qs2}). In each
test, failure confines the eligible vertices to a blue clique,
of size at most three or two respectively. We can use a singleton
if the eligible set is empty. A split $W$ admits no ordering,
as its prescribed red edges include a connected set of four vertices.
Whenever $Q$ contains a red triangle it has at least two exits,
since two vertices of $T$ red to that triangle are impossible.

\paragraph{Degrees eight and eleven.}
If $d=8$ and $X$ is nonexceptional, choose $a\in P$. The red
four-clique in $Y$ forces a blue neighbour $i$ of $a$ in $Y$.
The unchanged six-vertex pattern lets us use $\mathsf{L}_9$ from
Appendix~\ref{sec36} to obtain $T$ through $i$ and a blue link
from an eligible vertex in $W$ to a second vertex of $T$.
Thus $X$ must be exceptional.

If $d=11$, some red triangle in $X$ leaves a nonexceptional $U$.
Indeed there is a red triangle by Lemma~\ref{three}. If all fail,
mark one and one of the three exceptional configurations it leaves.
The three \file{stI11} tests exclude this. Now $P$ has at least
two exits. Otherwise its red pair, two vertices of $T$ and the
centre form a red five-clique. Thus $Y$ must be split.

\paragraph{Degree nine.}
First suppose $Y$ is not a complete red graph minus a perfect
matching. For every blue triple in $X$, one of its vertices $u$
makes a red triangle with two vertices of $Y$ for which $Q$
has at least two exits (test \file{localy8}). The test forbids both
a red triangle in $Q$ and two distinct exits for each proposed
triangle. Thus each blue triple contains some $u$ for which
$X\setminus\{u\}$ is exceptional. Test \file{localx9} now forces
either a red universal vertex in $X$ or a complete red component
of order one, two or three in $X$.

A red universal vertex $u$ in $X$ has at most two red neighbours
in $Y$. To see this, $X\setminus\{u\}$ contains no red triangle,
and has no spanning star in either colour by the small Ramsey
bounds. Hence $P$ contains a red pair. For three to eight red
neighbours of $u$ in $Y$, the six \file{sr9} tests give a red
triangle $uij$ with $i,j\in Y$ such that $Q$ contains a red pair
and reaches $u$ or reaches both $i,j$ in blue. Since $P$ cannot
reach $u$ in blue, either outcome suffices.

\paragraph{Degree ten.}
There is no monochromatic spanning star on $X$, by $R(3,4)\le9$
and its colour reverse. Set aside the case of a complete red
component of order three in $X$. For $y\in Y$, compute $Q$ on
$Y\setminus\{y\}$. Call $y$ useful if $Q$ contains a red pair
and either contains a red triangle or has a blue edge to $y$.
Whenever $T=\{a,b,y\}$ is admissible with $a,b\in X$ and $U$
nonexceptional, a red pair in $P$ has a blue edge to $a$ or $b$
by the red five-clique prohibition at $v$. Hence $y$ cannot be useful.

In fact two useful vertices cannot be blue-adjacent. Otherwise
one of them sees a red pair in $X$ in red. If neither did, each
would see at most three vertices of $X$ in red. Their four or
more common blue neighbours in $X$ would have to be pairwise red.
Mark the resulting triangle and the exceptional configuration
left in $U$. The three \file{blueT} tests exclude this situation,
requiring an exceptional remainder for every triangle using either
of these useful vertices and a pair in $X$.

If no deletion from $Y$ leaves a split block, test \file{localy7}
forces $Y$ to be a complete red graph minus three disjoint pairs.
Indeed the test assumes two incident blue pairs. In their absence
at least three disjoint blue pairs are needed to avoid a red $K_5$.
The three \file{n100} tests rule out any admissible triangle leaving
exceptional $U$ in the absence of a split deletion. For every
nonexceptional remainder these tests require $Q$ to have no red
triangle and to see $y$ and at least one of $a,b$ entirely in red.
Otherwise there would be two exits in the union. Finally
\file{cockC10} excludes the matching case with all remainders
nonexceptional. Deleting the unmatched vertex gives a red triangle
in $Q$. Deleting a matched vertex leaves the four endpoints of
the other two blue pairs eligible, as one checks from the table.

If some deletion leaves a split block, the deleted vertex is red
to one whole triple, since $Y$ has no blue triangle. It is red to
at most two vertices of the other triple. If it is red to one or
two, deleting any vertex of the first triple or any vertex of the
second gives a useful vertex. This follows by trying the six-place
orderings, also checked in \file{pivot37.py}. Taking one from each
triple contradicts the preceding blue-pair argument. Thus the red
graph on $Y$ is $K_4\sqcup K_3$. Each vertex of the three-clique
is useful, since the four vertices of the other clique are eligible.

\newpage
\paragraph{Putting the restrictions together.}
The local alternatives must hold at \emph{every} vertex of intermediate
degree. We now mark a centre of a specified type and impose the
alternatives at every other vertex. The following tests remove types
in order, so later tests may omit earlier alternatives.

\begin{center}
\small
\begin{tabular}{@{}cl@{}}
\toprule
$d$ & Necessary condition at a failing centre before global tests\\
\midrule
8 & $X$ has a spanning star in either colour or an isolated red triangle.\\
9 & $X$ has a red universal vertex or a complete red component of size $1$--$3$,\\
  & or the blue pairs of $Y$ form a perfect matching.\\
10 & $X$ has an isolated red triangle, or the red graph on $Y$ is $K_4\sqcup K_3$.\\
11 & The red graph on $Y$ is $2K_3$.\\
\bottomrule
\end{tabular}
\end{center}
\begin{enumerate}
\item \file{G9_5} excludes the perfect-matching exception in degree nine.
\item The four \file{D0} cases exclude a red graph $K_4\sqcup K_3$ on $Y$ in degree ten
when $X$ has no isolated red triangle. Either no admissible triangle
uses the three-clique, or one does and leaves one of the three
exceptional configurations in $U$.
\item The five \file{J} cases exclude a complete red component
of order three in $X$ at degrees ten, eight and nine, a component
of order two at degree nine, and a red universal vertex at degree nine.
For the last test we use its bound of two red neighbours in $Y$.
\item Now degree nine requires a blue spanning star in $X$.
Test \file{N9_-1} excludes it. At degree eight, remove the centre
of the spanning star. The other seven vertices avoid a red $K_4$
and a blue triangle, after exchanging colours on these seven
vertices for a red star. Test \file{Seven} covers them by nine
representatives. The eighteen \file{S} cases exclude both star
colours for each representative.
\end{enumerate}
Only degree eleven remains among the intermediate degrees.
Lemma~\ref{selection} supplies a centre of intermediate degree
with a nonsplit remainder in $Y$. In degree eleven that remainder
is $Y$ itself, contradicting the split condition above.
\hfill$\square$

After fixing the 42 pairs at the pivot and the labelled interior, $\outsidepattern{37}$
leaves $153-37=116$ exterior and $24\cdot18=432$ crossing pairs,
hence 548 free pairs.

\newpage
\subsection{Two colours at one triangle vertex}\label{sec38}
Keep the internal patterns of $\outsidepattern{37}$. We now require
one vertex of $T$ to see positions 31 and 30 in opposite colours.
Both links must hold in the same ordering of $U$.

\begin{theorem}[Computer-assisted lower bound]\label{bound38}
Every red--blue colouring of $K_{18}$ without a red $K_5$ or a blue
$K_4$ admits a labelling satisfying the 23 red and 15 blue prescriptions
of Table~\ref{table38}. Hence $M_{18}\ge38$.
\end{theorem}

\begin{table}[ht]
\centering\small
\begin{tabular}{@{}lll@{}}
\toprule
Part & Red pairs & Blue pairs\\
\midrule
Centre $25$ & $25$ to $26,\ldots,33$ & $25$ to $34,\ldots,39$\\
$U$ & $(26,31),(27,32),(27,33)$ & $(26,32),(27,31),(28,33)$\\
 & $(28,32),(29,33),(30,33)$ & $(29,32),(30,31)$\\
$W$ & $(34,36),(34,37),(34,39)$ & $(34,35),(36,38)$\\
 & $(35,38),(36,37)$ & \\
$T$ & $(40,41),(40,42),(41,42)$ & \\
Links & $(30,41)$ & $(31,41),(34,40)$\\
\bottomrule
\end{tabular}
\caption{The 38-pair pattern $\outsidepattern{38}$. Compared with Table~\ref{table37},
the blue link from 32 moves to 31 and a red link from 30 is added.}\label{table38}
\end{table}

Keep $X,Y,d,U,W,T,Q$ and admissibility as in Appendix~\ref{sec37}.
On $U$ draw an arc $a\to b$ when one internal ordering puts $a$
at 31 and $b$ at 30. Call $u$ outside $U$ a \emph{mixed exit}
if $ua$ is blue and $ub$ red for some arc $a\to b$.

\begin{lemma}[Selection with a mixed exit]\label{joint38}
Some centre and admissible triangle $T$ admit distinct
$t_U,t_W\in T$ such that $t_U$ is a mixed exit for $U$ and
$t_W$ has a blue neighbour in $Q$.
\end{lemma}

\begin{proof}[Proof of Theorem~\ref{bound38} from Lemma~\ref{joint38}]
Put the centre at 25, $t_W$ at 40 and $t_U$ at 41. Use an ordering
witnessing the arc in $U$ and one placing a blue neighbour of
$t_W$ at 34 in $W$. The remaining vertex of $T$ goes to 42.
The disjoint orders realise all three links of $\outsidepattern{38}$
simultaneously.
\end{proof}

\paragraph{Proof of Lemma~\ref{joint38}.}
Suppose no such choice exists. Let $P^*$ consist of all $s\in U$ from
which each vertex of some blue triangle in $U$ is reachable
along arcs. We allow paths of length zero. An outside vertex that is not a mixed exit
has its blue neighbours in $U$ closed under arcs. It must therefore
be red to all of $P^*$, since otherwise it completes a blue $K_4$.
Call $U$ regular if $P^*$ contains a red pair. For a regular $U$,
at least one vertex of $T$ is a mixed exit, by exclusion of a red
$K_5$. Moreover, at most one vertex of $T\cap X$ can fail to be
a mixed exit, since two such vertices, the red pair and the centre
would be a red $K_5$.

Both colours on $X$ avoid $K_4$. Of the $2\,079$ isomorphism
classes of such eight-sets, exactly 126 are not regular.
We use these 126 as the starting points for enumerating the
possible $X$ at a centre of degree eight through eleven.

\paragraph{Degree eight.}
Any mixed exit in $Y$ works by $\mathsf{L}_9$ of Appendix~\ref{sec36},
which supplies a triangle through that vertex and a link from
$Q$ to another vertex of the triangle. If $P^*$ is nonempty,
the red four-clique in $Y$ forces a blue edge to it from any
member of $P^*$. Hence $P^*$ is empty. This leaves 60 classes,
of which 24 are excluded by directly forbidding every mixed
exit in $Y$. We retain the other 36.

\paragraph{Degree nine.}
Call $i\in X$ good if deleting it leaves a regular eight-set
or if $i$ is itself a mixed exit for that eight-set. Any admissible
triangle through $i$ with its other vertices in $Y$ then has a mixed
exit. Thus $Q$ cannot have two exits to that triangle.

Unless $Y$ is a complete red graph minus a perfect matching,
the blue graph on the good vertices is bipartite. Indeed a
shortest odd cycle would be induced. Length nine gives four
pairwise nonconsecutive vertices and hence a red $K_4$ in $X$.
For lengths three, five and seven the tests \file{localy8},
\file{cyc5} and \file{cyc7} force a triangle through a cycle
vertex and two vertices of $Y$ with at least two exits from $Q$.
As in Appendix~\ref{sec37}, a red triangle in $Q$ also guarantees
two exits. Since a bipartite blue graph on nine vertices would
have a red clique of size at least five, some deletion is bad.
Extending the 126 classes by that vertex and imposing bipartiteness
on the good vertices leaves 33 possible $X$ up to isomorphism.

\paragraph{Degree ten.}
Use the definition of useful $y\in Y$ in Appendix~\ref{sec37}.
If $i,j\in X$ make a red triangle with $y$, neither $i$ nor $j$
can be a mixed exit. Indeed $Q$ either reaches $y$ or has two
exits. In particular $X\setminus\{i,j\}$ is not regular.

Suppose first that two useful vertices are blue-adjacent. As
in Appendix~\ref{sec37}, one sees a red pair in $X$ in red.
Extend a nonregular eight-set by this pair. For each of the two
useful vertices enumerate its possible rows of ten colours into $X$.
Its blue neighbours contain no blue triangle, and every red pair
among its red neighbours obeys the preceding mixed exit restriction.
The common blue neighbours of the two rows form a red clique.
These tests leave ten possible $X$ up to isomorphism.

In the absence of such two useful vertices, the deletion test
\file{localy7} and the six-place checks of Appendix~\ref{sec37}
leave two possibilities for the red graph on $Y$. It is either
a complete graph minus three disjoint pairs or $K_4\sqcup K_3$.
In the latter case every $y$ in the triple is useful, and $Q$
contains the entire four-clique after deleting $y$. Thus every
vertex of a triangle $ijy$ as above has a blue neighbour in $Q$.
None of the three can be a mixed exit. Either no such triangle
exists, or we mark one and extend its nonregular remainder by
$i,j$. Checking the stronger restriction on all three rows
from the triple leaves 173 extensions grouped by 23 remainders.

\paragraph{Degree eleven.}
If $Y$ is not split, $Q$ contains a red pair by \file{Qs1} and
\file{Qs2}, so it has at least one exit to any red triangle in $X$.
Every such triangle therefore has at most one mixed exit and
leaves a nonregular eight-set. A red triangle exists by
$R(3,4)\le9$. Extending the 126 classes by a red triangle and
testing all red triangles leaves three possible $X$.

\paragraph{Excluding the remaining types.}
A counterexample must obey these restrictions at every vertex.
In the following order we mark one alternative at the centre,
requiring at the other vertices only necessary conditions for
the alternatives still available. Each refutation removes its
marked alternative before the next test.
\begin{enumerate}
\item Fix $X$ in turn to each of the three, ten and 33 representatives
of degrees eleven, ten and nine. Forbid a successful choice of the
triangle and links at the marked centre. In one case we also forbid
a specific successful labelling with a different centre.
\item Exclude the degree-ten split, first without a triangle
through the triple and then for each of the 23 remainders.
\item Exclude the 36 degree-eight representatives and then the
matching exceptions in degrees nine and ten, in that order.
\end{enumerate}
Only degree eleven with split $Y$ could remain among the intermediate
degrees. This contradicts Lemma~\ref{selection}, as at the end
of Appendix~\ref{sec37}. Appendix~\ref{check} specifies the finite checks.
\hfill$\square$

\newpage
\subsection{Two mixed exits at distinct vertices}\label{sec39}
The six-vertex block also admits a mixed exit. The difficulty is to
realise it at a different vertex of the reserved triangle from the
one used by the eight-vertex block. In particular, it is insufficient
to check the two endpoints of a link in separate orderings.

\begin{theorem}[Computer-assisted lower bound]\label{bound39}
Every red--blue colouring of $K_{18}$ without a red $K_5$ or a blue
$K_4$ admits a labelling satisfying the 24 red and 15 blue
prescriptions in Table~\ref{table39}. In particular $M_{18}\ge39$.
\end{theorem}

\begin{table}[ht]
\centering\small
\begin{tabular}{@{}lll@{}}
\toprule
Part & Red pairs & Blue pairs\\
\midrule
Centre $25$ & $25$ to $26,\ldots,33$ & $25$ to $34,\ldots,39$\\
$U$ & $(26,31),(27,32),(27,33)$ & $(26,32),(27,31),(28,33)$\\
 & $(28,32),(29,33),(30,33)$ & $(29,32),(30,31)$\\
$W$ & $(34,36),(34,37),(34,39)$ & $(34,35),(36,38)$\\
 & $(35,38),(36,37)$ & \\
$T$ & $(40,41),(40,42),(41,42)$ & \\
Links & $(30,41),(35,40)$ & $(31,41),(37,40)$\\
\bottomrule
\end{tabular}
\caption{The 39-pair pattern $\outsidepattern{39}$. The single link from
$W$ in Table~\ref{table38} is replaced by a pair of opposite colours
at 40.}\label{table39}
\end{table}

Keep the notation of Appendix~\ref{sec38}. On $W$ draw an arc
$a\to b$ if one ordering satisfying its internal prescriptions
places $a$ at 37 and $b$ at 35. As for $U$, a vertex outside the
block is a mixed exit if it sees the start of some arc in blue
and its end in red.

\begin{lemma}[Simultaneous selection]\label{joint39}
Some centre and admissible triangle $T$ admit distinct
$t_U,t_W\in T$ such that $t_U$ is a mixed exit for $U$ and
$t_W$ is a mixed exit for $W$ under the orders of Table~\ref{table39}.
\end{lemma}

\begin{proof}[Proof of Theorem~\ref{bound39} from Lemma~\ref{joint39}]
Place the centre at 25, $t_W$ at 40 and $t_U$ at 41. The remaining
triangle vertex takes position 42. Once $t_U,t_W$ are chosen,
the two blocks can be ordered independently. Their witnessing
orders realise all four links.
\end{proof}

\paragraph{Proof of Lemma~\ref{joint39}.}
Assume a counterexample. Use the same regularity criterion on $U$
and the same 126 nonregular classes as in Appendix~\ref{sec38}.
For each centre we derive restrictions that must hold in that
counterexample. Appendix~\ref{check} describes the finite checks.

\paragraph{Degree eight.}
Here $U=X$. In the nine-set $Y$, any specified vertex $u$ belongs
to a red triangle $T$ for which another vertex of $T$ is a mixed
exit for $Y\setminus T$ (test \file{L9}). Thus no vertex of $Y$
is a mixed exit for $U$. The degree-eight argument of
Appendix~\ref{sec38} leaves the same 36 possibilities for $X$.

\paragraph{Degree nine.}
Retain the definition of a good vertex of $X$ from
Appendix~\ref{sec38}. For an admissible triangle through a good
vertex, at least one of its three vertices is a mixed exit for
$U$. Two mixed exits for $W$ would suffice to choose a distinct
one. A shortest odd blue cycle on good vertices would be induced.
Length nine is impossible as before. For lengths three, five
and seven the three cycle tests force a red triangle through
a cycle vertex and two vertices of $Y$ with two mixed exits for
$W$. Thus the good vertices induce a bipartite blue graph.
This argument also covers the case in which the blue pairs of $Y$ form a perfect matching.
The same extension test gives 33 possible $X$.

\paragraph{Degree ten.}
Call $y\in Y$ useful here if it is a mixed exit for
$Y\setminus\{y\}$. In a red triangle $ijy$ with $i,j\in X$
and $y$ useful, neither $i$ nor $j$ can be a mixed exit for $U$.
Thus $U$ is nonregular. Two blue-adjacent useful vertices give
the same ten possible $X$ as in Appendix~\ref{sec38}.

Among the 71 possible $Y$ up to isomorphism, the only remaining
cases have blue graph a five-cycle with two isolated vertices,
or red graph $K_4\sqcup K_3$. In the latter case all three vertices
of the triple are useful. If a triangle $ijy$ uses one of them,
mark this triangle. We now allow $y$ itself to be a mixed exit
for $U$. Testing the rows of all three useful vertices gives
185 extensions grouped by 25 nonregular remainders.

\paragraph{Degree eleven.}
Here $W=Y$. Call $i\in X$ accessible if there is a red triangle
$T\subseteq X$ through $i$ with a mixed exit for $X\setminus T$
in $T\setminus\{i\}$. Every mixed exit for $W$ in $X$ is
inaccessible. A triangle through an inaccessible vertex leaves
a nonregular remainder, since regularity guarantees at least
two mixed exits in such a triangle.

If at least three vertices are inaccessible and one of them
lies in a red triangle, extend the nonregular remainder by this
triangle and test accessibility using all red triangles. There
are six possible $X$ up to isomorphism. Otherwise at most two
vertices of $X$ are mixed exits for $W$, or none of its mixed
exits lies on a red triangle in $X$. Testing these alternatives
for each of the 32 possible $Y$ leaves only three types. The
blue graph is a five-cycle with an isolated vertex, or the red
graph consists of two disjoint triangles with at most one red
edge between them.

\paragraph{Joint exclusions.}
We mark one centre at a time. At each other vertex we allow red
degree at most seven, red degree at least twelve, or any remaining
alternative of intermediate degree. We exclude the following
possibilities in order.
\begin{enumerate}
\item The six, ten and first 21 marked red neighbourhoods in
degrees eleven, ten and nine, respectively.
\item The degree-eleven five-cycle case. We separate the twelve
possible numbers of red neighbours in $X$ of the isolated vertex
of the blue graph on $Y$.
\item The 25 groups of degree-ten extensions with a marked
triangle through the triple. In the remaining degree-ten split,
each vertex of the triple has at most three red neighbours in
$X$, as they are pairwise blue. Its total red degree is at most five.
\item The last twelve degree-nine types and all degree-eight types.
\item The two triangles with one red edge between them in degree
eleven, then the degree-ten five-cycle and finally the remaining
degree-ten split.
\end{enumerate}
Only degree eleven with a split blue neighbourhood remains among
intermediate degrees. This contradicts Lemma~\ref{selection}.
\hfill$\square$

\newpage
\subsection{Twelve prescriptions inside the eight-set}\label{sec40}
The prescriptions at the centre, within $W$ and within $T$ are the
same as in $\outsidepattern{39}$. We change the internal pattern
on $U$ and the positions of its two links. This adds one red
prescription in total. The choice of centre and triangle may change.

\begin{theorem}[Forty prescribed pairs]\label{bound40}
Every colouring of $K_{18}$ with no red $K_5$ and no blue $K_4$
has a labelling satisfying the 25 red and 15 blue prescriptions
in Table~\ref{table40}. Consequently $M_{18}\ge40$.
\end{theorem}

\begin{table}[ht]
\centering\small
\begin{tabular}{@{}lll@{}}
\toprule
Part & Red pairs & Blue pairs\\
\midrule
Centre $25$ & $25$ to $26,\ldots,33$ & $25$ to $34,\ldots,39$\\
$U$ & $(26,28),(26,31),(27,28)$ & $(26,32),(27,33),(28,29)$\\
 & $(27,32),(29,30),(29,32),(30,33)$ & $(30,32),(31,33)$\\
$W$ & $(34,36),(34,37),(34,39)$ & $(34,35),(36,38)$\\
 & $(35,38),(36,37)$ & \\
$T$ & $(40,41),(40,42),(41,42)$ & \\
Links & $(31,41),(35,40)$ & $(33,41),(37,40)$\\
\bottomrule
\end{tabular}
\caption{The pattern $\outsidepattern{40}$ in Figure~\ref{grid}. The two links to vertex
41 use the same ordering as the twelve prescriptions on $U$.}\label{table40}
\end{table}

For each ordering of $U$ realising its twelve internal pairs,
draw the arc from the vertex at 33 to the vertex at 31. Thus a
mixed exit from $U$ must see the start of some arc in blue and
its end in red. The arcs of $W$ still go from 37 to 35.

\begin{theorem}[Exterior selection, computer-assisted]\label{joint40}
Every admissible exterior has a centre $v$ and a triangle $T$
admissible for $v$ with distinct $t_U,t_W\in T$ such that $t_U$
is a mixed exit for $U$ and $t_W$ for $W$ under Table~\ref{table40}.
\end{theorem}

\begin{proof}
Suppose selection fails. The reduction below and Appendix~\ref{check}
assign the obstruction a least applicable rank. The census is complete
by the 939 checked exclusions. For the ranks requiring an ordering,
the 536 supplementary refutations and the two final marked-split
arguments give a compatible order or exclude that rank as first.
Appendix~\ref{release} reduces the possible first tests to rank 0,
ranks 1--106 and rank 576. Rank 575 supplies a refutation for the
transfer from 574. A first test would yield a model contradicting
Appendix~\ref{stdreplay}. Appendix~\ref{check} gives the original argument
and Appendix~\ref{decoded} identifies the exact evidence used here.
\end{proof}

\begin{proof}[Proof of Theorem~\ref{bound40} from Theorem~\ref{joint40}]
Place the centre at 25 and the triangle at 40--42, with $t_W$ at
40 and $t_U$ at 41. In each of the disjoint blocks choose an
ordering witnessing its arc. The two orderings impose no
conditions on pairs between the blocks and together realise
all four links.
\end{proof}

\paragraph{Why the eight-set changes.}
A natural attempt is to keep Table~\ref{table39} and also prescribe
$(27,30)$ in blue. This fails even before we try to place the links.
For a counterexample, denote the vertices of the exterior graph
by $b_0,\ldots,b_{17}$. Encode the red neighbours of $b_i$ by
$\sum_{j:\,b_j\sim b_i}2^j$. In order of the local index $i$ the integers are
\[
\begin{array}{rrrrrr}
132980&145624&134065&159970&133575&188109\\
224571&137278&69205&101669&115553&111606\\
59562&120906&111720&97824&61248&255 .
\end{array}
\]
The graph has no red $K_5$ or blue $K_4$. Only the fifteen vertices
of red degree eight have at least six blue neighbours. In the red
neighbourhood of each of these vertices, every triple contains a red
edge. This last check takes just $15\binom{8}{3}=840$ triples.

In Table~\ref{table39}, positions $27,30,31$ are red neighbours of the
centre. Since $(27,31)$ and $(30,31)$ are blue, $(27,30)$ must be red
in every copy in this graph. In Table~\ref{table40}, adding blue
$(26,30)$ or blue $(27,31)$ would likewise complete a blue triangle
with $32$ or $33$, respectively. The graph admits Table~\ref{table40}
with red $(38,40)$ (\file{example41}). Proposition~\ref{upgrade47} in Appendix~\ref{conditional} addresses the case of a centre of red degree eight.

The Lean kernel checks the graph, all three obstructions and both table
labellings in \file{Counter40.lean} without assuming exterior selection.
The script \file{check_selection_39_40.py} also tests
all $15\cdot8!$ orders for the first obstruction.

\paragraph{Finite reduction of Theorem~\ref{joint40}.}
Assume that no such selection exists. For a centre let $X,Y$ be
its red and blue neighbourhoods in the exterior. We repeat the
regularity test of Appendix~\ref{sec38} using the new arc relation.
Of the $2\,079$ eight-vertex types with neither colour containing
a $K_4$, exactly 313 fail this test. We enumerate all extensions
of these types as in Lemma~\ref{joint39}. The tests concerning
only the six-set and its links are unchanged.

\begin{table}[ht]
\centering\small
\begin{tabular}{@{}clrrr@{}}
\toprule
$|X|$ & Condition & Types & Excluded first & Left\\
\midrule
8 & No mixed exit in $Y$ & 153 & 80 & 73\\
9 & Good vertices bipartite in blue & 169 & 139 & 30\\
10 & Two useful vertices joined in blue & 33 & 33 & 0\\
11 & At least three inaccessible, one on a red triangle & 10 & 10 & 0\\
\bottomrule
\end{tabular}
\caption{Types of marked red neighbourhoods. The last two rows
concern only the indicated alternatives. The remaining blue
neighbourhoods are treated separately.}\label{census40}
\end{table}

In degree eight the nine-set test forces every vertex of $Y$
to miss a mixed exit on $U=X$. Each such vertex has a set of
blue neighbours in $X$ closed under the arcs. If the vertices
reachable from $x$ contain a blue triangle, every vertex of $Y$
must see $x$ in red. This gives the first row of
Table~\ref{census40} by retaining precisely the nonregular types
with no such $x$. In fact a vertex seeing all nine vertices of
$Y$ in red would form a red $K_5$ with a red $K_4$ in $Y$.
Such a $K_4$ exists by $R(4,3)\le9$, since $Y$ has no blue triangle.

The remaining rows follow the degree-nine, ten and eleven tests
of Appendix~\ref{sec39}, using the new arcs throughout. We exclude
the marked neighbourhoods counted in the fourth column by
refutation. A single exterior can match several tests. For a
hypothetical counterexample, choose the first matching test in
the order of exclusion. Every other eligible centre must still
have a matching test at this stage, since an earlier match would
contradict the choice. This is the invariant used in the clauses
concerning unmarked vertices.

We next exclude the degree-eleven five-cycle case by 70 ordered
subcases. In degree ten the split $K_4\sqcup K_3$ gives 665 marked
extensions grouped by 75 eight-vertex remainders when there is
a red triangle with two vertices in $X$ and one in the triple.
Excluding those groups gives the degree bound of five on the
triple used in Appendix~\ref{sec39}. We now exclude the 103
remaining marked red neighbourhoods in the last column. The
last eighteen degree-eight types have a vertex of degree zero
or seven within the eight-set. For these tests we can therefore
require a monochromatic spanning star in any other degree-eight
red neighbourhood.

The exclusions for two red triangles with one red edge between
them, the degree-ten five-cycle, and the degree-ten split without
a marked triangle then apply as before. To exhaust the cases in
Lemma~\ref{selection}, the smaller tests must admit compatible
orderings. Appendix~\ref{check} states this requirement as
\file{Project.Places} and discharges the 468 cases in
\file{Plain.Rest} under explicit finite verification premises.

\clearpage
\section{Exterior patterns under additional hypotheses}\label{conditional}
\subsection{A stronger conclusion when the centre has red degree eight}

The quantifier on the centre matters. Theorem~\ref{joint40} lets us
\emph{choose} a centre. The next result starts with a copy of
Table~\ref{table40} whose centre has exactly eight red neighbours in
the exterior. In this case we can keep the entire eight-set and
the endpoint at 41 in place.

\begin{proposition}\label{upgrade47}
Suppose an exterior colouring with no red $K_5$ and no blue $K_4$
satisfies Table~\ref{table40}, and vertex 25 has red degree eight
in the exterior. There is a relabelling that fixes $25,\ldots,33$
and $41$, retains every prescription in the table and adds
the following seven prescriptions.
\[
\begin{array}{ll}
\text{red} & (38,40),\ (37,39),\ (38,39),\\
\text{blue} & (25,40),\ (25,41),\ (25,42),\ (34,40).
\end{array}
\]
\end{proposition}

\begin{proof}
All eight red neighbours of 25 occupy positions $26,\ldots,33$.
Thus every edge from 25 to $Y=\{34,\ldots,42\}$ is blue.
A blue triangle in $Y$ would form a blue $K_4$ with 25.
Mark the vertex at 41 so as to preserve its two links to the
eight-set.

We use the following finite fact, proved by \file{Nine47.marked}.
In every colouring of nine vertices with no red $K_5$ and no blue
triangle, any specified vertex can occupy position 41 in a labelling
that realises all twelve pairs of Table~\ref{table40} internal
to $Y$, together with the four additional pairs internal to $Y$
listed above. In the certificate the nine slots are ordered as
$34,35,36,37,38,39,40,42,41$, so the marked point goes in the last slot.
Give the marked vertex local index 0 in the nine-vertex input.
Choose a lexicographically greatest adjacency matrix in row order
among all permutations of the other eight vertices, with red
encoded by 1. If consecutive columns $i,i+1$ agree above row
$j<i$, row $j$ cannot have entries $0,1$ in these columns.
Swapping the two vertices would increase the matrix at the first
changed entry.

Forbid red five-cliques and blue triangles, impose these ordering conditions
and forbid each of the $8!$ candidate labellings by a clause
negating its sixteen prescribed signs. Lean checks a resolution
derivation of the empty clause and the interpretation of these
clauses. Applying the finite fact to $Y$ changes no edge among
$25,\ldots,33$ and preserves both links to 41. This proves the result.
\end{proof}

In this subcase the exterior has $28$ red and $19$ blue prescribed
pairs. Once the 42 pairs at the pivot and the labelled neighbourhood are fixed,
the remaining $106$ exterior and $432$ crossing pairs give
$538$ free variables. The proof in \file{Upgrade47.lean} uses no
external selection computation.

\paragraph{Scope of the improvement.}
For the example in Appendix~\ref{sec40}, \file{Counter40.example41}
puts the following vertices at global positions $25,\ldots,42$, in order.
\[
 (b_0,b_4,b_{10},b_8,b_5,b_{17},b_6,b_9,b_2,b_{14},b_{11},b_{16},b_{15},b_{12},b_{13},b_1,b_3,b_7).
\]
The exterior centre $b_0$ occupies position 25. The triangle
$\{b_1,b_3,b_7\}$ occupies 40--42. At 41, $t_U=b_3$ sees 33 in blue
and 31 in red. At 40, $t_W=b_1$ sees 37 in blue and 35 in red.
This same labelling realises all 47 pairs.

To see the limitation of the pattern, colour pairs in
$\mathbb{Z}/18\mathbb{Z}$ red precisely at differences
$\pm1,\pm2,\pm3,\pm5,\pm6$. This colouring has neither a red $K_5$
nor a blue $K_4$. By translation it suffices to check the
$\binom{10}{4}$ possible red extensions of the residue $0$ and the
$\binom{7}{3}$ possible blue extensions. Every vertex has ten red
neighbours and only seven blue neighbours, so none can serve as
the centre of the 47-pair pattern. Both examples are verified in
\file{Examples47.lean}.

It remains open whether Table~\ref{table40} together with red
$(38,40)$ can be realised in every eligible exterior.
Theorem~\ref{bound40} gives the unrestricted lower bound $M_{18}\ge40$.

\newpage
\subsection{Choosing the centre from its red neighbourhood}

Can one recognise a useful centre before placing any of the links?
Let $X$ and $Y$ be its red and blue neighbourhoods in the exterior.
The next two tests inspect only $X$. Recall that an arc on an eight-set
records the occupants of positions 33 and 31 in a single ordering
satisfying the $U$ row of Table~\ref{table40}. Say that a vertex $u$
outside this eight-set is a mixed exit if it sees the start of some
arc in blue and the end in red.

\begin{proposition}\label{upgrade45}
In a colouring of $K_{18}$ with no red $K_5$ and no blue $K_4$,
either of the following conditions on a centre suffices to realise
Table~\ref{table40} with the same four extra pairs
\[
 \text{red }(38,40),(37,39),\qquad
 \text{blue }(25,40),(25,42).
\]
\begin{enumerate}
\item $|X|=8$ and some vertex of $X$ reaches all three vertices of
a blue triangle along directed paths of arcs on $X$. Paths of
length zero are allowed.
\item $|X|=9$ and $X$ contains a blue triangle $D$ such that every
$u\in D$ is a mixed exit for $X\setminus\{u\}$.
\end{enumerate}
In the first case one obtains all 47 pairs of
Proposition~\ref{upgrade47}. In the second one can also prescribe
$(25,41)$ in red, giving 45 pairs.
\end{proposition}

\begin{proof}
In both cases $Y$ has no blue triangle, since the centre would
complete a blue $K_4$. In the first case $|Y|=9$, so $Y$ contains
a red $K_4$ by $R(4,3)\le9$. Let $s$ be the starting vertex in
the hypothesis. Some vertex $u$ of this red clique is blue to $s$,
or there is a red $K_5$. If $u$ is not a mixed exit, every arc
starting at a blue neighbour of $u$ ends at a blue neighbour of $u$.
Then $u$ is blue to the whole reachable triangle, a contradiction.
Put $u$ at 41 and order $X$ by an arc witnessing this exit. Apply
the marked nine-vertex result in the proof of Proposition~\ref{upgrade47}
to $Y$, keeping $u$ at 41.

In the second case $|Y|=8$. We need an ordering of $Y$ at
$34,35,36,37,38,39,40,42$ and a vertex $u\in D$ at 41.
Require the twelve pairs of Table~\ref{table40} internal to
positions $34$--$42$, together with red $(38,40)$ and $(37,39)$.
The following finite argument gives all fourteen signs at once.
Use local indices $0,9,10$ for $D$ and $1,\ldots,8$ for $Y$. Use the same
maximality condition as before on $0,\ldots,8$, fixing local index 0. Impose the
three blue pairs of $D$, forbid red $K_5$ and blue $K_4$ on the eleven
vertices and forbid blue triangles in $Y$. For each of the $3\cdot8!$
choices of $u$ and the ordering of $Y$, add the clause denying the
fourteen signs. The Lean proof \file{Tri45.pair} derives a contradiction
by resolution. Now order $X\setminus\{u\}$ by an arc witnessing the
exit at $u$. The centre sees $u$ in red and both 40 and 42 in blue.
\end{proof}

The two cases prescribe opposite colours at $(25,41)$. Their
common 44 pairs leave $432+109=541$ free variables. The second case
alone leaves $432+108=540$. The Lean proofs in \file{Upgrade45.lean}
fix $\{0\}\cup A$ pointwise and do not use Theorem~\ref{joint40}.

\newpage
\subsection{How often do the two tests apply?}

Since $X$ is a red neighbourhood, a red $K_4$ in $X$ is impossible.
A blue $K_4$ is already forbidden. We can therefore count possible
types of $X$ by filtering the unlabelled graphs of order eight or
nine. These counts concern abstract colourings of $X$. They do not
count colourings of the exterior, and they give no probability
distribution on centres.
\begin{center}
\begin{tabular}{@{}rrrrr@{}}
\toprule
$|X|$ & All types & Neither colour has $K_4$ &
Pass Proposition~\ref{upgrade45} & Remaining\\
\midrule
8 & $12\,346$ & $2\,079$ & $1\,926$ & 153\\
9 & $274\,668$ & $14\,701$ & $14\,420$ & 281\\
\bottomrule
\end{tabular}
\end{center}
For each admissible eight-set we form the arcs by enumerating
all $8!$ orders and take their reflexive transitive closure.
For a nine-set we test the mixed exit condition after deleting
each vertex in turn, then look for a blue triangle among the
successful vertices. The program \file{census45.cpp} takes the
graphs produced by \file{geng}. An independent enumeration by
vertex extension in \file{extra45.py} checks the same exceptional
classes. In order nine it suffices to extend by a vertex that is
not a mixed exit. Indeed, $R(4,3)\le9$ forces a blue triangle in
$X$, so if every vertex were a mixed exit the test would pass.

\paragraph{A second test for the 281 exceptions of order nine.}
Use all 179 types of $Y$ with no red $K_5$ and no blue triangle.
For an ordered red pair $i,j$ of $Y$, put $i$ at 40. Mark this
pair if $Y\setminus\{i,j\}$ admits an order at $34,\ldots,39$
realising the $W$ row of Table~\ref{table40}, red $(37,39)$,
blue $(37,40)$ and red $(35,40),(38,40)$ simultaneously.
Suppose $x\in X$ sees $i,j$ in red. The three vertices form
the required red triangle. There are two ways to finish the order.
\begin{itemize}
\item If $x$ is a mixed exit for $X\setminus\{x\}$, put $x$ at 41
and $j$ at 42. This gives the 45 pairs of Proposition~\ref{upgrade45}.
\item If $j$ is a mixed exit for the same eight-set, put $j$ at 41
and $x$ at 42. Both orders give Table~\ref{table40} with red
$(38,40),(37,39)$ and blue $(25,40)$, hence 43 pairs in common.
\end{itemize}
For each tested $X$, fix its colouring, select one type of $Y$ and
leave the 72 pairs between them free. Forbid red $K_5$ and blue
$K_4$ on $X\cup Y$. To deny the first order, forbid the two red
links $xi,xj$ occurring together whenever the pair is marked and
$x$ is a mixed exit. To deny the second as well, whenever the pair
is marked and both links are red, require that $j$ is not a mixed
exit for $X\setminus\{x\}$. With $x_{ab}=1$ for a red pair,
the latter condition requires $x_{ja}\lor\neg x_{jb}$ on every
arc $a\to b$. An actual colouring avoiding the stated orders
would satisfy the clauses by choosing its own type of $Y$, setting
the marks exactly and recording which $x,j$ trigger this condition.

For 100 types the first denial alone is inconsistent. For another
99 types the two denials together are inconsistent. These 199
refutations are checked by an external RUP checker. They extend
the number of types certified for the 45 pairs to $14\,520$ and that
for the 43 common pairs to $14\,619$. The tests leave 82 types undecided. The ten-regular
example following Proposition~\ref{upgrade47} has neither a degree-eight
nor a degree-nine centre.

\newpage
\subsection{Choosing the mixed exit and the ordering together}

The first test of Proposition~\ref{upgrade45} gives more freedom than
its proof uses. Once we know a starting vertex $s$ for the paths,
\emph{every} blue neighbour of $s$ in $Y$ is a mixed exit. We can
therefore choose the exit to suit the ordering of $Y$.

\begin{proposition}\label{upgrade50}
Let a colouring of $K_{18}$ avoid red $K_5$ and blue $K_4$. Suppose
a centre satisfies condition~(1) of Proposition~\ref{upgrade45}.
One can realise Table~\ref{table40} with ten additional pairs given by
\[
\begin{array}{ll}
 \text{red} &(34,38), (35,42), (35,41), (36,39), (36,41), (37,38),\\
 \text{blue}&(25,40), (25,41), (25,42), (35,36).
\end{array}
\]
The resulting pattern has 31 red and 19 blue pairs.
\end{proposition}

\begin{proof}
Take $s\in X$ reaching the three vertices of the blue triangle.
If $u\in Y$ is blue to $s$ and is no mixed exit, the set of blue
neighbours of $u$ in $X$ is closed under every arc. It contains $s$
and hence the triangle, giving a blue $K_4$ with $u$.

We claim that $Y$ can be ordered so that position 41 is blue to $s$
and all nineteen prescribed pairs inside $Y$ hold. These comprise the
twelve pairs of Table~\ref{table40} on $34,\ldots,42$ and the seven
additional pairs on this set displayed above. To check the claim,
use local indices $0,\ldots,8$ for $Y$ and 9 for $s$. Forbid each red $K_5$
on these ten vertices and each blue triangle on $Y$. The latter
restriction follows from the centre. Keep local index 0 fixed and impose the
same maximality condition on the remaining eight labels as in
Proposition~\ref{upgrade47}.

For each of the $9!$ orders of $Y$ at
$34,35,36,37,38,39,40,42,41$, add a clause denying that the nineteen
signs and the blue link from $s$ to the last vertex all hold. A
failure of the claim would satisfy every clause. The Lean proof
\file{Nine50.select} rules this out by resolution. Its certificate
uses $7\,036$ input clauses and $11\,112$ derived clauses.

Let $u$ occupy position 41 in the resulting order. By the first
paragraph an arc in $X$ witnesses the exit at $u$. Order $X$ by this
arc, giving blue $(33,41)$ and red $(31,41)$. The centre sees all
nine vertices of $Y$ in blue, which supplies the three remaining
pairs. The two orders together give a single permutation.
\end{proof}

The theorem \file{Nine50.arrange50} fixes $\{0\}\cup A$ pointwise.
There are $153-50=103$ free exterior pairs, hence $432+103=535$
free pairs after specifying the neighbourhood. The pattern differs
from that of Proposition~\ref{upgrade47}, which prescribes red
$(38,40)$. Both require nine blue neighbours at the centre, so
the ten-regular example in that proposition excludes both as
universal patterns.

\newpage
\subsection{What happens when the centre tests fail?}

The following computations distinguish failure at a specified centre
from failure at every centre. The script \file{exceptions50.py}
checks the colourings directly and reconstructs 63 refutations for
an external RUP checker. These counts concern isomorphism types of
$X$. They give no distribution on colourings of $K_{18}$.

\paragraph{The 153 exceptional types of order eight.}
Fix $X$ and the centre. Forbid red $K_5$ and blue $K_4$ and require
$x_{ay}\lor\neg x_{by}$ for each arc $a\to b$ of $X$ and each
$y\in Y$. This denies all mixed exits. We may impose lexicographic
maximality on $Y$, since its nine vertices are interchangeable in
these conditions. For 45 types the clauses are inconsistent, so
Proposition~\ref{upgrade47} applies after choosing an exit and
ordering $X$ by its witnessing arc. The marked ordering of $Y$
supplies the rest of the pattern.

For each of the other 108 types we give a legal colouring with no
mixed exit at the specified centre. In 107 examples this centre is the
only vertex of red degree eight. For the remaining type we can
always find a suitable degree-eight centre, possibly elsewhere.
To prove this, add $2\,856$ clauses to the preceding test. Each
records a choice of centre $v$, an ordered eight-set $U$ and a vertex
$y$ outside $U\cup\{v\}$. It forbids the simultaneous occurrence
of the exact red neighbourhood $U$ at $v$, the $U$ row of
Table~\ref{table40} in that order, and the two colours witnessing
the exit at $y$. The enlarged formula is inconsistent. Thus
$1\,926+45+1=1\,972$ types suffice for the 47 pairs when changing
the centre is allowed. Only the first $1\,926$ are covered by the
hypothesis of Proposition~\ref{upgrade50}.

\paragraph{The 82 remaining types of order nine.}
Keep the earlier red triangle $x,i,j$ with $x\in X$ and $i,j\in Y$.
Allow $x$ as well as $i$ or $j$ at 40. If $x$ occupies 40,
either $i$ or $j$ must be a mixed exit for $X\setminus\{x\}$ at
41. Require a single ordering of $Y\setminus\{i,j\}$ on
$34,\ldots,39$ giving the $W$ row, red $(37,39)$ and all three
links to 40. For each such order the denial forbids these links
and the two red edges $xi,xj$ occurring together with the exit.
The centre colours at 40, 41 and 42 may vary, leaving 42 common
pairs, namely Table~\ref{table40} and red $(38,40),(37,39)$.

This test proves 42 pairs for 13 further types. Dropping red
$(37,39)$ throughout gives 41 pairs for four more. In total
$14\,619+13+4=14\,636$ of $14\,701$ types suffice for
Table~\ref{table40} with red $(38,40)$. For each of the other
65 types we check a legal colouring in which no triangle and
ordering of this form works at the given centre. Other centres or
other constructions may still succeed. These tests do not remove
the need for Theorem~\ref{joint40} in Theorem~\ref{bound40}.

\newpage
\subsection{A forty-first pair at minimum red degree ten}

Let $\outsidepattern{41}$ be $\outsidepattern{40}$ with the additional
prescription that $(38,40)$ is red. The extra pair changes
the choice of the triangle vertex at 40. This vertex must now see
35 and 38 in red and 37 in blue, all in the \emph{same} ordering
of the six-set $W$. Call this a $W$-exit. A $U$-exit at 41 still
requires red to 31 and blue to 33. We require each ordering to
realise the internal pairs of its block.

\paragraph{Conditional result.}
Suppose that an exterior has no red $K_5$ or blue $K_4$ and that
every red degree within it is at least ten. Under the three finite
premises below, the exterior admits $\outsidepattern{41}$. The deduction
is \file{Common41.minimum_ten} in \file{MinimumTen.lean}.
Here $X$ and $Y$ are the red and blue neighbourhoods of a centre
within the exterior.

\paragraph{A centre of red degree ten.}
Suppose that $\outsidepattern{41}$ fails. For $y\in Y$ let $F_y$ be its
red neighbourhood in $X$. Call $y$ useful if it is a $W$-exit for $Y\setminus\{y\}$.
For useful $y$, no red pair $ij$ in $F_y$ can have a $U$-exit at either endpoint
for $X\setminus\{i,j\}$. Otherwise $y,i,j$ give the required triangle
with $y$ at 40.
For useful vertices $y,z,w$, the forbidden cliques also give
the following restrictions, collected together with the preceding
one in \file{Compatible}.
\begin{itemize}
\setlength{\itemsep}{1pt}
\item $X\setminus F_y$ has no blue triangle.
\item If $yz$ is blue, then $X\setminus(F_y\cup F_z)$ is a red clique.
\item If $yz$ is red, then $F_y\cap F_z$ has no red triangle.
\item If $y,z,w$ form a red triangle, $F_y\cap F_z\cap F_w$
contains no red edge.
\end{itemize}

The premise \file{DirectedTest} gives, under these restrictions,
a red triangle $i,j,y$ with $i,j\in X$ and $y\in Y$, where $j$ is
a $U$-exit for $X\setminus\{i,j\}$ and $i$ is a $W$-exit for
$Y\setminus\{y\}$. Now put $i,j,y$ at $40,41,42$, respectively.
This contradicts the assumed failure. The key change is that
both exits can lie in $X$.

\paragraph{All red degrees at least eleven.}
Lemma~\ref{centre} supplies a centre of degree eleven. Every vertex
in $X$ has at least four red neighbours in $X$, since it has at most
seven outside. Call $i\in X$ accessible if a red triangle
$T\subseteq X$ contains $i$ and a distinct $U$-exit for $X\setminus T$.
By \file{FewMissing} at most two vertices of $X$ are inaccessible.
By \file{ManyHits} at least three are $W$-exits for $Y$. Choose an
accessible one of these at 40, its accompanying $U$-exit at 41,
and the third triangle vertex at 42.

\paragraph{Verification and scope.}
For degree ten, the external check treats 71 types of $Y$. For seven
of them it examines $7\cdot103\,706=725\,942$ pairs of types.
A separate enumeration repeats this search. Of the 85 checked
SAT refutations, 84 concern surviving pairs and one treats a
further type of $Y$. For the other 63 types, compatibility
would force a red degree below ten. The refutations alone do not certify the
enumerations. For degree eleven the checks enumerate triangle
extensions and refute a failure of \file{ManyHits} for each of
the 32 types of $Y$. The replay instructions are in
\file{lean/README.md} and \file{lean/scripts/degree11/README.md}.
All three premises remain explicit in Lean. Under these premises,
any counterexample to $\outsidepattern{41}$ must have a vertex of red
degree at most nine. This case remains open. Theorem~\ref{joint191}
uses only $\outsidepattern{40}$.

\newpage
\section{One formula for each labelled neighbourhood}\label{formula}
For a labelled graph $h$ on $A$, interpret edges as red. Write
$\occ(h)$ if a vertex of a good colouring of $K_{43}$ has a red
neighbourhood isomorphic to $h$. For $k\in\{33,40\}$, fix the
42 pairs at the pivot, $h$ on $A$ and $\outsidepattern{k}$ on $B$.
Let $F_k$ be the set of free pairs. Its size is
$432+(153-k)=585-k$. Write $\rowformula{k}{h}$ for the requirement
that both colours occur on every five-set.

For $k=40$ the formula has 545 variables. By Theorem~\ref{joint40},
\file{Common40.Encoding.model} proves
$\occ(h)\iff\rowformula{40}{h}\text{ is satisfiable}$.
Recovery of a good colouring from a satisfying assignment is
unconditional. The following comparison is entirely in Lean.

\begin{corollary}\label{iff}
For every labelled graph $h$ on $A$, $\occ(h)$ holds if and only
if $\rowformula{33}{h}$ is satisfiable. The formula uses 552 edge
variables and no auxiliary variables.
\end{corollary}
\begin{proof}
Place the pivot at $0$ and label $A$ according to $h$.
Apply Corollary~\ref{rooted} without moving them. Conversely, restoring
the fixed colours to a satisfying assignment gives the required colouring.
\end{proof}

\paragraph{Pseudo-Boolean inequalities.}
For $e=ij\in F_k$, let $x_e=x_{ij}$ be 1 for red and 0 for blue.
For each five-set $S$, put $F_k(S)=F_k\cap\binom{S}{2}$ and
$m=|F_k(S)|$. Include one inequality for each missing colour.
\[
\begin{array}{ll}
 \displaystyle\sum_{e\in F_k(S)}x_e\ge1
    & \text{if no fixed pair in $S$ is red},\\[5pt]
 \displaystyle-\sum_{e\in F_k(S)}x_e\ge1-m
    & \text{if no fixed pair in $S$ is blue}.
\end{array}
\]
Take $S=\{0,25,36,38,39\}$. In both patterns the four pairs at pivot $0$,
the three other pairs at 25 and $(36,38)$ are blue. The only row
for $S$ is $x_{36,39}+x_{38,39}\ge1$. A fully fixed monochromatic
set gives $0\ge1$.

\paragraph{Catalogue example.}
For catalogue row $g$ of index 341239 (zero-based)~\cite{data}, take
$h$ in the original order, with local vertex $i-1$ at position $i$.
Substitution on $\binom{43}{5}=962\,598$ five-sets gives the following
counts, including the analogous formulas for $k=31,32$.
\begin{center}
\small
\begin{tabular}{@{}lrrrr@{}}
\toprule
Pattern & Variables & Blue exclusions & Red exclusions & Total\\
\midrule
31 pairs & 554 & $171\,733$ & $146\,048$ & $317\,781$\\
32 pairs & 553 & $171\,733$ & $141\,865$ & $313\,598$\\
33 pairs & 552 & $171\,733$ & $137\,880$ & $309\,613$\\
40 pairs & 545 & $145\,631$ & $132\,393$ & $278\,024$\\
\bottomrule
\end{tabular}
\end{center}
\noindent
The first link removes $4\,183$ red exclusions and the second
removes another $3\,985$. The pattern $\outsidepattern{40}$ changes
both blocks. The instance remains open.

In \file{DoubleOPB.lean}, \file{Common33.oneFormula} proves
Corollary~\ref{iff} and \file{Common33.binding341239} specialises
it to this example. Free columns follow increasing $43i+j+1$ for
$i<j$. For 40 pairs, \file{Encoding40.lean} supplies the pattern
and column order. A separate Python enumeration checks the rows
emitted by the C++ generator.

\clearpage
\section{Finite checks for the exterior argument}\label{check}
In \file{BlockBounds.lean}, Lean checks the six witnesses of
Appendix~\ref{sharp}. The file \file{Sharpness.lean} checks attainment
against the two block rows in Table~\ref{pairs}. Resolution proves
Lemmas~\ref{centre} and~\ref{eligible}. Neither uses a catalogue
or assumes an extension formula is satisfiable.

\paragraph{Degree constraints.}
Finite checks use local indices starting at 0, up to 17 for all of
$B$. These are internal to each test. The pivot of $K_{43}$ lies
outside every exterior test. The corresponding global positions lie in $B$. File names such as
\file{pivot40.py} refer to the choice of exterior centre $v$.
As before, $x_{ij}=x_{ji}$ is 1 for red and 0 for blue.
Set $x_{ii}=0$.
For each five-set require a blue pair, and for each four-set require
a red pair. Write $h_i$ for the high-degree flag and $p_{i,j,k}$ for
the assertion that at least $k$ of $x_{i0},\ldots,x_{i,j-1}$ are one.
The clauses are instances of the implications in
\[
 p_{i,j,k}\ \longleftrightarrow\
 p_{i,j-1,k}\lor(x_{i,j-1}\land p_{i,j-1,k-1}),\qquad
 p_{i,18,8}\Rightarrow h_i,\qquad h_i\Rightarrow p_{i,18,12}.
\]
Threshold zero is true, and a threshold exceeding the prefix length
is false. The internal edges and flags of the first $t$ vertices
are all zero for $t=3$ and all one for $t=4$.

\paragraph{Ordering and resolution.}
For two consecutive words in the ordering of Lemma~\ref{centre}, let $u,v$ be the
current bits and let $E,E'$ denote prefix equality before and after
this position. Initially $E$ is true. We impose
\[
 E\Rightarrow(u\lor\neg v),\qquad
 E\land(u\leftrightarrow v)\Rightarrow E'.
\]
Every hypothetical counterexample to Lemma~\ref{centre}, once ordered, satisfies these
clauses by interpreting the counters and flags as specified. This
direction suffices for a refutation. We extract binary resolution chains from the LRAT hints generated by a solver. Lean checks each initial clause and
each inference from $C\lor z$ and $D\lor\neg z$ to $C\lor D$.
The derivations for $t=3$ and $t=4$ reach the empty clause in
$435\,035$ and $562\,142$ resolution steps, respectively.

\paragraph{Permutation certificates.}
For a leaf giving a permutation $\sigma$, the checker verifies that each
required colour on $(i,j)$ is known on $(\sigma(i),\sigma(j))$.
For a contradiction it checks ten red pairs on five vertices or
six blue pairs on four vertices, all in $B$.
The one-link case tree is in \file{Bridge32.lean}. For two links,
\file{AnchorSound.lean} interprets the marked-block clauses and
\file{TwoLinks.lean} proves the distinct-endpoint argument.
In \file{DoubleBridge.lean}, \file{Common33.exterior33} uses local
indices $0,\ldots,17$ for ordered positions $25,\ldots,42$.
Adding 25 to each endpoint sends the local links $(9,15)$ and
$(1,16)$ to $(34,40)$ and $(26,41)$, respectively.
\begin{center}
\small
\begin{tabular}{@{}lrrrrr@{}}
\toprule
Block & Stages & Splits & Permutation leaves & Red $K_5$ & Blue $K_4$\\
\midrule
26--33 & 8 & 262 & 191 & 41 & 38\\
34--39 & 6 & 57 & 42 & 6 & 15\\
Blue link & 1 & 6 & 6 & 1 & 0\\
\bottomrule
\end{tabular}
\end{center}
\paragraph{Replaying the 34-pair proof.}
The small-block scripts \file{marked34.py} and \file{pair34.py}
supply hints for $392\,585$ and $4\,764$ binary resolution steps.
For the latter, enumerate the $2^{15}$ edge assignments. For each
admissible assignment still uncovered, record two witnessing orderings
and forbid the conjunction of their requirements and the red joining
edge. The enumeration is only a way to find a short list. Lean checks
the permutations, the clauses and the resolution inferences independently.
The files \file{Seats34.lean} and \file{Bridge34.lean} then prove the
endpoint statements and the implication from Lemma~\ref{selection}
to Theorem~\ref{bound34}. In particular, \file{Common34.lower34} has
the explicit hypothesis \file{Common34.Selection}.

For the two external checks in Lemma~\ref{selection},
\file{pivot34.py} uses one variable per unordered pair. The flags
$m_i,h_i$ select respectively the middle and high ranges, with both
false in the low range. A counter guarded by the corresponding flags
bounds the number of red or blue incident pairs. For the middle
range, for every distinct $i,a,j,b$ include
\[
 \neg m_i\lor x_{ia}\lor x_{ij}\lor x_{ib}\lor
 x_{ab}\lor\neg x_{aj}\lor\neg x_{jb}.
\]
The clause excludes the induced red path $a,j,b$ in the blue
neighbourhood of $i$. We may order the vertices of $X$ by decreasing
lexicographic red adjacency vectors into $Y$. This only permutes
vertices within $X$.

For an upper bound $k$ on a list of $N$ literals, the counter cell
$(i,j)$ records at least $j$ true literals among the first $i+j$,
where $0\le i<N-k$ and $1\le j\le k$. Propagate the cell to
$(i+1,j)$ when present. A true next literal propagates it to
$(i,j+1)$, with column zero understood as true and column $k+1$
as false. Actual prefix counts always satisfy these clauses when
the bound holds. The lexicographic comparison can likewise set its
auxiliary bits to the actual coordinate differences. Thus any graph
in the stated cases would extend to a satisfying assignment.
The solver produces LRAT proofs in text format. The separate C++ checker
\file{rup34.cpp} assumes the negation of each proposed clause and
follows earlier unit reasons to conflict, requiring a final empty
clause. These two encodings and their external checks remain outside
the Lean kernel. The 33-pair result does not depend on them.

\newpage
\subsection*{Replaying the simultaneous selection argument}
The scripts \file{marked35.py} and \file{triangle35.py} generate proof
hints for \file{Seats35.lean}. In the eight-vertex case put four
ineligible vertices first and forbid isolated triangles. In the
six-vertex case forbid weak cuts and put three ineligible vertices
first. A further clause rules out three orderings that place the other
three vertices at 34 and make those vertices a red triangle. In both
cases the forbidden-clique clauses are those of the corresponding
neighbourhood. Lean checks both resolution proofs, including every
ordering used in a clause, and \file{Bridge35.lean} proves
\file{Common35.lower35} with \file{Common35.Selection} as an explicit
hypothesis.

\paragraph{External checks for Lemma~\ref{joint35}.}
The nine tests in \file{pivot35.py} use the same counter convention
and independent checker as the preceding two tests.
\begin{center}
\small
\begin{tabular}{@{}lrrr@{}}
\toprule
Case & Largest variable index & Clauses & Checked additions\\
\midrule
$\mathsf{I}_{11}$ & 4\,688 & 87\,908 & 4\,255\\
$\mathsf{I}_{10}$ & 1\,420 & 29\,429 & 48\,806\\
$\mathsf{Y}_8$ & 1\,169 & 35\,574 & 2\,190\\
$\mathsf{Y}_9$ & 609 & 12\,751 & 170\,551\\
$\mathsf{C}_9$ & 13\,041 & 79\,099 & 50\,477\\
$\mathsf{C}_{10}$ & 14\,847 & 106\,630 & 2\,003\,119\\
$\mathsf{A}_9$ & 13\,865 & 73\,006 & 198\,016\\
$\mathsf{A}_8$ & 13\,104 & 63\,251 & 1\,475\,050\\
$\mathsf{B}_{11}$ & 10\,398 & 68\,132 & 2\,784\,062\\
\bottomrule
\end{tabular}
\end{center}
In $\mathsf{Y}_8$ take only the nine blue neighbours, forbidding a red $K_5$
and a blue triangle. In $\mathsf{Y}_9$ take the eight blue neighbours and
a blue triangle in $X$, which exists by $R(4,3)\le9$. Forbid blue
triangles in $Y$ and the two forbidden cliques on all eleven vertices.
Every red triangle of the required type in this induced graph must
leave a weak cut under the hypothesis being tested. For each possible
deleted subset of $Y$ give each of the ten partitions a flag.
A true flag requires all six internal pairs red and forbids every
two crossing pairs from both being red. For each candidate triangle
add its three negated edge literals and the ten flags as one clause.

In all other tests forbid red five-cliques and blue four-cliques on
local indices $0,\ldots,17$. Index 17 has red neighbours $0,\ldots,d-1$.
Except in $\mathsf{B}_{11}$ put an admissible red triangle at $8,9,10$.
In cases $\mathsf{I},\mathsf{A}$ put its isolated triangle at $0,1,2$ in the remaining
eight. In $\mathsf{I}_{11},\mathsf{I}_{10},\mathsf{A}_9$ every admissible triangle must leave
an isolated triangle. For each choice of its vertices in $X$ introduce
a flag for each possible isolated triple of the remainder. The flag
requires its three red and fifteen blue pairs. In $\mathsf{I}$ omit triples
that meet both sides of the already prescribed blue cut. Use the same
implication clauses as in the $\mathsf{Y}$ tests with these flags. In $\mathsf{A}_8$
the eight vertices do not change.

In $\mathsf{C}$ put the weak cut at $11,12,13$ and $14,15,16$, with only
$(11,14)$ possibly red across it. Forbid isolated triangles in
$0,\ldots,7$. For every admissible triangle allow either kind of
obstruction by adjoining both lists of flags to the three negated
literals. No flag need be true unless it serves as a witness.

\paragraph{Other vertices.}
In cases $\mathsf{C},\mathsf{A},\mathsf{B}$ each vertex except 17 receives flags for high degree
($\ge12$), an isolated triple and a weak cut. With all three false
the degree must be at most 7. For the isolated triple use disjoint
sets of three and five red neighbours with the required colours.
In $\mathsf{C}$ allow degree at most 10 for this flag. For the weak cut use
two triples of blue neighbours at degree 10 or 11. In $\mathsf{C}$ we need
only the weaker condition that all crossing red pairs start at
one vertex of the first triple. In $\mathsf{A},\mathsf{B}$ require at most one red pair
across the partition and degree 11. In $\mathsf{A}_d$ the isolated-triple flag
also requires degree at most $d$ and at most $d-8$ omitted red
neighbours. In $\mathsf{B}_{11}$ disable this flag entirely.

For $\mathsf{B}_{11}$ impose the same two triples at $11,\ldots,16$ as in
$\mathsf{C}$, this time requiring $(11,14)$ red. At each other degree-11
vertex, assign its six blue neighbours to the two triples with the
least neighbour in the first triple. Every blue pair among the six
must meet both triples. Mark the two endpoints of the possible
crossing red pair, using at most one mark in each triple. At other
degrees leave these membership and mark bits false.

For symmetry reduction keep each prescribed part setwise, splitting
the triangle by neighbourhood and distinguishing the two possible
bridge endpoints. Take a lexicographically greatest upper triangle
under these permutations, omitting within-part pairs in $\mathsf{I},\mathsf{C},\mathsf{B}$.
Comparing two consecutive rows of the same part, skipping the two
diagonal positions and any omitted pairs, the earlier row cannot be
lexicographically smaller. Otherwise interchanging the vertices
improves the upper triangle. The comparison flags can be set to the
actual differences as above. Thus the auxiliary conditions retain a
representative of every putative obstruction. The encoding and
external proof replay for this lemma remain outside Lean.

\paragraph{The eight-vertex bound for Theorem~\ref{bound36}.}
If fewer than four vertices can occupy 26, mark five ineligible
vertices. Forbid both colours of $K_4$, triangles isolated in either
colour, and each ordering of the ten internal prescriptions on $U$
that places a marked vertex at 26. The script \file{marked36.py}
supplies resolution hints. Lean verifies the contradiction in
\file{Marked36Checked.lean}, and \file{Seats36.lean} derives
$|P|\ge4$. The proof of \file{Common36.lower36} in
\file{Bridge36.lean} takes \file{Common36.Selection}
(Lemma~\ref{joint36}) as an explicit hypothesis.

\paragraph{External checks for Lemma~\ref{joint36}.}
The fourteen cases in \file{pivot36.py} use the same independent
checker as Lemma~\ref{joint35}. The table gives the largest variable
index, the number of input clauses and the number of verified
additions in each refutation. The encoding and these checks remain
outside Lean. Replay $\mathsf{Y}_9,\mathsf{B}_{11}$ with \file{pivot35.py} and the
checks for Lemma~\ref{selection} with \file{pivot34.py}.

\begin{center}
\small
\begin{tabular}{@{}lrrr@{}}
\toprule
Case & Largest variable index & Clauses & Checked additions\\
\midrule
$\mathsf{L}_{9}$ & 135 & 40\,530 & 114\,787\\
$\mathsf{X}_{8}$ & 116 & 41\,020 & 105\,228\\
$\mathsf{F}_{17}$ & 287 & 38\,460 & 15\,501\\
$\mathsf{D}_{9}$ & 833 & 9\,411 & 6\,191\\
$\mathsf{I}_{10}^+$ & 5\,515 & 103\,139 & 58\,218\\
$\mathsf{I}_{10}^-$ & 5\,515 & 103\,139 & 5\,693\\
$\mathsf{I}_{11}^+$ & 18\,968 & 344\,948 & 18\,123\\
$\mathsf{I}_{11}^-$ & 18\,968 & 344\,948 & 18\,594\\
$\mathsf{C}_{9}$ & 13\,618 & 98\,483 & 112\,821\\
$\mathsf{C}_{10}$ & 17\,440 & 162\,302 & 4\,164\,975\\
$\mathsf{A}_{9}$ & 14\,386 & 91\,326 & 1\,354\,984\\
$\mathsf{K}_{9}^-$ & 11\,707 & 121\,638 & 441\,553\\
$\mathsf{K}_{8}^+$ & 11\,720 & 121\,703 & 80\,809\\
$\mathsf{K}_{8}^-$ & 11\,720 & 121\,703 & 2\,470\,875\\
\bottomrule
\end{tabular}
\end{center}

\paragraph{Local cases.}
In $\mathsf{L}_9$ give $i$ local index 8 in a graph avoiding a red $K_5$
and a blue triangle. For each ordering of the other eight vertices
forbid the seven pairs of $W$ together with the required red triangle
and the blue link from 34 to its second endpoint. In $\mathsf{X}_8$ forbid
both colours of $K_4$, all orderings of the ten internal pairs, and
all relabellings of the two exceptional graphs. In $\mathsf{D}_9$ forbid both
colours of $K_4$, require $(0,1),(0,2)$ blue and $(1,2)$ red, and for every
blue triangle require a witness to blue isolation after deleting
one of its vertices. Each witness flag specifies the three blue
and fifteen red pairs on the remaining eight vertices.

In $\mathsf{F}_{17}$ take $U=\{0,\ldots,7\}$, $W=\{8,9,10,11,14,15\}$ and
$T=\{12,13,16\}$. Forbid the two exterior cliques, both colours of
$K_4$ in $U$, isolated triangles of either colour in $U$, and blue
triangles in $W$. Mark the first four vertices of each block.
Require $T$ red and all marked vertices red to 12 and 13.
Forbid every internal ordering of either block placing an unmarked
vertex at its link position. This includes every possible failure of
the last condition of Lemma~\ref{joint36}.

\paragraph{Tests with a centre.}
Use the numbering, degree counters and symmetry comparisons of
Lemma~\ref{joint35}. For $\mathsf{I}_d^\pm$ put the initial isolated triple at
$0,1,2$ in red or blue, respectively. For $\mathsf{A}_9$ prescribe red.
For all other choices of admissible triangle keep both colours
available, with one flag per triple and colour. In $\mathsf{C}$ exclude
isolation in either colour for the initial choice and allow either
colour or a weak cut for every choice. At other vertices the
isolated-triangle flag of $\mathsf{C},\mathsf{A}$ may use either colour.

In $\mathsf{K}_d^\pm$ partition $X$ into consecutive parts of sizes $3,3,d-6$.
The sign gives the internal colour, and pairs across parts have the
opposite colour. At degree nine the one vertex of the admissible
triangle in $X$ can be placed at 8 by permuting the parts. At every
other vertex replace the isolated-triangle condition by transitivity
of one colour on its red neighbours. At degree nine this colour must
be blue. At degree eleven assign all six blue neighbours to the
two triples of the weak cut, putting the least in the first triple.
For row comparisons omit within-part pairs except in $\mathsf{A}_9$.

\paragraph{Checks for Lemma~\ref{joint37}.}
The new tests in \file{pivot37.py} use 54 CNFs. Their sizes, digests
and counts of independently replayed additions are in
\file{pivot37.tsv}. The total is $12\,558\,138$ additions. The proof
also uses $\mathsf{L}_9$ from \file{pivot36.py} and the two refutations for
Lemma~\ref{selection}. The six-position checks for degree ten try
every permutation directly. The selection argument, including
the translation to clauses, is external to Lean. In
\file{Bridge37.lean}, \file{Common37.Selection} states the two
red-pair conditions and the requirement that for every $i\in T$
some eligible vertex has a blue link to a vertex of $T$ other
than $i$. Lean proves \file{lower37} from precisely this hypothesis.

\paragraph{Encoding.}
For an ordering $p$ of a block, let $D_p$ be the disjunction
negating its internal requirements. With $z_u$ marking an eligible
vertex, insert $D_p\lor z_{p(j)}$, where $j$ is the link position
within the block. Only this implication is needed. A counterexample
assigns the marks their exact values. Exceptional configurations
are encoded in the opposite direction, with a flag implying every
edge of the configuration. A clause demanding one such flag is
guarded by the negations of the three edges of the proposed
triangle. The three suffixes $0,1,-1$ mark an isolated red
triangle, a spanning red star and a spanning blue star respectively
in \file{blueT}, \file{n100} and \file{stI11}.

For the global tests, put the centre last and its red neighbours
first. At each other vertex permit low or high degree, or one of
the surviving alternatives from Appendix~\ref{sec37}. The component
flag selects a nonempty red clique of size at most three, separated
from at least five other red neighbours by blue edges. For degree
ten the split flag selects two red triples in the blue neighbourhood
with all cross edges blue. At degree eleven the encoding even allows
one red cross edge, a harmless relaxation. The degree counters are
as in Appendix~\ref{sec35}. Comparisons sort rows only within
interchangeable cells, using either all other columns or only
columns outside the cell. A lexicographically maximal upper
triangle, restricted to the compared pairs, realises these orders.
The seven-vertex masks in \file{Seven} use lexicographic pair order
starting at the least significant bit. For each mask the program
forbids all $7!$ images. Its refutation proves that no class is missing.

\paragraph{Checks for Lemma~\ref{joint38}.}
The executable built from \file{blocks38.cpp} extends graphs
one vertex at a time, rejecting a new monochromatic four-clique.
On eight vertices it marks all $8!$ images of each new class.
The proposed 126 nonregular representatives are checked first.
Every remaining class must pass the regularity test, obtained
by enumerating the internal orders and taking directed transitive
closure. Extensions by one vertex, a red pair or a red triangle
are exhaustive up to permutation of the added vertices, whose
columns into the original eight are sorted. In the split case
both orders of the added pair are allowed in the subsequent test.
The program \file{pivot38.py} checks the arc relations on the
126 inputs, finds the isomorphisms to the retained representatives
and regenerates the CNFs. The data file \file{pivot38.json} uses
one bit per unordered pair in lexicographic order, red equal to
one, first pair least significant.

The 134 new cases in \file{pivot38.tsv} required $27\,833\,336$
independently replayed RUP additions. There are 24 tests for
absence of mixed exits, two odd-cycle tests, 46 marked
neighbourhoods, 24 split cases in degree ten, 36 cases in degree
eight and two matching cases. Seven earlier cases are reused,
namely the two for Lemma~\ref{selection}, $\mathsf{L}_9$, the two $Q$
tests, \file{localy8} and \file{localy7}. For a proposed triangle,
a mixed exit at $u$ is forced by each conjunction
$\neg x_{au}\land x_{bu}$ with $a\to b$. The marks for $Q$ are
forced as in the preceding paragraph. Forbid the simultaneous
marks and the appropriate blue edge to a distinct triangle vertex
when all three triangle edges are red. In \file{M54_9_31w}
the additional clause negates the 38 prescriptions in the order
\file{cjmrpikgqbdenloahf}, with letters a through r denoting
vertices zero through seventeen. Such an order itself witnesses
the lemma, since the prescribed centre edges and triangle leave
exactly the two required blocks.

At an unmarked vertex $i$, the alternatives include red degree
at most seven or at least twelve. For an outstanding type $H$ of
red neighbourhood, suppose the centre sees exactly the known set
$X$ in red and $i\in X$. Put $S=X\cap N_{\red}(i)$. In $H$ the image
of the centre must have neighbourhood isomorphic to $S$. For every
such image and isomorphism, record the multiset of columns into
$S$ of vertices outside this closed neighbourhood. Require one
such multiset for the red neighbours of $i$ outside $X$ other
than the centre. This forgets their mutual colours.
For $i$ outside $X$, and throughout the degree-ten split tests
where only eight of the ten vertices have a prescribed internal
graph, use just the degree of $i$ and the counts of vertices of
degree at least $j$ in its red neighbourhood for $1\le j\le7$.
Matching and split alternatives are also allowed until excluded.
The former requires blue degree at most one inside the blue
neighbourhood. The latter allows two red cliques separated by
blue edges. The tests with a fixed $X$ compare rows within
orbits of its automorphism group fixing all earlier vertices.
Lexicographically maximising the rectangular array from $X$ to
$Y$, then the upper triangle on $Y$, satisfies these comparisons.

The external argument includes the case reductions, enumeration
and translation to CNF. The independent checker verifies the
refutations of those CNFs. In \file{Bridge38.lean} the precise
premise is \file{Common38.Selection}. Lean checks the labelling
and the unrestricted lower bound \file{lower38} from that premise.

\newpage
\paragraph{Checks for Lemma~\ref{joint39}.}
The new generator \file{pivot39.py} uses the internal predicates of
Appendix~\ref{sec38}. It verifies the lists of six- and seven-vertex
graphs by covering every labelled graph by either a permutation
of a representative or a forbidden clique. For $W$ it tests all
$6!$ orders and records ordered pairs of possible occupants of
37 and 35. A mark at $t_W$ is forced whenever a recorded pair
$(a,b)$ satisfies $\neg x_{a t_W}\land x_{b t_W}$. When $W$ is not fixed,
the clause forcing the mark also requires the seven internal
prescriptions in the given order.

In \file{L9} the designated exit for $U$ is the ninth vertex.
Each ordering of the other eight gives a candidate order of
$W$ and two further triangle vertices. Forbid their red triangle
with the designated vertex together with a mixed exit for $W$
at the first of the two. In the cycle tests the vertices outside
the marked cycle form $Y$. For each pair in $Y$, forbid any
red triangle through that pair and a cycle vertex with two
marks for the six remaining vertices. The degree-eleven local
tests on $Y$ either forbid a mark at all but two specified
vertices in $X$, or forbid every red triangle through a marked
vertex of $X$. The three exceptional $Y$ are retained without
using either exclusion.

The census in \file{blocks39.cpp} uses the same exhaustive
eight-vertex check as \file{blocks38.cpp}. For degree eleven,
start with every vertex inaccessible. For each red triangle
clear all its vertices if the remainder is regular. Otherwise,
for each mixed exit in the triangle clear the other two vertices.
Retain the resulting mask only if it meets a red triangle.
The generator checks each retained case with at least three
bits against the six representatives by explicit isomorphism.

For the joint exclusions we use the projections described for
Lemma~\ref{joint38}. With $Y$ fixed we may order $X$ by the rows
into $Y$, breaking ties by the upper triangle on $X$. For the
five-cycle we put the isolated vertices first in $Y$. Hence the
neighbours in $X$ of its first vertex form a prefix. For the
exception with one extra red edge we instead compare the upper
triangle on $X$ first. Unmarked five-cycle alternatives require
blue degrees zero or two inside the blue neighbourhood. Later
tests also require exactly five of degree two. For a split
alternative require red cliques on both sides of a partition,
allowing at most one red edge across in degree eleven. After the
marked degree-ten triangle tests, a vertex of internal blue
degree four in a degree-ten split belongs to its triple.
Enforce the resulting bound of five and the absence of a red
pair in its red neighbours in $X$.

Of the 36 degree-eight types we first exclude 22, retaining
all 36 degree-eight and twelve degree-nine alternatives at other
vertices. We exclude type 33 (zero-based) with the two already
excluded types 29 and 34 still allowed, together with type 33
and the remaining thirteen. Each of these thirteen has a vertex
of red degree zero or seven inside the eight-set. Thus in the
last thirteen tests it suffices to require a spanning star of
one colour at any other degree-eight neighbourhood.

The 186 new refutations required $53\,712\,256$ independently
checked RUP additions. They comprise four triangle and cycle
tests, 58 tests for the six-set, 37 marked red neighbourhoods,
twelve five-cycle subcases, 25 split groups, twelve further
degree-nine cases, 36 degree-eight cases and two final exclusions.
The case manifest \file{pivot39.tsv} records the digest and size
of each new input. We also replay the two cases of
Lemma~\ref{selection}, the 24 earlier tests for absence of a
mixed exit on $U$, and the degree-ten split without a marked
triangle. These checks concern the external finite argument.
Lean checks \file{Common39.lower39} from the explicit premise
\file{Common39.Selection}. The unrestricted maximum and
the degree-24 exclusion both remain open.

\paragraph{Reconstructing Table~\ref{census40}.}
The enumeration in \file{blocks40.cpp} extends an adjacency matrix
one vertex at a time, rejecting a monochromatic four-set when its
last vertex is added. On eight vertices it marks every permutation
of each new type and computes the ordered images of positions
33 and 31 by testing all $8!$ bijections. The generator
\file{pivot40.py} constructs the same arcs independently by
successive choices of the eight vertices. It checks the proposed
list of exceptions against the exhaustive enumeration and checks
each marked extension against the listed neighbourhood types by
explicit isomorphism. When adjoining two or three vertices forming
a red clique, we may sort their incidence vectors on the eight-set.
The six-set tests and the odd-cycle argument are those for
Lemma~\ref{joint39}.

\paragraph{Preserving the five-cycle cover.}
In the degree-eleven five-cycle case, put the isolated vertex of
the blue graph on $Y$ first. Order the other five cyclically.
Represent red by 1. Among all orders of $X$ and the ten cyclic
orders with either orientation, take the lexicographically largest
incidence matrix, read one column at a time. Break ties using the
upper triangle of $X$. This sorts the rows lexicographically.
The first column has a prefix of $i$ ones, $0\le i\le11$. For
$i=8,9$ we further count the $b$ ones in the second column of
those first $i$ rows. There are $10+9+10=29$ initial cases.
In seven of them we also count the ones in the next column
inside the first run, of length $i$ or $b$. This gives
$22+48=70$ cases in total.

To compare two proposed first cycle vertices, compare the two
counts of ones in the runs of lengths $i$ and $11-i$. Under a tie,
the succeeding vertex has four counts, one for each pair of
preceding bits. All these comparisons hold for the same maximal
matrix. A change of cyclic order may change $b$, so the argument
uses the union of the prefix cases. When bounding the options at
an unmarked vertex, comparing induced degree sequences supplies
only a necessary condition. Retaining extra options is harmless.

\paragraph{Checks at unmarked vertices.}
Fix a marked centre $v$ and its red neighbourhood $X$. For
$x\in X$ the red neighbourhood of $x$ contains $v$. Within this
neighbourhood, the red neighbours of $v$ are exactly $X\cap N_{\red}(x)$. For each possible red neighbourhood type, align these
vertices in every way preserving the induced colours. The other
vertices of the type give a multiset of incidence vectors on the
aligned set. If a pair of vectors receives only one colour among
all realisations of that multiset, the corresponding pair of
vertices must have that colour.

For $y\in Y$ of red degree eight or nine write
$X_y=X\cap N_{\red}(y)$ and $Y_y=Y\cap N_{\red}(y)$. The set $Y_y$
has no blue triangle. In degree eight it is closed under the arcs
of $N_{\red}(y)$, because $v$ is blue to $y$ and to precisely the
vertices of $Y_y$ within that neighbourhood. We enumerate all
eligible subsets $Y_y$ of the types still allowed. For each
ordering of the remaining vertices that realises $X_y$, record
the possible counts
\[
             |N_{\red}(a)\cap Y_y|,\qquad a\in X_y.
\]
These are counts of common red neighbours of $a$ and $y$ in
$Y$. We can impose each recorded range separately, even if its
endpoints arise from different orderings.

For the degree-ten split, let $h$ be the minimum size of a set
meeting all blue triangles in $X$. Each vertex of $Y$ has at
least $h$ red neighbours in $X$ and at least $|Y|-5$ in $Y$.
Indeed its blue neighbours in $Y$ form a red clique. After the
marked split exclusions, if $h+|Y|-5>5$ then the triple of any
degree-ten split must lie in $X$. The marked centre has degree
at least eight and cannot belong to the triple. If the split
occurs at a vertex of $Y$, the centre must therefore belong to
its four-clique and see the entire triple in blue, a contradiction.
At a vertex of $X$ we test that the known part of its blue
neighbourhood embeds in the appropriate blue alternative.

\paragraph{Bounds on equal columns.}
A set $S\subseteq Y$ whose members see a red edge of $X$ in red
has neither a red triangle nor a blue triangle. Thus $|S|\le5$.
For a red triangle of anchors the same argument gives $|S|\le2$.
Common blue neighbours of a blue pair form a red clique. If
they also see every vertex of a red $k$-clique in red, there
are at most $4-k$ such vertices, including any already known
in $X$. No vertex sees a blue triangle in blue. These inequalities
apply to arbitrary choices of anchors. In the ordered incidence
matrix, the columns sharing a prefix form an interval. Its capacity
is bounded both by these inequalities and by the sum of the two
capacities after appending a bit. This proves the validity of
the interval tests. The clique bounds are checked in
\file{Prefix40.lean}.

\paragraph{Scope and replay.}
There are 574 tests in \file{pivot40.tsv}. They comprise the 62
unchanged tests from Lemma~\ref{joint39}, the 365 types in
Table~\ref{census40}, 70 five-cycle cases, 75 split groups and
two final exclusions. The generator allows the deletion of a
type only after emitting its test, and checks that every active
list contains all as yet unexcluded types. A clause denying
a complete layout uses the negations of all forty prescriptions
under a checked permutation. An unsatisfiability certificate is
required even when such clauses are present. The replay also
includes the two cases for Lemma~\ref{selection} and the earlier
degree-ten split test.

The independent checker derives the empty clause for each of the
$574+3=577$ distinct inputs. In the earlier replay the
main tests used $203\,626\,443$ reverse unit propagation additions
and the three earlier tests used $2\,084\,488$. Each test concerns
a proposed obstruction to selection inside $B$. None refutes a
completion of the full graph on 43 vertices. The supplementary
refutations below justify the ordering argument. We count them
separately from these original inputs.

\paragraph{From a failed selection to a SAT input.}
Write $S$ for the assertion of Theorem~\ref{joint40}. In the Lean
declaration \file{Common40.Selection}, the local names
\file{A}, \file{D}, \file{u} and \file{r} mean $X$, $Y$, $t_U$ and
$t_W$, respectively. Both neighbourhoods lie inside $B$.

The namespace \file{Common40.Coverage} separates three steps.
First, \file{atCentre} proves that failure at any centre of red
degree $8$ to $11$ implies one of the alternatives below.
The theorem \file{completeCover} uses the existence of such a centre.
Neither statement needs an enumeration or a SAT result.
\begin{center}
\small
\begin{tabular}{@{}clrr@{}}
\toprule
$|X|$ & Alternatives & Number & Inputs\\
\midrule
8 & Nine-set test or marked $X$ & 2 & $1+153$\\
9 & Blue cycle of length $3,5,7$ or marked $X$ & 4 & $3+169$\\
10 & Marked $X$, marked split, five-cycle, thin split & 4 & $33+75+1+2$\\
11 & Marked $X$, two sparse tests, five-cycle, two splits & 6 & $10+58+70+2$\\
\midrule
& Total & 16 & 577\\
\bottomrule
\end{tabular}
\end{center}
Here a thin split has no marked triangle through the triple.
Two earlier tests apply to this alternative. The two final
six-vertex types in degree eleven consist of two red triangles
with either one or zero red edges between them.

Second, \file{SelectionBook40.lean} records the type or prefix,
logical rank, dimensions and SHA-256 digest of each input $F_i$.
The kernel checks all ranks $0,\ldots,576$. For the five-cycle
it checks that the 364 triples $0\le k\le b\le i\le11$ of
nested counts give exactly the 70 recorded codes.
The lemma \file{firstTest} implements the least-rank argument of
Appendix~\ref{strengthening}. Its seven classification statements
form \file{Census}.

\paragraph{The seven classifications.}
The arguments for six and seven vertices use 32 and 71
representatives, respectively. Lean checks coverage inductively.
For each representative at the preceding order and each possible
set of neighbours of the new vertex, the certificate gives either
a forbidden clique or an isomorphism to a listed representative.
The same procedure covers the $2\,079$ eight-vertex types without
a monochromatic $K_4$. The kernel checks the individual orders
witnessing the arcs of the eight-set test. These certificates
give a red edge with both ends forced in $1\,766$ types. Among
the other 313, they give a forced vertex in 160 types and leave
153 types for the degree-eight tests.

The remaining four statements concern orders nine, ten and
eleven and the marked split at order ten. Lean removes the
specified red clique of size one, two or three, matches its
complement to a certified eight-set and transports the original
mark through the ordering. To restore the clique, record its incidence columns on the
eight-set as integers from 0 to 255, with the first position
as the least significant bit. Lean proves that sorting the columns
preserves the mark, including when two columns agree. The following
argument proves the three obligations of \file{Atlas.ExtensionTables}
from refutations. It does not depend on the completeness of the
extension search in \file{blocks40.cpp}.

\paragraph{Certificates for the marked extensions.}
Fix one of the 313 eight-vertex representatives $H$. For
$n=9,10,11$, adjoin a red clique of size $n-8$. We seek a
counterexample to the classification at order $n$. Fix the
colours within $H$ and within the new clique, and forbid
monochromatic four-sets. Number the local positions from zero.
The Boolean column for an edge $i<j$ is $16i+j+1$, with true
meaning red. Columns $257+i$ and $273+i$ record membership
in two sets, when needed. The numbering reserves 288 columns.
The clauses do not impose an order on the incidence columns.

The sets have different meanings at the three orders.
\begin{itemize}
\item At order nine, mark the vertices whose removal leaves a
regular eight-set or admits a mixed exit from the remaining eight
to the removed vertex. The new vertex must be unmarked. Exclude
induced blue cycles of lengths $3,5,7$ on marked vertices and
orders matching any of the 169 listed types.
\item At order ten, the first set contains both new vertices.
Its complement has no blue triangle. Deleting a red pair in
the set must leave a nonregular eight-set with no mixed exit
to either endpoint. A seed outside the 75 split types must
already be impossible. For a seed on the list, require a second
set satisfying the same triangle and red-pair conditions, with
every pair outside the union red. Exclude the 33 listed types.
This single test per seed supplies both order-ten statements.
\item At order eleven, mark at least three vertices, including
one new vertex. For each marked vertex and each red triangle
through it, deleting the triangle must leave a nonregular
eight-set with no mixed exit to either of the other two vertices.
Exclude the ten listed types.
\end{itemize}

Only a subset of the necessary clauses need be generated.
For example, a proposed mixed exit must exhibit one order of
the eight vertices realising all twelve internal prescriptions
and both colours at the exit. The generator negates this joint
pattern with the appropriate membership and clique conditions.
The search may propose the order but cannot supply arbitrary
clauses. In \file{Atlas.Query}, \file{sound} proves that a failed
classification satisfies every clause accepted by \file{compile}.

\begin{center}
\begin{tabular}{@{}llrr@{}}
\toprule
Order & Classification & Refutations & RUP additions\\
\midrule
9 & \file{nine} & 313 & $27\,449$\\
10 & \file{ten} and \file{split} & 313 & $235\,654$\\
11 & \file{eleven} & 313 & $700\,559$\\
\midrule
& Total & 939 & $963\,662$\\
\bottomrule
\end{tabular}
\end{center}

\newpage
\paragraph{What the replay proves.}
Lean checks the identities of the 313 seeds and the four lists
of types against the atlas and the case list. For each seed
and order the executable checker regenerates the clauses from
witnesses. For each proposed proof line it negates the line and
uses earlier clauses, in the indicated order, to force literals
until a conflict occurs. The proof must end with the empty
clause. The theorems \file{conflict} and \file{trace} establish
soundness of the two checks. Thus \file{Atlas.Query.census} proves
\[
             \file{Atlas.Query.Batch}\ \Longrightarrow\ \file{Census}.
\]
Here \file{Batch} requires a successful check for each of the
939 inputs. We evaluated the checker as a compiled Lean program
and independently replayed each proof in C++. The kernel verifies
the implication. The 939 executions remain external evidence
for its premise.

\paragraph{A direct CNF for Theorem~\ref{joint40}.}
Use one variable for each of the 153 pairs in $B$, with true
denoting red. For each five-set require a blue pair and for
each four-set require a red pair. Finally, for each of the $18!$
orders of $B$, include a clause denying the forty simultaneous
signs of Table~\ref{table40}. A satisfying assignment is exactly
an admissible colouring in which every order fails. Writing $D$
for this formula, Lean proves
\[
  \file{Reference.exact_cnf}\qquad S\ \longleftrightarrow\
                 D\text{ is unsatisfiable}.
\]
This equivalence uses neither enumeration tables nor SAT proofs.
The permutation clauses make $D$ impractically large. The
577 tests instead exploit the alternatives above.

\paragraph{The smaller inputs.}
Within a test, local positions $i<j$ starting at zero use the
column $18i+j+1$. The nine-set input has 126 red five-set
exclusions, 84 blue triangle exclusions and $8!$ clauses for
the possible orders with one distinguished vertex. Lean constructs this formula, proves
the count $126+84+8!=40\,530$ and verifies all three forms in
\file{Compiler.nineGenerated}. The theorem \file{Compiler.nineSet}
supplies one order and valuation for the whole input. The executable
generator \file{NineFile.rows} emits the rows in file order.
The theorem \file{NineFile.fromNine} proves that every emitted
row contains a clause of the mathematical construction.

For the other inputs, separate the clauses that deny a complete
layout. Lean proves them from failure of selection by recovering
a single triangle, distinct exits and compatible orders from
the forty signs. In the remaining clauses, eliminate each
auxiliary bit by taking the disjunction of the two restrictions
and distributing over conjunction. Each resulting clause forbids
one signed pattern on the ordered vertices. For each fixed order,
\file{Project.exact_order} proves that avoiding every such
pattern is equivalent to the existence of \emph{one} assignment
of the auxiliary bits satisfying all the remaining clauses.

\paragraph{The least applicable rank.}
The obligation \file{Project.Places} asks for one such order
whenever a test of positive rank is the first applicable test.
The ranks run from 0 to 576. The following counts concern
orderings, independently of the SAT verdicts.

\begin{center}
\small
\begin{tabular}{lrl}
\toprule
Rank & Inputs & Graph argument \\
\midrule
0 & 1 & Direct nine-set translation \\
1--106 & 106 & A common order for all clauses of each test \\
107--574 & 468 & Supplementary argument below (\file{Plain.Rest}) \\
575 & 1 & Superseded by the same test at rank 574 \\
576 & 1 & Two disjoint red triangles \\
\bottomrule
\end{tabular}
\end{center}
For ranks 1 to 106 the proof constructs a common order for the
whole input. It handles three odd cycles, two tests for each of
29 six-vertex types, and 45 eight-vertex types. Where the encoding
requires several lexicographic comparisons, maximise the ordered
list of edge colours over the permitted labellings. If a comparison
failed, exchanging its two vertices would increase that list.
Rank 575 needs no ordering. Whenever its graph predicate holds,
the identical predicate at rank 574 holds as well.

Suppose rank 576 is first applicable. By \file{Live}, every
centre of red degree eight to eleven in $B$ then admits a test
of rank at least 576. The last test requires every such centre
to have red degree eleven. Its six blue neighbours induce two
disjoint red triangles.
This excludes an induced red path on three vertices in each such
neighbourhood. The theorem \file{Plain.Last.sound} orders the
vertices and assigns each counter bit by counting the appropriate
initial segment of the row. The same assignment satisfies the degree
bounds, the path exclusions and the lexicographic comparisons.

Under the finite input checks in \file{Plain.Bindings},
the theorem \file{Plain.compose} reduces the ordering obligation
to ranks 107 through 574. We now treat this interval. The
distinction between a rank and an input matters here. A single
rank can require two auxiliary refutations, and a contradiction
at an earlier rank can eliminate a later case without a new
refutation.

\paragraph{Accounting for the 468 ranks.}
Suppose that selection fails. Let $k$ be the least applicable
rank over all eligible centres. Two consequences will be used
repeatedly. First, a different choice of centre, marked pair or
labelling cannot give a test of smaller rank. Second, at every
eligible centre at least one of the types of rank at least $k$
must still be possible. These are the conditions \file{First}
and \file{Live}. Neither requires that the centre witnessing $k$
be unique.

\begin{center}
\small
\begin{tabular}{@{}lrr@{}}
\toprule
Argument & Ranks removed & Additional refutations \\
\midrule
Transfer from rank 574 to the input at 575 & 1 & 0 \\
Mixed exits & 145 & 145 \\
Five-cycle with two exit alternatives & 42 & 84 \\
Marked red pair & 47 & 47 \\
Earlier marked pair & 15 & 15 \\
Two rows or a change of centre & 11 & 11 \\
Degree profiles & 35 & 36 \\
Overlapping neighbourhoods & 43 & 43 \\
Degree bounds in blue neighbourhoods & 98 & 98 \\
Bridge and cycle at ranks 572 and 573 & 2 & 3 \\
Sorting within a prescribed prefix & 27 & 54 \\
Marked splits at ranks 464 and 437 & 2 & 0 \\
\midrule
Total & 468 & 536 \\
\bottomrule
\end{tabular}
\end{center}

Each row counts ranks still present after the preceding rows.
For example, the predicates at ranks 574 and 575 coincide, but
the latter file admits a less restrictive order. The proof
constructs that order for a counterexample at rank 574 and uses
the refutation already available at rank 575. In the mixed case
the two layouts must use the same reserved triangle. In a
five-cycle case both possible conditions on the exits must be
excluded. Counting just one successful test would lose a case.

For a marked split the two ends of a red pair must have a common
red neighbour in the designated triangle. Deleting the pair
leaves eight vertices. If another such pair gives an earlier
type on the eight vertices, then $k$ was not least. Otherwise
the permitted types bound the choices at other centres. We
first compare degree counts, then align the common vertices of
overlapping neighbourhoods. A repeated incidence column in the
type requires distinct witnesses for its full multiplicity.
For the final 27 cycle ranks the initial segments of three
ordered neighbourhoods divide the row order into blocks.
Exchanging adjacent rows within a block preserves those
segments. The lexicographically greatest admissible order
therefore satisfies all the within-block comparisons at once.

\paragraph{The last two marked splits.}
Both arguments reuse earlier marked-pair certificates. At rank
464 a vertex is red-adjacent to all seven other vertices of the
eight-set. Deleting any marked red pair must leave a universal
or isolated vertex. The degree bounds exclude isolation. The
universal vertex of the original eight-set must then miss both
ends of the distinguished pair and every vertex of the split
triangle. The four remaining possibilities for its degree,
eight through eleven, contradict the permitted neighbourhoods.

At rank 437, deleting the distinguished pair $p,q$ leaves a
red cycle $C$ of length five, two vertices $h,u$ red-adjacent
to all of $C$ but blue-adjacent to one another, and a vertex
$t$ whose only red neighbour in the eight-set is $h$. Write
$D$ for the triangle in the split blue neighbourhood. Call a
red pair marked if its ends have a common red neighbour in $D$.
The census, minimality and the earlier pair certificates leave
eight possible types after deletion of any marked pair.

No cycle edge can be marked. Otherwise delete its endpoints.
On the remaining eight vertices $t$ has degree between one and
three. Every other vertex has degree between two and six.
Indeed, an endpoint in $\{p,q\}$ missing $t$ has to meet every
blue pair on $C$ in red to avoid a blue $K_4$. In particular it
meets the remaining three cycle vertices. Neither endpoint can
be universal, since the two ends of a remaining cycle edge and
$h$ form a red triangle in the red neighbourhood of the centre.
Inspection of the eight types now forces $t$ to be a leaf.
Thus $p,q$ both miss $t$. Each sees two adjacent cycle vertices
in red, so neither sees $h$ in red. The degree of $h$ is then
four, whereas a leaf in any of the eight types has a neighbour
of degree one or six.

Consequently each vertex of $D$ misses a blue pair on $C$ and
must see $t$ in red. If $p$ sees $t$ in red, deleting $p,t$
leaves the two nonadjacent vertices $h,u$ with five common red
neighbours on $C$. In the eight types this forces $q$ to miss
the entire cycle. Avoidance of a blue $K_4$ forces $q$ to see
$t$ in red. Interchanging $p,q$ gives the same conclusion about
$p$ and the cycle. Both now see all of $D$ in red, a red $K_5$.
Hence both miss $t$.

The two rows from $p,q$ to the cycle now admit a rotation and
possibly an exchange giving a mixed exit at $h$ if a vertex of
$D$ sees $h$ in red. This excludes all such incidences. The
leaf test after another marked deletion then forces every
vertex of $D$ to miss $C$. The four vertices opposite $D$ in
the split form a red clique. Their cycle rows allow at most
two of them to see $h$ in red. The resulting degrees of $h$,
seven, eight and nine, are excluded in \file{Pentagon.Context.finish}.
The small row and degree checks in these two marked splits use
kernel reduction.

\paragraph{Proof of Theorem~\ref{joint40} using the full archive.}
Use one lookup table \file{files} taking the SHA-256 identifier of
each test to its ordered, parsed clauses. We use the following finite
facts about that table. The checks are reported in
Appendix~\ref{stdreplay}.
\begin{enumerate}
\item The 939 census refutations, together with the checked extensions
and representatives, establish \file{Batch}. This step concerns local
neighbourhoods of a centre, independently of the order-24 catalogue.
\item For ranks 1--106, 575 and 576, \file{Bindings} identifies the
generated clauses and headers. The extra equality \file{ThinBinding}
identifies the input at rank 575. For the remaining 468 ranks the
supplementary checks cover 465 ranks with 536 certificates.
Three further ranks require no new certificates. A rank can need
several tests, for instance when two orderings are possible.
\item The generated nine-set input has a successful replay. Each
of the other 576 entries has the stated header and a derivation
of the empty clause. These checks use the same parsed inputs as
the placement argument.
\end{enumerate}
The theorem \file{Pentagon.last} reduces the remaining possibilities
after rank 464 to the marked split at rank 437.
The theorem \file{Pentagon.discharge} excludes it. Hence the least
applicable rank admits an order satisfying the restrictions of the
corresponding file. This is exactly the implication needed by
\file{NineFile.translate}. A failure of $S$ would therefore give
\[
     \exists i\in\{0,\ldots,576\}\quad F_i\text{ is satisfiable}.
\]
But \file{RUP.sound} and the refutations in item 3 exclude this
alternative for every $i$. This proves $S$ and hence $M_{18}\ge40$.

In Lean, \file{Pentagon.Evidence} records the inputs.
The proof \file{Pentagon.ofEvidence} applies \file{Pentagon.selection}.
Then \file{Pentagon.exterior} produces
one permutation realising all 40 pairs. The record is the interface
to the external computation. The kernel checks the deduction from it,
while the argument identifying the concrete files and accepting their
traces is computer-assisted.

\paragraph{Checking the new orders.}
With \file{-}\file{-compare-only}, \file{scripts/places40.py} reconstructs the
108 inputs from Lean generators and checks the dimensions and digests
without solving again. An ordering with a repeated vertex is rejected.
The 108 inputs already belong to the 577 original tests. Their
refutations are counted only there.

\paragraph{From literals to signed integers.}
For a variable $j>0$ emit $j$ for a positive occurrence and
$-j$ for a negative one. Append one zero to each clause.
Given the row count and column bounds, \file{Signed.bounds}
checks the format and \file{Signed.roundtrip} proves that
decoding recovers every literal in order. The terminal zero
cannot satisfy a clause. For each assignment, \file{Signed.exact}
proves that the integer rows and the Boolean clauses have the
same truth value. Thus \file{Signed.translate} carries a failed
selection to a satisfying assignment of a signed input under
the stated census, ordering and header hypotheses.

\paragraph{Replaying the computation.}
From the \file{lean} directory, the command for the 577 selection
inputs is
\begin{center}
\file{python3 -IBS scripts/replay40.py}
\end{center}
The command regenerates the tests, compares their dimensions and
digests with the Lean table, obtains fresh proofs from the solver and
checks each derivation with \file{rup34.cpp}. Decimal parsing, file
identification and the proof runs remain external to the kernel.
All 577 proof digests in the earlier replay matched the
reference receipts. This establishes unsatisfiability for the
specified files. The rank argument uses separate evidence for the auxiliary inputs.

To include the 939 classification checks in the same invocation,
use
\begin{center}
\file{python3 -IBS scripts/replay40.py -}\file{-with-census}
\end{center}
The census and nine-set checks alone use
\file{python3 -IBS scripts/census40.py}. The two counts measure
different obligations. The 939 checks justify the lists of
permitted neighbourhoods. The 577 tests address the subsequent
exclusions inside $B$. Neither count is a number of excluded
43-vertex graphs.

For the nine-set input, the compiled Lean generator reproduces
the archived SHA-256 digest of the file, including the order of
the literals. The Lean checker and the independent C++ checker
accept the same $156\,384$ proof additions. This is one of the
577 inputs. It is counted once.

The audits \file{ReimportCensus40.lean} and
\file{ReimportOrdered40.lean} print the theorem types and their
axiom dependencies. The latter exposes four premises for
\file{NineFile.selection}. Three concern certificate evidence,
namely \file{Batch}, the nine-set replay and the headers and
derivations in \file{NineFile.OtherProofs}. The fourth,
\file{Project.Places}, is a mathematical condition on the
orderings for the other 576 files. The audit
\file{ReimportPlaces40.lean} displays the reduced premises of
\file{Plain.selection}, including \file{Plain.Rest}.
Finally, \file{ReimportPentagon40.lean} checks the composite
theorem \file{Pentagon.selection}. Its hypotheses comprise the
census, file bindings (including rank 575), the nine-set replay,
the other original refutations and the supplementary certificate
families. No ordering premise remains. The kernel checks the
deduction from these hypotheses. The concrete traces and the
executions accepting them remain external evidence.

The project guide \file{lean/README.md} lists the reproduction
commands and receipts for the 536 auxiliary proofs. For each
input the generator identifies the rank and variant. The
independent checker follows the positive hints in each proof
and requires a derivation of the empty clause. In particular,
a solver verdict alone cannot eliminate a rank.

\subsection{Independent replay with Lean's standard library}\label{stdreplay}
There are two questions about a certificate. Does the inference
rule preserve satisfiability? Did the executable check the
intended clauses and the complete proof? We treat these questions
separately.

\paragraph{Reusing variables during propagation.}
The C++ checker processes the additions in increasing order.
For an addition with clause identifier $k$, the integer $-k$ in the cell
for variable $j$ means that the literal $j$ is false. The
integer $k$ means that $-j$ is false. An entry of smaller
absolute value belongs to an earlier addition and has no effect.
This convention avoids clearing the array after each addition.

The theorem \file{StampAudit.sound} in \file{SelectionStamps40.lean}
proves soundness of this algorithm for parsed clauses and lists
of positive hints. Initially all cells have absolute value less
than $k$. Marking the proposed clause makes each current stamp
record a literal assumed false. On reading a hint, a row with
no remaining literal gives a contradiction. If all other literals are false and one is unassigned,
the row forces that literal. The checker marks its opposite false. This preserves the invariant that each current
stamp represents a literal in the set used by \file{RUP.Conflict}.
Every write has absolute value $k$, so advancing to $k+1$
restores the initial bound. Induction over the additions gives
a trace to which \file{RUP.sound} applies. The proof may retain
earlier consequences. The executable also checks deletion records
and rejects later references to deleted clauses.

\paragraph{A second implementation.}
For the $2\,052$ checks in the earlier replay, the solver generated
ASCII LRAT certificates. A C++ RUP checker and the LRAT checker in
the Lean 4.36.0 standard library independently checked each formula
and its certificate. The adapter
\file{StdLRAT40.lean} sends DIMACS variable $j$ to index $j-1$,
preserves polarity and clause order, and reads the certificate
with the standard library's LRAT parser. The theorem
\file{LRAT.check_sound} proves that acceptance implies
unsatisfiability of the decoded formula. Both executables accepted
every entry in the following table. The final column counts
clause additions once per certificate, excluding deletion records.

\begin{center}
\begin{tabular}{@{}lrr@{}}
\toprule
Family & Certificates & RUP additions \\
\midrule
Original selection tests & 577 & $205\,710\,931$ \\
\midrule
Mixed & 145 & $24\,232\,610$ \\
Five & 84 & $320\,198$ \\
Pair & 47 & $119\,863$ \\
Priority & 15 & $48\,988$ \\
Union & 11 & $380\,492$ \\
Profile & 36 & $11\,425\,358$ \\
Overlap & 43 & $40\,117\,057$ \\
Shore & 98 & $159\,778\,829$ \\
Terminal & 3 & $3\,498\,443$ \\
Sorted & 54 & $55\,332\,168$ \\
\midrule
\emph{Supplementary subtotal} & 536 & $295\,254\,006$ \\
Neighbourhood census & 939 & $963\,662$ \\
\midrule
Total & $2\,052$ & $501\,928\,599$ \\
\bottomrule
\end{tabular}
\end{center}

Appendix~\ref{fresh39} reports a fresh replay of the $1\,584$ retained checks. From \file{lean}, run
\file{python3 -IBS scripts/verify33.py} to compare the archived
receipts with the family digests. All $2\,052$ input digests are
distinct. The nine-set test occurs only in the first row. Several
certificates can concern a single ordering case. For fresh proofs,
\file{scripts/standard40.py} regenerates each input and runs both
checkers on the same certificate. Appendix~\ref{software} describes data availability and the replay environment.

The two soundness theorems concern mathematical data. Parsing,
file identification, machine arithmetic and execution of the
compiled programs remain external to the kernel. The second
replay provides independent evidence for the refutations.
The composition in \file{ThreeCases.verified} supplies
\file{Common40.Selection} to \file{Joint191.realize} through the
finite evidence. The audit \file{ReimportThreeCases.lean} prints the
exact types and axiom dependencies of both equivalences.

\clearpage
\subsection{From certificates to the selection theorem}\label{fieldmap}

The table maps the original sixteen fields of \file{Pentagon.Evidence}
to \file{receipts33.tsv}. Appendix~\ref{release} restricts the last field.
Appendix~\ref{decoded} gives the corresponding checker conditions.
A slot is the zero-based position within its family. A rank identifies
an ordering case and may require several slots. In the original
selection family the slot equals the rank.

\begin{center}
\small
\renewcommand{\arraystretch}{1.12}
\begin{tabular*}{.99\linewidth}{@{\extracolsep{\fill}}llllr@{}}
\toprule
Lean field & Family & Slots & Input generator & Records \\
\midrule
\texttt{census} & census & 0--938 & \texttt{emit40.lean} & 939 \\
\texttt{bind} & selection & 1--106, 575--576 & \texttt{emitPlaces40.lean} & 108 \\
\texttt{thin} & selection & 575 & \texttt{emitPlaces40.lean} & 1 \\
\texttt{mixed} & mixed & 0--144 & \texttt{emitMixed40.lean} & 145 \\
\texttt{five} & five & 0--83 & \texttt{emitFive40.lean} & 84 \\
\texttt{pairs} & pair & 0--46 & \texttt{emitPair40.lean} & 47 \\
\texttt{earlier} & priority & 0--14 & \texttt{emitPriority40.lean} & 15 \\
\texttt{unions} & union & 0--10 & \texttt{emitPriority40.lean} & 11 \\
\texttt{profiles} & profile & 0--35 & \texttt{emitProfile40.lean} & 36 \\
\texttt{overlaps} & overlap & 0--42 & \texttt{emitOverlap40.lean} & 43 \\
\texttt{shores} & shore & 0--97 & \texttt{emitOverlap40.lean} & 98 \\
\texttt{bridgeProof} & terminal & 0--1 & \texttt{emitTerminal40.lean} & 2 \\
\texttt{cycleProof} & terminal & 2 & \texttt{emitTerminal40.lean} & 1 \\
\texttt{sorted} & sorted & 0--53 & \texttt{emitSorted40.lean} & 54 \\
\texttt{nine} & selection & 0 & \texttt{emit40.lean} & 1 \\
\texttt{other} & selection & 1--576 & \texttt{bind40.py} & 576 \\
\bottomrule
\end{tabular*}
\end{center}

\paragraph{Which records prove what?}
The census verifies the neighbourhood lists. The field \file{nine}
covers the nine-set test, and \file{other} supplies headers and derivations
for the other 576 original inputs. The eleven fields from \file{mixed}
through \file{sorted} account for 536 supplementary certificates.
For example, the two sides of rank 572 give the first two terminal
records. Rank 573 gives the third. The disjoint total is
$939+1+576+536=2\,052$.

\paragraph{Two uses of the same input.}
The field \file{bind} relates 108 of the original inputs to the
clauses constructed from order witnesses. The field \file{thin}
identifies the input at rank 575 with \file{Split10.rows}, as required
for the transfer from rank 574. Both fields use records already
counted in \file{other}. The additional work is comparison of inputs,
with no additional refutations.

\paragraph{Auditing the correspondence.}
In \file{scripts/evidence34.tsv}, each row carries the SHA-256 digest
of its receipt lines in slot order, including line endings.
The input audit checks the original field types, the partition and
the correspondence between generated inputs and records. The separate
refutation checks are those of Section~\ref{stdreplay}. In the reduced proof,
\file{direct} supplies traces for exactly the slots in \file{bind}.
The finite evidence remains an explicit premise of the Lean theorem.

\clearpage
\section{Degrees 22 and 23 with 115 or 129 fixed pairs}\label{shores}

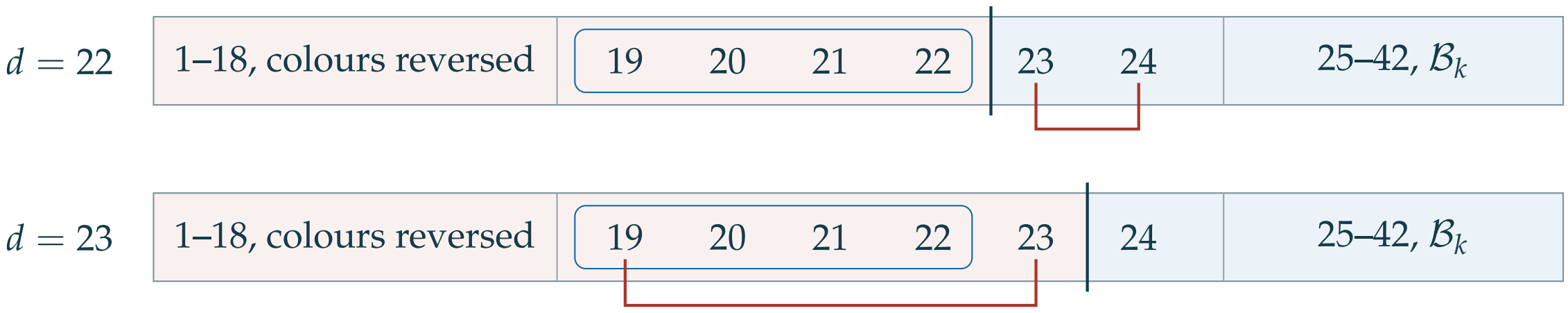
\begin{figure}[!ht]
\centering
\begin{tikzpicture}[x=1cm,y=1cm,every node/.style={font=\small,text=ink}]
\foreach \d/\y/\s in {22/0/7.99,23/-1.68/8.91}{
  \begin{scope}[shift={(0,\y)}]
    \node[anchor=east] at (-.25,0) {$d=\d$};
    \fill[ruby!7] (0,-.42) rectangle (\s,.42);
    \fill[sea!8] (\s,-.42) rectangle (13.45,.42);
    \draw[ink!55] (0,-.42) rectangle (13.45,.42);
    \draw[ink!45] (3.85,-.42) -- (3.85,.42) (10.21,-.42) -- (10.21,.42);
    \draw[ink,thick] (\s,-.52) -- (\s,.52);
    \node at (1.92,0) {$1$--$18$, colours reversed};
    \node at (11.83,0) {$25$--$42$, $\outsidepattern{k}$};
    \draw[sea,rounded corners=3pt] (4.02,-.30) rectangle (7.81,.30);
    \foreach \j in {0,...,5}{
      \node at ({4.5+.98*\j},0) {\the\numexpr19+\j\relax};
    }
    \ifnum\d=22 \def\start{8.42}\def\finish{9.40}\else\def\start{4.5}\def\finish{8.42}\fi
    \draw[ruby,thick] (\start,-.21) -- (\start,-.65) -- (\finish,-.65)
      -- (\finish,-.21);
  \end{scope}
}
\end{tikzpicture}
\caption{Positions after relabelling. The vertical bar separates the
red and blue neighbours of $0$. The blue box marks the reserved clique.
The red bracket joins the endpoints of the extra red edge.}
\label{shorefig}
\end{figure}

The key is to reserve six vertices \emph{before} ordering the two
neighbourhoods. Figure~\ref{shorefig} shows the two 18-sets that remain.
We can therefore use the same theorem twice, with colours reversed
on one side. Write $d$ for the red degree of the specified pivot.

\begin{theorem}[Two neighbourhoods]\label{shore129}
Let $d\in\{22,23\}$. Every good colouring of $K_{43}$ with a specified
vertex of red degree $d$ admits a relabelling that puts the pivot at
$0$ and realises the following pattern with $k=33$ (115 fixed pairs).
By Theorem~\ref{joint40} the same assertion holds with $k=40$
(129 fixed pairs).
\begin{enumerate}
\setlength{\itemsep}{1pt}
\item Join $0$ in red to $1,\ldots,d$ and in blue to $d+1,\ldots,42$.
\item Use $\outsidepattern{k}$ on $25,\ldots,42$ from Table~\ref{pairs}
for $k=33$ or Table~\ref{table40} for $k=40$. On $1,\ldots,18$
subtract 24 from both endpoints of each listed pair and reverse its colour.
\item Make $19,20,21,22$ a blue clique. Prescribe one red edge,
$\{23,24\}$ for $d=22$ or $\{19,23\}$ for $d=23$.
\end{enumerate}
Conversely, every good completion has red degree $d$ at $0$.
\end{theorem}

\begin{proof}
Write $A$ and $B$ for the red and blue neighbourhoods of the pivot.
A red $K_4$ in $A$ or a blue $K_4$ in $B$ would form a monochromatic
$K_5$ with the pivot. Since $|A|\ge18$ and $R(4,4)\le18$, we can
reserve a blue four-clique $K\subseteq A$ for positions 19 to 22.

If $d=22$, then $|B|=20$. It contains a red edge, since otherwise
any four vertices form a blue clique. Put its ends at $23,24$.

If $d=23$, then $|B|=19$. Choose $x\in A\setminus K$.
Some $u\in K$ is joined to $x$ in red, since otherwise
$K\cup\{x\}$ is a blue $K_5$. Put $u$ at $19$, $x$ at $23$
and any vertex of $B$ at $24$.

Exactly 18 vertices remain on each side. Those in $B$ avoid a red
$K_5$ and a blue $K_4$. Those in $A$ satisfy the same restrictions
after colour reversal. Apply Theorem~\ref{main} to the two sets for
$k=33$, or Theorem~\ref{bound40} to both for $k=40$. These orders
and the reserved positions give one permutation of all 43 vertices.
The converse follows from the 42 edges at $0$.
\end{proof}

\noindent
The two patterns are alternatives. For example, the pair $\{26,28\}$
is blue in Table~\ref{pairs} and red in Table~\ref{table40}. A colouring
may require a different permutation for each pattern.

\clearpage
\subsection{Counting pairs and imposing the maximum degree}

The two ordered blocks together contribute $k$ red and $k$ blue
pairs. The pivot contributes $d$ red and $42-d$ blue pairs, and the
reserved vertices contribute one red and six blue pairs. These sets
of pairs are disjoint, so the total is $42+2k+7$. The last four
columns account for the free pairs. Every edge between $A$ and $B$ is free.

\begin{center}
\small
\begin{tabular}{@{}ccrrrrrrr@{}}
\toprule
 & & \multicolumn{3}{c}{Fixed pairs} & \multicolumn{4}{c}{Free pairs}\\
\cmidrule(lr){3-5}\cmidrule(l){6-9}
$k$ & $d$ & Red & Blue & Total & In $A$ & In $B$ & Between & Total\\
\midrule
33 & 22 & 56 & 59 & 115 & 192 & 156 & 440 & 788\\
33 & 23 & 57 & 58 & 115 & 213 & 138 & 437 & 788\\
\midrule
40 & 22 & 63 & 66 & 129 & 185 & 149 & 440 & 774\\
40 & 23 & 64 & 65 & 129 & 206 & 131 & 437 & 774\\
\bottomrule
\end{tabular}
\end{center}

For example, when $d=22$ the extra red edge lies in $B$. Hence for
$k=33$ there are $\binom{22}{2}-33-6=192$ free pairs in $A$ and
$\binom{20}{2}-33-1=156$ in $B$. When $d=23$ the extra red edge lies in $A$.

\begin{corollary}[Exact maximum degree]\label{maxshore}
Let $d\in\{22,23\}$ and choose either pattern of
Theorem~\ref{shore129}.
A good colouring with maximum degree $D=d$ over both colours exists
if and only if the pattern has a good completion satisfying
\[
       42-d\ \le\ d_{\red}(v)\ \le\ d
       \qquad\text{at every vertex }v.
\]
\end{corollary}

\begin{proof}
The interval bounds both colour degrees above by $d$ because their
sum is 42. Exchange colours if necessary at the outset so that a
vertex attaining $D$ has red degree $d$. The relabelling in
Theorem~\ref{shore129} preserves the bounds. Conversely, the pivot
attains $d$ and the bounds prevent a larger degree in either colour.
\end{proof}

Thus the exact cases use $[20,22]$ and $[19,23]$, respectively.
Without the bounds the two pivot conditions can overlap. A pivot
of red degree 22 alone would not exclude red degree 23 elsewhere.

\paragraph{Formal verification and reproduction.}
In \file{Ramsey55.TwoShores}, \file{degree22_115}, \file{degree23_115}
and \file{maximum115} use the kernel-checked 33-edge theorem.
The corresponding results \file{degree22}, \file{degree23} and
\file{maximum129} take \file{Common40.Selection} explicitly.
For the larger patterns \file{Pentagon.ofEvidence} supplies this
premise. Neither two-neighbourhood construction uses the order-24 catalogue.
The audit in \file{scripts/verify_arxiv.py} compares all six signed
patterns in this manuscript with their Lean definitions, including
the full list in Appendix~\ref{boardlist}. See Appendix~\ref{software} for the commands.
No completion is excluded here.

\clearpage
\section{Reducing the certificate set}\label{release}

\paragraph{Why 468 original inputs can be omitted.}
Number the original tests from 0 to 576 as in Appendix~\ref{check}.
The ordering argument still treats every rank. We show why the proof
requires the original formulas only at the ranks
\[
             I=\{0,1,\ldots,106,575,576\}.
\]
Suppose selection fails and take a least applicable rank $i$.
At rank 0 the nine-set construction supplies a model. At ranks
1--106 and 576 the direct placement supplies a model of $F_i$.
Both conclusions contradict the checked refutations. Rank 575
cannot be first, since its predicate also makes rank 574 applicable.

Now suppose $107\le i\le574$. The key point is the quantifier on the
target in the ordering lemmas. Keep the census, all supplementary
checks and the trace at 575 fixed. The last trace discharges the
transfer from 574. Composing the ordering lemmas gives
\file{arbitrary_target}. For \emph{every} family of target formulas,
a first test in this range would admit a placement for its target.
The proof of \file{model_of_placement} lifts the placement to an
assignment. Failure of selection satisfies all clauses denying an
order, and the placement satisfies the other clauses.

Consequently every CNF would be satisfiable, by taking the constant
family with that CNF as its value. The CNF consisting of one empty
clause gives a contradiction. This argument uses no header or
refutation of $F_i$ in the indicated range. It retains the supplementary
tests used in the ordering lemmas, including those labelled by $i$.

\paragraph{Evidence required.}
In \file{CompactSelection.lean}, \file{direct_ranks} identifies the 108
original inputs other than rank 0 retained for their traces. The field
\file{direct} includes rank 575 exactly once. The field \file{thin}
reuses that same input. The number of
distinct certificates is therefore
\[
  \underbrace{939}_{\text{census}}
  +\underbrace{1}_{\text{nine-set}}
  +\underbrace{108}_{\text{direct}}
  +\underbrace{536}_{\text{supplementary}}=1\,584.
\]
\paragraph{What the count means.}
The reduction saves $468$ original refutations. It preserves the census
of local neighbourhoods, the ordering lemmas and every supplementary
refutation. It gives no lower bound on the number of certificates
necessary for selection.

\clearpage
\section{From decoded proofs to the main theorem}\label{decoded}

The stronger equivalence in Section~\ref{strategy} uses four inputs in
\file{CatalogueCount.decoded_reduction}. The first two are the published
bound $R(4,5)\le25$ and an upper bound of $352\,366$ on the number of
order-24 classes~\cite{mr95,am48}. The third says the encoded rows
are admissible and pairwise inequivalent (Appendix~\ref{interiorchecks}).
The fourth, \file{Pentagon.Decoded}, concerns only exterior selection.

\paragraph{The checker condition.}
Write $P(C)$ if there is a list of parsed clause additions and positive
hints accepted by \file{StampAudit.replay} on exactly the ordered
clauses $C$, starting with all stamps zero. The lemma
\file{Stamped.trace} converts $P(C)$ into \file{RUP.Trace} for $C$.
For example, a placement at a retained rank must use the same clause
list for its order comparison and its trace. A trace for a different
labelling does not suffice.

\begin{center}
\small
\begin{tabular*}{.98\linewidth}{@{\extracolsep{\fill}}llr@{}}
\toprule
Family & Required Lean witness & Inputs\\
\midrule
Census & Accepted orders and replay for each census case & 939\\
Nine-set & Replay of the generated nine-set clauses & 1\\
Retained placements & $P(C)$ with the specified file bindings & 108\\
Supplementary & $P(C)$ for each required witness and variant & 536\\
\bottomrule
\end{tabular*}
\end{center}

\noindent
The last two rows use $108+536=644$ inputs. The first two keep the
original executable conditions. In \file{DecodedSelection.lean},
\file{Decoded.toCompact} retains the order witnesses, applies the trace
lemma to their formulas and supplies the record of Appendix~\ref{release}.
Thus \file{Decoded.selection} yields the selection theorem. The proof
of the three-case equivalence then uses the catalogue counting lemma
and \file{ThreeCases.strong}.

\paragraph{Scope of the computation.}
Lean proves the deduction from the decoded conditions. The correspondence
between bytes and Lean data, execution of the checkers and the catalogue
comparisons are external. A digest identifies a file. It cannot establish
unsatisfiability. The two checks reported in Appendix~\ref{stdreplay}
supply the computational evidence reused here.

\paragraph{Reproduction.}
The program \file{scripts/replay36.py} compares archived receipts,
regenerates inputs or checks proofs. Appendix~\ref{software} gives the replay commands. The last operation accepts only after both
checkers and the census and nine-set checks succeed. Appendix~\ref{fresh39} reports the fresh replay.
The SHA-256 of the common manifest \file{RELEASE39.sha256} is
\begin{center}
\file{086f2da1ca4608988c1e5b7c61fc72d95d8aac37fd27089170ca4b8c21a9ad38}
\end{center}

\clearpage
\section{From signed integers to a checked addition}\label{tokens}

To isolate the interface between files and the mathematical argument,
we specify what a successful replay means at the level of integer
tokens. The specification in \file{TokenReplay.lean} applies to the
$644$ inputs in the last two rows of Appendix~\ref{decoded}. The census
and the nine-set test retain their own replay conditions.

\paragraph{Integer representation.}
Let $C$ be the ordered list of input clauses, and let $m=|C|$.
The sign of an integer literal gives its polarity and its absolute
value gives its variable index. A zero ends each clause. Omit deletion
records without renumbering additions. Addition $j$, starting at $1$,
has the form
\[
  (m+j,\ \ell_1,\dots,\ell_s,\ 0,\ h_1,\dots,h_t,\ 0).
\]
The decoder requires each literal index to be between $1$ and the
declared variable bound. Every hint satisfies $1\le h_i<m+j$.
The decoder reconstructs the entire addition list and compares it
with the supplied integers, including both zeros.

\paragraph{Soundness.}
If the reference check accepts input rows $U$ and addition rows $V$
for $C$, then $U$ is the signed encoding of $C$, $V$ encodes the
decoded steps in order, and $C$ has no satisfying assignment.
Indeed, \file{exact_rows} extracts the two encoding equalities and
success of signed-stamp replay from the acceptance test.
The lemma \file{stamped} then gives $P(C)$ of Appendix~\ref{decoded}.
Theorem \file{sound} follows by \file{RUP.sound}. In particular,
\file{TokenReplay.direct} supplies the direct replay field if these
checks hold for all 108 retained placement inputs. The ordering and
file bindings remain essential.

\paragraph{Relation to the computation.}
The C++ checker stores signed marks indexed by variable. At addition
$k$, mark $-k$ makes a positive literal false and $k$ makes a negative
literal false. An earlier mark is inactive. A hint forces its sole unassigned
literal if all others are false. A fully false clause gives a conflict.
The checker rejects references to deleted clauses. Keeping unused
clauses in the mathematical database preserves each used hint.

\paragraph{What was checked.}
The table \file{acceptance38.tsv} links each of the 16 fields to the
earlier receipts, counting shared proofs once. The reference decoder
is a new soundness result. We have not run it on the archived proofs.
Text parsing, bounded arithmetic and correspondence with the compiled
programs remain external. Appendix~\ref{fresh39} reports the fresh replay by both external checkers. For an independent review the input digest
must always agree. A different positive-hint proof may be accepted
separately after both checkers and the applicable binding checks succeed.

\clearpage
\section{Fresh replay of the retained certificates}\label{fresh39}

On macOS arm64, the solver regenerated all $1\,584$ retained
refutations in ASCII LRAT. The C++ RUP checker and the standard LRAT
checker from Lean 4.36.0 accepted each proof. All input and proof
SHA-256 digests matched the archive. The checks included the $939$
census inputs, the nine-set test, $108$ direct placements and $536$
supplementary inputs. The project-specific census and nine-set checks
also passed. The retained replay processed
$299\,107\,815$ RUP additions in $47\,493\,357\,448$ proof bytes.
The per-input report is
\file{verification/v39-fresh-replay.json}.

\paragraph{Which manifest was used?}
The replay ran at commit \file{a896a4d}. Its report records the
SHA-256 of \file{RELEASE38.sha256} at that commit,
\begin{center}
\file{c5d9d288f47a02336717a035a83145e87ba1360551262bcc436897d1b1b5482e}
\end{center}
The later manifest \file{RELEASE39.sha256} in Appendix~\ref{decoded}
includes the report itself. Relative to the replay snapshot, the
other changes in the manifest concern citation metadata and the
manifest selection in two scripts. The Lean sources and the
input and proof identities for all $1\,584$ retained cases agree.
Use the historical commit to recover the original manifest, since
the copy of \file{RELEASE38.sha256} in the later checkout reflects
a change to the citation metadata.

The main reduction compiled in a fresh project build with the
installed Lean toolchain and its existing dependencies. The signed
patterns for all three degrees matched the paper. The audit recorded
$67$ reimports, $768$ \file{assert_no_sorry} checks and $756$ axiom
reports. The catalogue check found $352\,366$ admissible, pairwise
nonisomorphic graphs.

\paragraph{Verification limits.}
The interior ordering generator and the separate C++ bit readback each
terminated with signal 9 (SIGKILL). The ordering search and C++ readback
remain unreproduced. The Python verifier independently checked the
existing ordering witnesses on every catalogue row for each of the $22$
patterns required by the main theorem. The rebuilt graph and image
matrices matched the release hashes and supplied the fresh Lean build.
The theorem retains the published bounds, catalogue row properties and
decoded evidence as explicit premises. The reference token decoder was not executed on these files.
All three completion problems remain open.

\clearpage
\section{The fixed pairs in the degree-24 case}\label{boardlist}
For each smaller endpoint $i$, the two columns list the larger
endpoints $j$ for which $ij$ has the indicated colour in
$\jointpattern$. Ranges include both endpoints. A dash denotes
an empty list. All unlisted pairs are free. The three blocks
give the pivot, $\insidepattern{109}$ and $\outsidepattern{40}$
in the same labelling as Figures~\ref{insidegrid} and~\ref{grid}.

\begin{center}
\small
\renewcommand{\arraystretch}{1.09}
\begin{tabular*}{.9\linewidth}{@{\extracolsep{\fill}}rll@{}}
\toprule
$i$ & Red endpoints $j>i$ & Blue endpoints $j>i$\\
\midrule
0 & 1--24 & 25--42 \\
\midrule
1 & 2--11 & 12--23 \\
2 & 6 & 3, 4, 9, 10, 11 \\
3 & 7, 9 & 4, 6, 10, 11 \\
4 & 8, 10 & 5, 6, 11 \\
5 & 10 & 6, 7, 8, 23 \\
6 & 9, 10, 11 & 7, 8, 24 \\
7 & 11, 23 & 8, 9, 18 \\
8 & 11 & 9, 10, 23 \\
9 & --- & 10, 11 \\
10 & --- & 11 \\
11 & --- & 24 \\
12 & 18, 20, 21, 23 & 13, 14, 15, 16, 17 \\
13 & 17, 19, 20, 24 & 15, 16, 21, 22, 23 \\
14 & 15, 16, 18 & 17, 22 \\
15 & 16, 22, 23 & 17, 18, 21, 24 \\
16 & 21, 22 & 18, 19, 23 \\
17 & 19, 22, 24 & 20 \\
18 & 21, 23 & 20, 22 \\
19 & --- & 24 \\
20 & --- & 22 \\
21 & --- & 23 \\
\midrule
25 & 26--33 & 34, 35, 36, 37, 38, 39 \\
26 & 28, 31 & 32 \\
27 & 28, 32 & 33 \\
28 & --- & 29 \\
29 & 30, 32 & --- \\
30 & 33 & 32 \\
31 & 41 & 33 \\
33 & --- & 41 \\
34 & 36, 37, 39 & 35 \\
35 & 38, 40 & --- \\
36 & 37 & 38 \\
37 & --- & 40 \\
40 & 41, 42 & --- \\
41 & 42 & --- \\
\bottomrule
\end{tabular*}
\end{center}

There are $24+43+25=92$ red and $18+66+15=99$ blue pairs.
To construct the unrestricted completion formula, introduce a
Boolean variable for each free pair, with true denoting red.
For each five-set require at least one red and at least one blue
pair, substituting the entries above. Delete a satisfied clause
and remove false literals from each remaining clause. An empty
clause certifies a conflict. For $\task{24}$ also enforce the
degree intervals in Section~\ref{strategy}.

\clearpage
\section{Data, software and reproducibility}\label{software}

\paragraph{Available material.}
The order-24 catalogue is public~\cite{data}. The file
\href{https://users.cecs.anu.edu.au/~bdm/data/r45_24.g6}{\file{r45_24.g6}}
contains $352\,366$ graph6 records in $16\,913\,568$ bytes.
Appendix~\ref{boardlist} specifies the full degree-24 pattern.
The project scripts, ordering witnesses and individual LRAT files
are not distributed with this manuscript. We give the procedures
and file identities here. The commands below require the project
files and cannot be run from the paper alone.

From \file{lean}, run \file{python3 -IBS scripts/verify_arxiv.py}
to check this source against both receipt tables and the six signed
boards. The default check uses the board definitions in isolation.
With the compiled project on \file{LEAN_PATH}, add \file{--project}
to import the original modules. Neither mode reruns the refutations.

\paragraph{Evidence and file identities.}
The earlier replay covered $939+577+536=2\,052$ inputs.
The rank argument of Appendix~\ref{release} replaces 468 of the
577 original tests. The retained replay covered
$939+1+108+536=1\,584$ inputs, counting the nine-set test once.
The retained inputs form a subset of the earlier archive. The following SHA-256 digests identify
the catalogue, the earlier table of input and proof digests, and
the retained replay report.
\begin{flushleft}
\small
Catalogue\\
\file{83ca4028f206b2fa4315ef219b8c2c57c7835209673dd8183d8fb4353bd4fdd0}\\
Earlier receipts (\file{receipts33.tsv})\\
\file{06028464ba1a8618df300ed77240fb08b9a00ab8ea040fa82230594fc5a575e2}\\
Retained report (\file{v39-fresh-replay.json})\\
\file{0c0455a8db879408c2b0cd43a19aeeb1e7ac34a03d2a8e60cc1718e1f5868d7f}
\end{flushleft}

\paragraph{Reproduction environment.}
The retained replay used Python 3.13.5 on macOS arm64, Lean 4.36.0,
its bundled CaDiCaL 2.1.2 executable for ASCII LRAT generation
and a separate C++17 checker. The CaDiCaL 3.0.0 library and headers
are used for rediscovering census hints. The retained replay uses
stored orders. From the project directory \file{lean}, with the
catalogue at \file{data/r45_24.g6}, use fresh output paths.
The first command checks receipts, the second regenerates the inputs,
and the third generates and checks the retained proofs.
{\small
\begin{verbatim}
python3 -IBS scripts/replay36.py --report archive.json
python3 -IBS scripts/replay36.py --inputs-only --report inputs.json
python3 -IBS scripts/replay36.py --fresh --report fresh.json
\end{verbatim}
}
To replay the full earlier archive, use
\file{python3 -IBS scripts/standard40.py --jobs 2}
with the census library available. For an individual DIMACS
input the generation command is
\file{cadical --lrat --no-binary input.cnf proof.lrat}.
Require exit code 20, matching input and proof digests in exact
replay, acceptance by both checkers, and the census and nine-set
checks. A timeout, missing record or failed check leaves the
corresponding obligation open. Appendix~\ref{fresh39} records the
limits of the separate Lean build.

\paragraph{Use of generative AI.}
OpenAI Codex assisted with editing this manuscript, preparing the
fixed-pair table and writing and running the supplementary hitting-set
calculation and its exhaustive cross-check. The certificate totals
come from the recorded replays. No AI output serves as a proof of
unsatisfiability.

\clearpage
\section*{Supplementary calculation with MindOpt}
\addcontentsline{toc}{section}{Supplementary calculation with MindOpt}

\paragraph{Blue triangles in a marked neighbourhood.}
In a separate check after the retained replay, we used the integer
programming solver MindOpt~\cite{mindopt} to compute the hitting numbers in the degree-ten
split test of Appendix~\ref{check}. Let $X$ and $Y$
be the red and blue neighbourhoods of the marked centre in the exterior
of order 18. Put $d=|X|$ and let $\mathcal T(X)$ consist of the blue
triangles in $X$. The binary programme is
\[
 h(X)=\min\left\{\sum_{i\in X}z_i \ \middle|\
 z_i\in\{0,1\}\ (i\in X),\quad
 \sum_{i\in T}z_i\ge1\ (T\in\mathcal T(X))\right\}.
\]
For each $y\in Y$, its red neighbours in $X$ meet every such triangle,
since otherwise $y$ completes a blue $K_4$. Its blue neighbours in $Y$
form a red clique of order at most four. Thus $y$ has red degree at
least $h(X)+|Y|-5$. The last column below counts the types for which
this bound exceeds five, so that after the marked split exclusions
the triple must lie in $X$.

\begin{center}
\begin{tabular}{rrrrrrrr}
\toprule
$d$ & Types & $h=0$ & $h=1$ & $h=2$ & $h=3$ & $h=4$ & $h>d-7$\\
\midrule
8  & 153 & 3 & 21 & 123 & 6   & 0 & 129\\
9  & 169 & 0 & 3  & 48  & 117 & 1 & 118\\
10 & 33  & 0 & 0  & 3   & 30  & 0 & 0\\
11 & 10  & 0 & 0  & 0   & 7   & 3 & 0\\
\midrule
Total & 365 & 3 & 24 & 174 & 160 & 4 & 247\\
\bottomrule
\end{tabular}
\end{center}

We took one model per type in Table~\ref{census40}. In the
\file{X} lists of \file{lean/scripts/pivot40.json}, read the bits
from least significant upwards in lexicographic order of the pairs
$0\le i<j<d$, with 1 for red. For example, the first eight-vertex
mask, $17\,863\,204$, has 18 blue triangles. The set $\{2,5\}$
meets them all, and the disjoint triangles $\{0,1,2\}$ and
$\{3,4,5\}$ prove that two vertices are necessary.

MindOpt reported an optimum for each model. We independently enumerated
all $179\,968$ vertex subsets across the 365 types and obtained the
same minima. This lower-bound check matters because a feasible
hitting set alone gives an upper bound on $h(X)$. For the 247 types
the inequality restricts the placement of the triple without
excluding the whole neighbourhood type.

\paragraph{A possible search for common interior colours.}
For each catalogue row $g$, supply a nonempty set $P_g$ of candidate
bijections from $A$ to $V(g)$. A second model for MindOpt could select
one bijection per row with binary variables $u_{gw}$ and choose
common prescriptions with binary variables $x_{ec}$ for each pair
$e\subset A$ and colour $c$. Maximise $\sum_{e,c}x_{ec}$ subject to
\[
 \sum_{w\in P_g}u_{gw}=1,\qquad
 \sum_c x_{ec}\le1,\qquad
 x_{ec}\le\sum_{\substack{w\in P_g\\g(w(e))=c}}u_{gw}
 \quad\text{for all applicable }g,e,c.
\]
The same bijection must realise every chosen colour in its row.
An optimum would apply only to the supplied candidates. This proposed
search was not run. Theorem~\ref{a109} uses the checked bijections of
Appendix~\ref{interiorchecks}. The retained refutations in Appendix~\ref{fresh39} are independent of this calculation.

\clearpage
\section*{Relation to earlier search methods}
\addcontentsline{toc}{section}{Relation to earlier search methods}

Angeltveit and McKay~\cite{am48} start with two pointed neighbourhoods
of order 24. Their method identifies a common induced subgraph, considers
the possible identifications and tests extensions of the resulting graph.
Here a single vertex determines two disjoint neighbourhoods. We order
each neighbourhood independently. In the degree-24 case this leaves all
$24\cdot18=432$ pairs between the two neighbourhoods free, alongside
$276-109=167$ interior and $153-40=113$ exterior pairs. The same partial
colouring thus accommodates every admissible choice of the two neighbourhoods
after relabelling.

Codish, Frank, Itzhakov and Miller~\cite{cfim} use abstraction and symmetry
breaking in a Ramsey computation. Canonizing sets in graph search
can enforce a unique representative of each isomorphism
class~\cite{ic}. Our requirement is weaker. For each possible maximum
degree we prescribe one set of edge colours and prove the existence of
at least one labelling that realises it. Many labellings of one graph may
survive. In return, each prescribed pair can be removed by direct
substitution before any further search.

The counts in Section~\ref{strategy} measure the size of the Boolean
assignment space. They do not measure the number of isomorphism classes
or the effort required to exclude every completion. Establishing
nonexistence in all three cases remains the next step.

\phantomsection

\end{document}